\documentclass[useAMS,fleqn,usenatbib]{mnras}

\usepackage[super]{nth}
\usepackage{amsopn}
\usepackage[british]{babel}
\usepackage{newtxtext,newtxmath} 
\usepackage{color}
\usepackage{bm}
\usepackage[normalem]{ulem}
\usepackage{microtype}
\usepackage{bold-extra}

\usepackage{natbib}
\usepackage{siunitx}
\usepackage{amsmath}
\usepackage{listings}
\usepackage{xcolor}
\usepackage{booktabs}
\usepackage{graphicx}

\DeclareSIUnit\arcsecond{as}
\DeclareSIPrefix{\micro}{\ensuremath{\upmu}}{-6}

\DeclareSIUnit \parsec {pc}
\DeclareSIUnit \year {yr}
\DeclareSIUnit \mag {mag}
\DeclareSIUnit \msol {M_{\odot}}

\usepackage{listings}
\usepackage{xcolor}

\definecolor{gh-bg}          {HTML}{F6F8FA} 
\definecolor{gh-gutter}      {HTML}{EAEEF2} 
\definecolor{gh-border}      {HTML}{D0D7DE} 
\definecolor{gh-text}        {HTML}{1F2328} 
\definecolor{gh-comment}     {HTML}{6E7781} 
\definecolor{gh-lineno}      {HTML}{8C959F} 
\definecolor{gh-keyword}     {HTML}{CF222E} 
\definecolor{gh-control}     {HTML}{8250DF} 
\definecolor{gh-type}        {HTML}{0550AE} 
\definecolor{gh-string}      {HTML}{0A3069} 
\definecolor{gh-number}      {HTML}{0550AE} 
\definecolor{gh-preproc}     {HTML}{953800} 

\lstdefinestyle{githublight}{
  backgroundcolor   = \color{gh-bg},
  basicstyle        = \ttfamily\small\color{gh-text},
  commentstyle      = \itshape\color{gh-comment},
  keywordstyle      = \color{gh-keyword},
  keywordstyle      = [2]\bfseries\color{gh-control},  
  keywordstyle      = [3]\color{gh-type},              
  keywordstyle      = [4]\color{gh-preproc},           
  stringstyle       = \color{gh-string},
  identifierstyle   = \color{gh-text},
  numberstyle       = \ttfamily\tiny\color{gh-lineno},
  frame             = single,
  framerule         = 0.5pt,
  rulecolor         = \color{gh-border},
  fillcolor         = \color{gh-gutter},
  xleftmargin       = 2em,
  xrightmargin      = 0.5em,
  framexleftmargin  = 2em,
  framesep          = 5pt,
  numbers           = left,
  numbersep         = 10pt,
  tabsize           = 4,
  showstringspaces  = false,
  showspaces        = false,
  breaklines        = true,
  breakatwhitespace = true,
  keepspaces        = true,
  columns           = fullflexible,
  captionpos        = b,
}

\lstdefinelanguage{PythonGH}[]{Python}{
  morekeywords = [2]{if, elif, else, for, while, try, except,
                     finally, with, return, yield, break,
                     continue, pass, raise, lambda, assert,
                     del, global, nonlocal},
  morekeywords = [3]{class, def, import, from, as, in, not,
                     and, or, is, None, True, False, self,
                     super, type},
}

\lstdefinelanguage{ADQLGH}{
  sensitive         = false,
  keywords          = [1]{SELECT, FROM, WHERE, AS, ON, JOIN,
                          INNER, LEFT, RIGHT, OUTER, CROSS,
                          NATURAL, FULL, UNION, INTERSECT, EXCEPT,
                          INTO, WITH, HAVING, GROUP, ORDER, BY,
                          LIMIT, OFFSET, FETCH, DISTINCT, ALL,
                          EXISTS, IN, NOT, AND, OR, IS, NULL,
                          LIKE, BETWEEN, CASE, WHEN, THEN, ELSE,
                          END, ASC, DESC, TOP},
  keywords          = [2]{COUNT, SUM, AVG, MIN, MAX,
                          COALESCE, NULLIF, CAST, CONVERT,
                          OVER, PARTITION, ROWS, RANGE,
                          ROW_NUMBER, RANK, DENSE_RANK,
                          LEAD, LAG, FIRST_VALUE, LAST_VALUE},
  keywords          = [3]{POINT, CIRCLE, BOX, POLYGON, REGION,
                          CONTAINS, INTERSECTS, AREA, COORD1, COORD2,
                          COORDSYS, CENTROID, DISTANCE,
                          ICRS, GALACTIC, ECLIPTIC},
  keywords          = [4]{ABS, CEILING, DEGREES, EXP, FLOOR,
                          LOG, LOG10, MOD, PI, POWER, RADIANS,
                          RAND, ROUND, SQRT, TRUNCATE,
                          ACOS, ASIN, ATAN, ATAN2, COS, SIN, TAN},
  morestring        = [b]',
  morestring        = [b]",
  morecomment       = [l]{--},
  morecomment       = [s]{/*}{*/},
}

\newcommand{\agama}{{\small AGAMA}}
\newcommand{\gaia}{{\em Gaia}}
\newcommand{\scipy}{{\texttt{scipy}}}

\newcommand{\nstarsdrfourfull}{\num{81511318}}
\newcommand{\nstardrthreefull}{\num{33812183}}
\newcommand{\nstarsdrfourmaincuts}{\num{45267340}}
\newcommand{\nstarsdrfourstrictcuts}{\num{21195863}}
\newcommand{\nstarsdrthreemaincuts}{\num{20984020}}
\newcommand{\nstardrfourmaintostrictdecrease}{53} 
\newcommand{\nstardrthreefromfourpercent}{46} 
\newcommand{\nstardrfourmainoverthreeratio}{2.16} 
\newcommand{\nstarsridgesixcell}{\num{60538}}
\newcommand{\nstarsridgeeightcell}{\num{339921}}
\newcommand{\nstarsridgetencell}{\num{34666}}
\newcommand{\nstarsphasediscontleft}{285506}
\newcommand{\nstarsphasediscontinside}{254648}
\newcommand{\nstarsphasediscontright}{114156}
\newcommand{\alpharidgesixcell}{0.11}
\newcommand{\alpharidgeeightcell}{0.34}
\newcommand{\alpharidgetencell}{0.29}
\newcommand{\alphaphasediscontleft}{0.30}
\newcommand{\alphaphasediscontinside}{0.10}
\newcommand{\alphaphasediscontright}{0.14}
\newcommand{\nstarsstellohonfull}{\num{3925090}}
\newcommand{\nstarsstellohonmaincuts}{\num{512048}}

\title[Large-scale phase spiral coherence in DR4]{
Evidence of large-scale coherence of the phase spiral in \gaia\ DR4
}

\author[P. Yamsiri et al.]{
Pavadol Yamsiri,\(^{1}\)\thanks{Email: pyam4330@uni.sydney.edu.au}
Alejandra Recio-Blanco,\(^{2}\)
Thor Tepper-Garcia,\(^{1}\)
Joss Bland-Hawthorn,\(^{1}\)
\newauthor
Pedro A. Palicio,\(^{2,3,4}\)
Dennis Stello,\(^{5,1}\)
and Marc Hon\(^{6}\)
\\
\(^{1}\)Sydney Institute for Astronomy, School of Physics, A28, The University of Sydney, Sydney, 
NSW 2006, Australia \\
\(^{2}\)Universit\'e C\^ote d'Azur, Observatoire de la C\^ote d'Azur, CNRS, Laboratoire Lagrange, Bd de l'Observatoire, CS 34229, 06304 Nice Cedex 4, France \\
\(^{3}\)Instituto de Astrof\'isica de Canarias, E-38205 La Laguna, Tenerife, Spain\\
\(^{4}\)Universidad de La Laguna, Dpto. Astrof\'isica, E-38206 La Laguna, Tenerife, Spain \\
\(^{5}\)School of Physics, University of New South Wales, Sydney, NSW 2052, Australia \\
\(^{6}\)Department of Physics, National University of Singapore, Singapore 117551, Singapore
}

\date{Accepted ---. Received ---; in original form ---}

\pubyear{\date{year}}

\begin{document}
\label{firstpage}
\pagerange{\pageref{firstpage}--\pageref{lastpage}}
\maketitle

\begin{abstract}
The \gaia\ phase spiral in the vertical 
phase space of Milky Way disc stars, encodes the disc's perturbation history
and vertical potential. 
Previous studies of its spatial variation have been limited by the 
coverage and precision of earlier data releases. Using
\gaia\ DR4 and a phase spiral fitting algorithm, we
map the phase spiral's amplitude, orientation and scale factor across 
guiding radii of $2\text{--}12~\si{\kilo\parsec}$, the widest range to
date. The amplitude map reveals three coherent ridges at
guiding radii $R_{\rm g} \approx 6$, $8$ and $\SI{10}{\kilo\parsec}$, with the outermost
ridge spanning $\sim \SI{8}{\kilo\parsec}$ in arc length.
The two outer ridges appear to coincide with the moving groups,
potentially linking them to the phase spiral. The phase-spiral orientation field 
varies smoothly and approximately linearly in both guiding radius $R_g$ and 
conjugate azimuthal angle $\theta_{\phi}$, with a radial gradient of 
$40~\mathrm{deg}/\si{\kilo\parsec}$ to $50~\mathrm{deg}/\si{\kilo\parsec}$. A phase discontinuity near
$R_g \approx \SI{7}{\kilo\parsec}$ divides the disc into kinematically distinct 
populations. Winding times inferred from the ridge separations are 
$\SIrange{0.6}{1}{\giga\year}$, broadly consistent with the penultimate 
pericentre passage of the Sagittarius dwarf when it was a sufficiently massive perturber ($\sim 10^{10}~{\rm M}_{\odot}$).
Four independent amplitude measurement methods yield broadly consistent maps.
In the Solar neighbourhood, a spiral in mean stellar mass was observed approximately
following the spiral seen in number density.
The results suggest that the phase spiral is a large-scale, coherent feature of 
the Milky Way disc, favouring a dominant large-scale perturbation over 
purely localised excitation mechanisms.
\end{abstract}


\section{Introduction}\label{sec:intro}
The second \gaia\ data release \citep[DR2;][]{GaiaMission2016, GaiaDR22018} led to the
discovery of a spiral pattern in the distribution of stars in the vertical phase space
$z-V_{z}$ of the local Solar neighbourhood (SN) by \citet{Antoja2018}. This feature,
now commonly referred to as the \gaia\ phase spiral, has since motivated extensive research
into its origin and evolution. The phase spiral is understood to be the signature of an
incomplete phase mixing process induced by a perturbation to the Milky Way (MW) disc in
the past. The perturbation caused the vertical distribution of the disc to be out of
equilibrium and as the disc settles, the perturbed distribution traces out a spiral
in the $z-V_{z}$ plane.
The \gaia\ phase spiral is of great interest as it is both a fossil record of the MW's
perturbation history and a useful probe of the MW's vertical potential. Proposed
sources of this perturbation include direct satellite interactions with the Sagittarius dwarf
\citep[Sgr \; e.g.][]{BinneySchonrich2018,Laporte2018, Laporte2019, JBHTTG2021, HuntBillion2021, Banik2022, Banik2023},
the buckling of the MW's central stellar bar \citep{BarBuckling2019}, dark matter (DM)
wakes induced by merger events \citep{Laporte2019, GrandDMWake2023}, misaligned gas accretion
\citep{WangGasAccretion2026}, or a series of
stochastic kicks by DM subhaloes \citep{TremaineKicks2023, Gilman2025} or a clumpy
interstellar medium \citep[ISM;][]{ThorPhaseSpiral2025}\footnote{See \citet{HuntVasilievReview2025} for a recent review.}.

Currently, there is no strong consensus on which origin scenario is the dominant
mechanism, with multiple mechanisms likely playing an important role in both the
formation and evolution of the phase spiral. Indeed, studies focusing on a single
mechanism are able to reproduce only a subset of the observed properties of the
phenomenon. The picture is also additionally complicated by the presence of a turbulent ISM.
\citet{ThorPhaseSpiral2025} showed in an idealised simulation
that satellite induced phase spirals can be washed out by interactions with turbulent,
clumpy gas, leading to spatially intermittent phase spirals contrasting the large-scale
phase spiral coherence in pure N-body simulations by \citet{HuntBillion2021, HuntRadialSpirals2024}.
This is presumably related to the effect described by \citet{TremaineKicks2023} who show that
small scale kicks by objects like subhaloes or giant molecular clouds can destroy the
phase spiral on the order of $\lesssim \SI{1}{\giga\year}$.

Thus, a possible discriminant between the proposed scenarios is the extent and presence of the
phase spiral across the MW's disc. On the one hand, a single large-scale perturbation
such as that induced by Sgr may produce large-scale correlations in the orientation and
amplitude of phase spirals across different regions in the MW's disc. On the other hand,
more localised perturbation scenarios may lead to a lesser degree of spatial coherence.

To date, a number of studies have explored the variations of the phase spiral across
the MW's disc using \gaia\ data. Using \gaia\ data release DR3 \citep{GaiaDR32023}, \citet{HuntDR32022}
discovered the presence of potential two-arm spirals in the inner MW in addition to
the by-then already known one-arm spirals in the Solar neighbourhood and outer disc.
Other studies have shown large-scale and coherent patterns in the phase or orientation
of phase spirals \citep{Widmark2026}, amplitude \citep{FrankelZebra2023, Alinder2023, Alinder2024, Tavangar2026b}
and winding times \citep{FrankelZebra2023, DarraghFordESCARGOT2023, Antoja2023, Widmark2026}
across their samples.

These studies have been previously limited by the spatial coverage and precision of the
available \gaia\ DR2 and DR3 catalogues, collectively probing from approximately $\SIrange{5}{13}{\kilo\parsec}$
in Galactocentric radius and $\SIrange{5}{11}{\kilo\parsec}$ in guiding radius or
equivalently about $\SIrange{1200}{2500}{\kilo\parsec\kilo\meter\per\second}$ in angular momentum.
The recent \gaia\ data release 4 (DR4),
based on 66 months of observations compared to 34 months for DR3 \citep{GaiaDR32023},
has shown a massive improvement in the precision of astrometric measurements with 
parallax uncertainties going from $\SIrange{15}{25}{\micro\arcsecond}$ in DR3 to $\SIrange{5}{10}{\micro\arcsecond}$ in DR4,
and proper motion uncertainties going from $\SIrange{20}{30}{\micro\arcsecond\per\year}$ in DR3
to $\SIrange{5}{10}{\micro\arcsecond\per\year}$ in DR4 for sources with magnitude $6 \lesssim G \lesssim 12$ \citep{GaiaDR42026}.
Additionally, the number of sources with reliable radial velocity measurements will increase
from approximately 34 million to more than 80 million, providing a more than $2.3$ times
larger sample. This enables a more comprehensive study of the phase spiral
across the disc by improving the reliability of measurements in both well-explored regions
while extending reliable measurements into regions that were previously poorly sampled.

In this work, we exploit the newly available data in \gaia\ DR4 to investigate the
spatial variation of the phase spiral across an extended region of the MW's disc,
building upon previous studies using \gaia\ DR2 and DR3. We aim to characterise the
large-scale spatial variations in the phase spiral's amplitude, orientation and other
morphological properties to a higher precision and spatial extent than previously possible
with the earlier data releases.
To this end, we develop a new implementation of the phase spiral model introduced by
\citet{Alinder2023, Alinder2024} while making a few modifications to their fitting procedure.
We further compare our measurements with those obtained using alternative methods to
test that the recovered spatial structures can be consistently found across different approaches.
Phase spirals have also been observed in various stellar properties like mean metallicity,
mass and age \citep{Alinder2023, Frankel2025}. We combine asteroseismic masses from \citet{HonStello2026} with
kinematics from \gaia\ DR4 to study the phase spiral in mean stellar mass and its relation to the number density phase spiral.

We make our fitting code publicly available at \url{https://github.com/pavyamsiri/phasmix}
in order to facilitate reproducibility and enable direct comparisons with other methods.

This paper is structured as follows: the phase spiral model and fitting procedure are
described and characterised in Sec.~\ref{sec:model}. Sec.~\ref{sec:selection} describes
how our sample is selected and processed, then in Sec.~\ref{sec:results} we apply our
fitting procedure to characterise the phase spiral across the MW and show our results.
In Sec.~\ref{sec:discussion} we examine the implications of our results, compare them with
previous studies and explore possible connections between the observed structures and other
features. Finally, we summarise and conclude our findings in Sec.~\ref{sec:conclusion}.

\section{The Phase Spiral Model}\label{sec:model} 
A variety of methods have been developed to model and characterise the morphology of the \gaia\ phase spiral.
\citet{FrankelZebra2023} examined the phase spiral in vertical angle-frequency space $\theta_{z}-\Omega_{z}$ where the spiral pattern seen
in $z-V_{z}$ transforms into approximately straight line ridges which enables the measurement of winding time and amplitude. In contrast,
\citet{Alinder2023, Alinder2024} developed a relatively simple phenomenological model of the phase spiral allowing its amplitude and orientation
to be measured. 
Building on a series of earlier studies \citep[e.g.][and references therein]{Widmark2022b},
\citet{Widmark2026} present a model that simultaneously constrains the scaling of the
vertical gravitational potential and the spiral's winding, rotation (phase), and amplitude.

\citet{Tavangar2026a, Tavangar2026b} use a basis function expansion
to model the phase spiral, offering a potentially more flexible approach.
Other methods include the \texttt{ESCARGOT} framework by \citet{DarraghFordESCARGOT2023}, a ridge finding approach by \citet{Antoja2023}, a Fourier
decomposition based method by \citet{ThorPhaseSpiral2025} among many others.
However, the diversity of modelling approaches complicates direct comparisons between studies as quantities such as the phase spiral's amplitude
may be defined or measured differently across methods, a challenge highlighted by the discussions presented in \citet{Workshop2026}.

For our study, we adopt the phase spiral model and fitting procedure first developed by \citet{Alinder2023}
and subsequently expanded upon by \citet{Alinder2024}. This method was built upon
the foundational modelling approaches of \citet{Widmark2021b} and \citet{Guo2022}.
This model provides a relatively simple parameterisation of the phase spiral in the $z-V_{z}$
vertical phase plane allowing phase spiral amplitude, orientation and
the scaling between the velocity $V_{z}$ and height $z$ in the vertical velocity distribution
to be characterised within a common framework.

Although \citet{Alinder2024} expanded the model to allow for two-armed phase spirals,
we elect to restrict the method and following analysis to one-arm phase
spirals. This is because one-arm phase spirals are more dominant in the MW \citep{HuntBillion2021, HuntDR32022}
compared to the two-arm spirals, which are found mostly in the inner disc, but also due to
limitations with our current implementation of \citet{Alinder2023}'s model.

\subsection{Description of the Model} 
We will briefly describe the model below, deferring a more
detailed description of the model and method to Appendix~\ref{appendix:model_details}.

In this model, the vertical phase space distribution is decomposed into a spiral perturbation sitting atop a smooth background,
\begin{equation}
	N(z, V_{z}) \approx P(z, V_{z}) \cdot B(z, V_{z}) \, .
	\label{eqn:model_product}
\end{equation}
where $N(z, V_{z})$ is the observed distribution, $P(z, V_{z})$ is the parameterised
phase spiral perturbation relative to the background $B(z,V_{z})$ which is a non-parametric
background.

The perturbation is modelled in $(r_{\mathrm{ps}}, \theta_{\mathrm{ps}})$,
the polar coordinates of the scaled vertical phase plane $(z, V_{z}/S)$:
\begin{equation}
	P(z, V_{z}) = P(r_{\mathrm{ps}}, \theta_{\mathrm{ps}})
	= 1 + \alpha \cdot g(r_{\mathrm{ps}})
	\cos\left(\theta_{\mathrm{ps}} - \phi_{s}(r_{\mathrm{ps}}) - \theta_{0}\right) \, .
	\label{eqn:widmark_perturbation_form}
\end{equation}
where $\alpha$ is the perturbation's dimensionless amplitude, $g(r_{\mathrm{ps}})$ is a flattening
function that suppresses the perturbation towards the centre of the phase plane,
$\phi_s(r_{\mathrm{ps}})$ describes the spiral's winding and $\theta_{0}$ is a constant phase offset.
The winding is described implicitly by
\begin{equation}
	r_{\mathrm{ps}} = b \phi_s + c\phi_s^2 \label{eqn:winding_eqn}
\end{equation}
where $b$ and $c$ are the linear and quadratic winding parameters, respectively.

In the scaled plane, $r_{\mathrm{ps}}$ is the distance from the origin
and $\theta_{\mathrm{ps}}$ is the angle from the positive $z$-axis.
Curves of constant $r_{\mathrm{ps}}$ are ellipses in the original
$(z, V_{z})$ plane. The coordinates are defined by
\begin{align}
    r_{\mathrm{ps}}      &= \sqrt{z^2 + \frac{V_{z}^2}{S^2}} \label{eqn:phase_distance} \\
    \theta_{\mathrm{ps}} &= \mathrm{arctan2}\left(V_{z}, S \cdot z\right) \label{eqn:phase_angle} \, .
\end{align}
where $S$ is the scale factor that encodes the relative scaling between the $z$ and $V_{z}$
axes. The units of $z$ are assumed to be in $\si{\kilo\parsec}$ and $V_{z}$ is assumed
to be in $\si{\kilo\meter\per\second}$ which means that $r_{\mathrm{ps}}$ has units of length
$\si{\kilo\parsec}$ and $S$ has units of $\si{\kilo\meter\per\second\per\kilo\parsec}$.

Hence the model is characterised by six free parameters: the amplitude $\alpha$,
the linear and quadratic winding parameters $b$ and $c$, the phase offset $\theta_{0}$,
the scale factor $S$ relating the $z$ and $V_{z}$ axes and the central flattening radius
$\rho$. Their adopted ranges are given in Table~\ref{tab:prior}.

\begin{table*}
\centering
\begin{tabular}{lccp{4cm}l}
\toprule
Name & min & max & Description & Unit \\
\midrule
$\alpha$ & 0 & 1 & Amplitude of spiral pattern & -- \\
$b$ & 0.005 & 0.1 & Linear winding parameter & $\si{\kilo\parsec\per\radian}$ \\
$c$ & 0.0 & 0.004 & Quadratic winding parameter & $\si{\kilo\parsec\per\radian\squared}$ \\
$\theta_0$ & $-\pi$ & $\pi$ & Angle offset & rad \\
$S$ & 20 & 120 & Scale factor & $\si{\kilo\meter\per\second\per\kilo\parsec}$ \\
$\rho$ & 0 & 0.18 & Flattening function distance & $\si{\kilo\parsec}$ \\
\bottomrule
\end{tabular}
\caption{The six parameters characterising the perturbation and their adopted ranges,
based on \citet{Alinder2023} and \citet{Alinder2024}.
}
\label{tab:prior}
\end{table*}
\subsection{Fitting Process}\label{sec:fitting} 
The six free parameters of the model are determined by the following fitting procedure.

Given a distribution of stars on the $z-V_{z}$ plane, we bin the sample into
a 2D histogram in which $N_{ij}$ is the number of stars in the bin with
indices $i$ and $j$ along the $V_{z}$ and $z$ axes, respectively.
The chosen convention is that the $z$-axis is indexed by the column $j$ (horizontal)
and the $V_{z}$ axis by the row $i$ (vertical).
The choice of bin width and the extent of the region considered will be specified
separately for each dataset. Stars which fall outside of the considered phase-space region
are discarded.

From these histograms, we construct the background $B(z, V_{z})$ and perturbation $P(z, V_{z})$
by the process of background refinement which can be summarised as
(see Appendix~\ref{appendix:model_details} for a more thorough description):
\begin{enumerate}
\item{Estimate an initial background $B_{0}$ from the observed stellar distribution.}
\item{Find the best fitting spiral perturbation to $B_{0}$ to get $P_{0}$ using maximum likelihood
estimation (MLE). This gives the first accepted pair $(P_{0}, B_{0})$.}
\item{Propose a new background $B_{n+1}$ based on the current accepted perturbation $P_{n}$.}
\item{Find the best fitting spiral perturbation $P_{n+1}$ to the background $B_{n+1}$, using
$P_{n}$ as one of the starting guesses.}
\item{Calculate the difference in the likelihood between the current accepted pair and
the candidate pair
$(P_{n+1}, B_{n+1})$. If the likelihood increases, accept the candidate. Repeat the process
until a candidate fails to improve the log-probability or 50 refinement iterations have been
performed, then return the last accepted pair.
}
\end{enumerate}

The log-likelihood $\mathcal{L}$ used for the procedure is given in \citet{Alinder2023} to be
\begin{equation}
\ln{\mathcal{L}} = -\frac{1}{2}\sum_{ij}
\frac{\mathrm{mask}_{ij}^{2} \cdot {\left(N_{ij} - P_{ij} \cdot B_{ij}\right)}^{2}}
{P_{ij} \cdot B_{ij}} \label{eqn:likelihood}
\end{equation}
where $N$ is the observed count, $B$ is the background and $P$ is the
perturbation. The subscripts $ij$ indicate that these quantities are evaluated at the
centre of the bin indexed by $ij$.

There is also a mask term which weighs contributions from the sparsely populated outer
regions less to limit the effect of noise in the fitting.
The mask is given by
\begin{equation}
\mathrm{mask}(z, V_{z}) =
-\mathrm{sigm}\left(
    {\left(\frac{z}{\SI{1}{\kilo\parsec}}\right)}^{2}
    + {\left(\frac{V_{z}}{\SI{40}{\kilo\metre\per\second}}\right)}^{2}
    - 1
\right)
+ 1 \label{eqn:alinder_mask}
\end{equation}
where $\mathrm{sigm}$ refers to this sigmoid function
\begin{equation}
\mathrm{sigm}(x) = \frac{1}{1 + e^{-x}} \label{eqn:pure_sigmoid}.
\end{equation}
The exact scalings for the mask are adopted from \citet{Alinder2023}.

The perturbation's parameters are chosen by using a global optimiser, such as a differential
evolution optimiser, to maximise the
likelihood and prior. This is in contrast to \citet{Alinder2023} who instead used a
Markov chain Monte Carlo (MCMC) sampler. This was chosen mainly for performance reasons.

We compare this implementation with \citet{Alinder2023}'s results in Appendix~\ref{appendix:alinder_comparison}.
We also investigated how effective the model is at recovering known parameters from
generated mock data in Appendix~\ref{appendix:parameter_recovery}.

The phase spiral model and fitting procedure described in this section are implemented
in the \texttt{phasmix} Python package,
which is publicly available on GitHub at \url{https://github.com/pavyamsiri/phasmix}.

\subsection{Interpretation of Model Parameters}\label{sec:param_interpretation} 
Although the phase spiral model is parameterised by six free parameters, many of the
parameters share a degeneracy. In particular the winding parameters $b, c$ and the angle
offset $\theta_{0}$ share a degeneracy that is only broken within the central regions
of the phase plane which can be smoothed out by the flattening function $g(r_{\mathrm{ps}})$. The rotation
of the phase spiral is hence poorly described by $\theta_{0}$ alone. \citet{Alinder2023}
have proposed a new angle called the model phase $\theta_{0,\mathrm{model}}$ which
is defined as
\begin{equation}
\theta_{0,\mathrm{model}} = \phi_{s}(\SI{500}{\parsec}) + \theta_{0} \label{eqn:model_phase}
\end{equation}
which is the angle which maximises the cosine term in Eqn.~\ref{eqn:widmark_perturbation_form}
at a phase distance of $r_{\mathrm{ps}} = \SI{500}{\parsec}$. This quantity provides a consistent measure
of the phase at a common reference point and can be compared between different phase
spiral fits. To avoid confusion with the various other uses of the term ``phase'', we
hereafter refer to the model phase as the phase spiral's orientation angle.

The amplitude $\alpha$ is a direct measure of the phase spiral's strength compared to the
smooth background while the scale factor $S$ is the relative scaling between the $z$
and $V_{z}$ axes and is physically related to the vertical potential and is seen to vary
radially by \citet{Laporte2019, Li2021, BlandHawthorn2019}.

The flattening function distance $\rho$ serves mainly as a nuisance parameter in the fitting
procedure. It determines the phase distance over which the flattening function $g(r_{\mathrm{ps}})$
suppresses the spiral pattern toward the centre of the phase plane. We therefore do not
impose a direct physical interpretation on $\rho$. In practice, we also find that $\rho$
is typically weakly constrained with broad uncertainties and
so it is used mainly as part of the fitting process.


\section{Data Selection}\label{sec:selection} 
We select stars from \gaia\ DR4 \citep{GaiaDR42026} that have full 6D phase space data,
totalling about $\nstarsdrfourfull$ stars, an increase by a factor of $2.4$ over the $\nstardrthreefull$
stars with full kinematics in DR3.
The radial velocities \citep{Sartoretti2026}, proper motions, on-sky positions are taken from the \gaia\ archive,
while distances were computed from \gaia\ DR4 corrected parallaxes \citep{Hernandez2026, Lindegren2026}
as in \citet{Palicio2026}, following the methodology of \citet{BailerJones2021}.

We apply only a few quality cuts in order to maximise our ability to measure the phase
spiral across the disc. In particular, we remove stars that have a relative distance error
greater than $5\%$, that is, $r_{84} - r_{16} > 0.1 r_{50}$ where $r_{16}, r_{50}$ and $r_{84}$
are the \nth{16}, \nth{50} and \nth{84} percentiles of the distance posterior distribution, respectively.
Additionally, as the phase spiral is predominantly a disc feature, we want to restrict our analysis to stars
with heights $|z| < \SI{1}{\kilo\parsec}$ and vertical velocities $|V_{z}| < \SI{60}{\kilo\meter\per\second}$.
These cuts will also define the extent of our vertical phase space grid that we will use
during fitting but will also aid in removing contamination from halo stars. Aside from these
cuts we also eliminate stars that have orbits that rotate opposite to the MW's rotation.

We find that these cuts are sufficient for this type of analysis although we have
tested our techniques on a sample with stricter cuts in Appendix~\ref{appendix:stricter_cuts},
and found that these cuts do not materially change the results, only really serving to limit
the spatial extent of the sample and reduce the number of stars in more sparse regions.

\begin{figure*}
\begin{center}
\includegraphics[width=2\columnwidth]{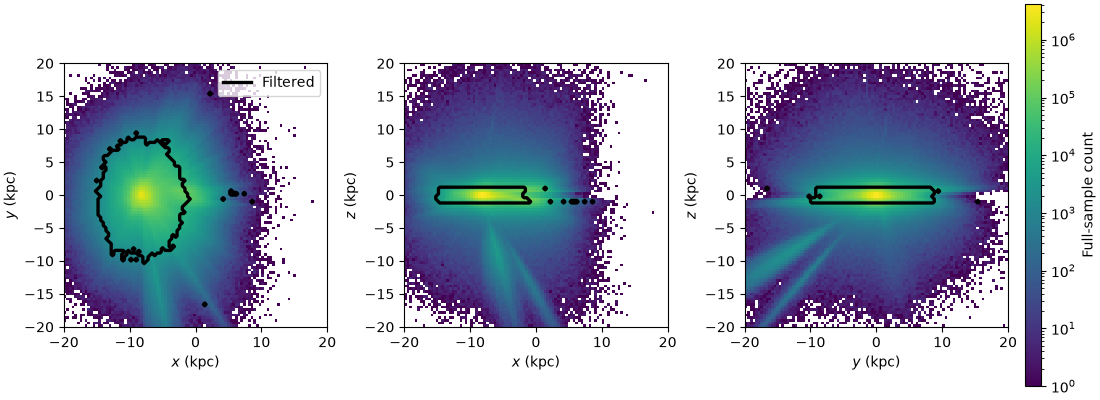}
\end{center}
\caption{The distribution of the full \gaia\ DR4 kinematic subsample in the $x-y$
projection (leftmost panel), $x-z$ projection (middle panel) and $y-z$ projection (rightmost panel).
A solid contour indicates the extent of the filtered sample used in this work across all
three projections.
}\label{fig:dr4_selection_sample}
\end{figure*}

Under these cuts, we arrive at $\nstarsdrfourmaincuts$ stars in our sample which is $\nstardrfourmainoverthreeratio$ times the number
of stars in DR3 if we applied the same cuts. Appendix~\ref{appendix:dr3_maps} shows the
results of applying our analysis to DR3 instead of DR4.
Fig.~\ref{fig:dr4_selection_sample} shows the full sample's number count maps.
A solid contour marks the extent of the filtered sample in each projection.
Without any quality cuts, the full sample exhibits several artefacts, especially high
density rays extending out of the plane. These rays are almost certainly the result of
stars from the Small Magellanic Cloud (SMC) and Large Magellanic Cloud (LMC) having poor
parallaxes and not matching well with the priors used, as seen before in \gaia\ EDR3 by
\citet{BailerJones2021}. The inclusion of the quality cuts helps to mitigate much of the
LMC and SMC stars.

\subsection{Coordinate Frame}\label{sec:coordinate_frame} 
We adopt a right-handed Galactocentric coordinate system centred on the Galactic centre (GC), following the convention implemented in
\texttt{Astropy} \citep{Astropy2013, Astropy2018, Astropy2022}.
The Sun is located at $(x_{\odot}, y_{\odot}, z_{\odot}) = (-R_{\odot}, 0, z_{\odot})$ where
$R_{\odot} = \sqrt{d_{\odot}^2 - z_{\odot}^2}$ is the cylindrical Galactocentric radius of the Sun,
$d_{\odot} = \SI{8.277}{\kilo\parsec}$ is the Sun to GC distance \citep{GravityCollab2022}
and $z_{\odot} = \SI{20.8}{\parsec}$ is the Sun's height off the midplane \citep{BennettBovy2019}.
The positive $x$-axis points to the GC from the Sun's position, and the positive $y$ and $z$
axes point towards Galactic longitude $l = 90^{\circ}$ and the north Galactic pole $(b = 90^{\circ})$,
respectively. With this convention, the cylindrical azimuth $\phi$ is decreasing with the
MW's rotation (i.e., $\phi$ decreases clockwise)
meaning that prograde orbits have negative azimuthal velocities $V_{\phi} < 0$ and hence negative angular momenta $L_{z} < 0$.
We adopt a Solar velocity of $(V_{R},V_{\phi},V_{z})=(-11.1,-251.5,8.6)~\si{\kilo\meter\per\second}$
in Galactocentric cylindrical coordinates, where the radial velocity component follows
\citet{Schonrich2010}, while the azimuthal and vertical components are derived from the proper motion
of Sgr A* measured by \citet{ReidBrunthaler2020} combined with the Sun to GC distance from \citet{GravityCollab2022}.

In later analysis we will also utilise models of the MW potential which we normalise to
a circular velocity of $V_{c}(R_{\odot})=\SI{239.26}{\kilo\meter\per\second}$ at the Solar radius $R_{\odot}$.
This is the inferred circular velocity from our adopted total Solar azimuthal velocity and the Solar peculiar
azimuthal velocity of $V_{\phi,\odot,\mathrm{pec}}=\SI{12.24}{\kilo\meter\per\second}$ measured
by \citet{Schonrich2010}.

\subsection{Action-Angle Coordinates}\label{sec:action_angle} 
Instead of studying stars in cells grouped by their spatial position in the Galaxy, we will
instead opt to bin them according to their azimuthal action-angle coordinates. This is
because spatially selected samples can group stars that may have very different
orbital properties together purely due to their present proximity which can obscure
coherent structures in vertical phase space. In contrast, action-angle coordinates describe
stars in terms of approximately conserved actions $\mathbf{J}$ and conjugate angles $\mathbf{\theta}$,
which serve as orbital labels which can be used to group stars with similar orbits
together\footnote{Actions are approximately conserved in slowly varying axisymmetric
potentials but can still be useful as orbital tags in non-axisymmetric potentials.}.
Previous studies have demonstrated that grouping stars into cells of azimuthal action-angle
coordinates $J_{\phi}$ and $\theta_{\phi}$ can make the phase spiral appear more prominent
at least in number density \citep[e.g.,][]{HuntDR32022, Alinder2023, Tavangar2026b}.
We examine the effects of this choice of coordinate system by comparing our results
with those obtained in the more conventional Galactocentric $(x, y)$ plane in Appendix~\ref{appendix:physical_maps}.

Although actions are useful orbital labels, we choose to express the azimuthal action $J_{\phi}$
in terms of the more intuitive guiding radius $R_{g}$.
The azimuthal action $J_{\phi}$ is equivalent to the angular momentum $L_{z}$ which can
be related to the guiding centre radius $R_{g}$ through
\begin{equation}
	|J_{\phi}| = |L_{z}| = R_{g} V_{c}(R_{g}) \label{eqn:guiding_radius}
\end{equation}
where $V_{c}(R_{g})$ is the circular velocity given by the MW's potential at the guiding radius $R_{g}$.
We obtain $R_{g}$ numerically by pre-computing $|L_{z}|$ for a grid of $R_{g}$ values and
then utilising interpolation and inverting the relation.

Action-angle coordinates can only be computed with respect to some assumed axisymmetric potential.
Throughout this work we will use the potential presented in \citet{McMillan17} which
we normalise such that it has a circular velocity
of $\SI{239.26}{\kilo\meter\per\second}$ at the Solar radius
$R_{\odot} \approx \SI{8.277}{\kilo\parsec}$\footnote{In our coordinate frame, $R_{\odot} = \sqrt{8.277^2 - 0.0208^2}~\si{\kilo\parsec}$
but this is practically the same as $R_{\odot} = \SI{8.277}{\kilo\parsec}$.}.
The coordinates and corresponding orbit frequencies are then calculated using the \agama\
library \citep{Agama} on our sample.
We also investigate the sensitivity of our results to the assumed Galactic potential
in Appendix~\ref{appendix:different_potential}, finding that our findings do not
significantly change under a different model of the MW potential.

\subsubsection{Identifying Potential Artefacts} \label{sec:potential_artefacts} 
\begin{figure*}
\begin{center}
\includegraphics[width=2\columnwidth]{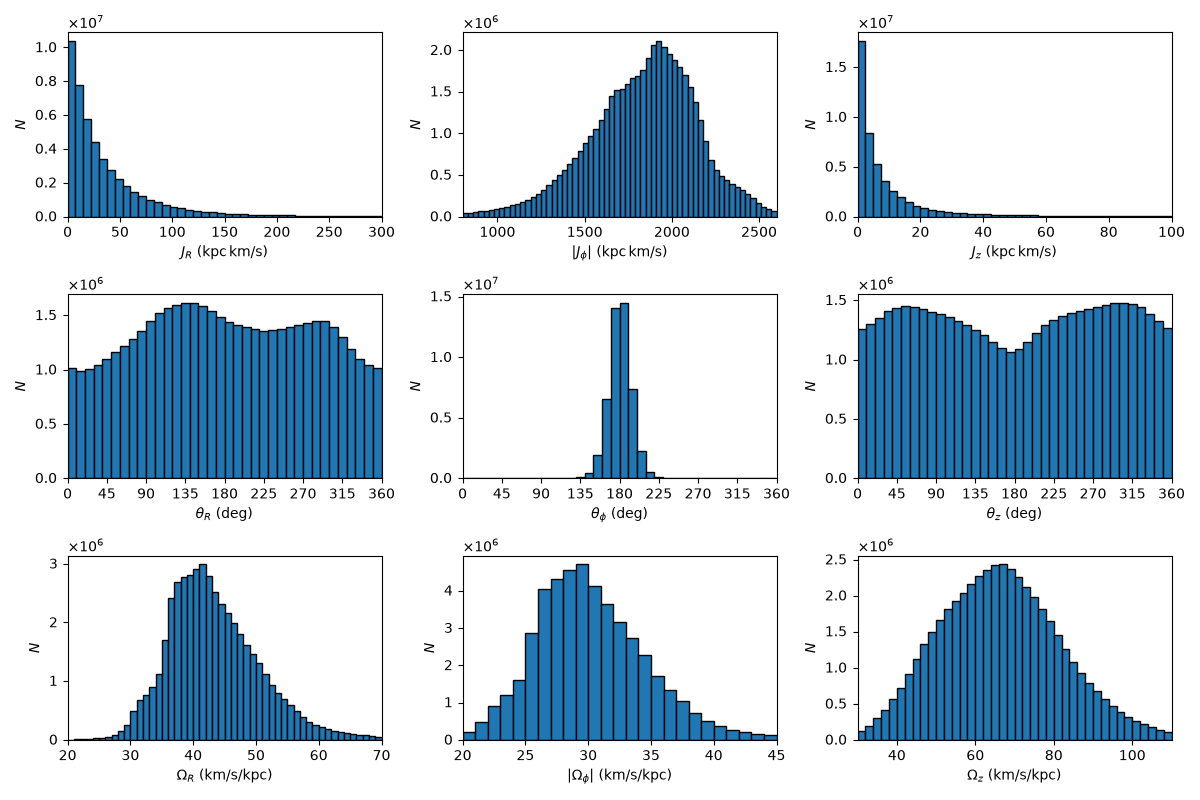}
\end{center}
\caption{
The top row shows the distribution of stars in the actions $(J_{R}, |J_{\phi}|, J_{z})$
from left to right. The middle row shows the distribution in the angles
$(\theta_{R}, \theta_{\phi}, \theta_{z})$ and the bottom row shows the distribution in
the orbital frequencies $(\Omega_{R}, |\Omega_{\phi}|, \Omega_{z})$.
The absolute values of the azimuthal action and frequency are shown so that prograde
orbits have positive values, as both quantities are negative for prograde motion under
our adopted coordinate convention. Retrograde orbits are discarded and so do not influence
the distribution.
}\label{fig:dr4_action_angle_distribution}
\end{figure*}

We first examine the distribution of action-angle coordinates and orbit frequencies of our
sample to identify any potential selection biases that are inherent or that may have been
introduced by the action-angle coordinate calculation. The distributions of the actions
$(J_{R}, J_{\phi}, J_{z})$, their conjugate angles
$(\theta_{R}, \theta_{\phi}, \theta_{z})$\footnote{
Under our adopted conventions and in the epicyclic approximation,
$\theta_{R}=\SI{0}{\degree}$ and $\theta_{R}=\SI{180}{\degree}$
correspond to stars at their pericentres and apocentres, respectively.
Similarly, $\theta_{z}=\SI{0}{\degree}$ and $\theta_{z}=\SI{180}{\degree}$
correspond to midplane crossings with positive and negative vertical
velocities, respectively. The azimuthal angle $\theta_{\phi}$
represents the azimuth of the guiding centre and coincides with
the cylindrical azimuth $\phi$ for circular orbits.
},
and the corresponding orbital frequencies $(\Omega_{R}, \Omega_{\phi}, \Omega_{z})$ are shown
in Fig.~\ref{fig:dr4_action_angle_distribution}. Note that for a system in dynamical equilibrium that
is fully phase mixed, the distribution function depends on only the actions $\mathbf{J}$,
meaning their angles are uniformly distributed, however, spatially restricted samples
may exhibit biases, which we will discuss here.
The radial conjugate angle $\theta_{R}$ is distributed approximately uniformly but exhibits noticeable bimodality.
This is consistent with the spatial selection effects discussed by \citet[Fig.~4]{McMillanAngles11},
who demonstrated that spatially restricted samples preferentially contain stars at
particular phases of their radial orbits depending on their guiding radii. In particular,
stars with guiding radii smaller than the Solar radius are preferentially observed closer
to their apocentre, whereas those with larger guiding radii are preferentially observed
closer to pericentre. The superposition of these populations can create a bimodality
with their relative contributions influenced by the declining density of the disc with
radius.
The angle $\theta_{z}$ has a noticeable drop in its number count when the angle is about
$0^{\circ}$ and $180^{\circ}$ which is likely a result of extinction near the Galactic midplane.
The azimuthal conjugate angle $\theta_{\phi}$ in contrast to both
has a very localised distribution which is a result of the limited spatial coverage of the
sample.

The distribution of the azimuthal action $J_{\phi}$ or the angular momentum $L_{z}$ is
expected to peak near the Solar angular momentum, reflecting the higher concentration of
Solar neighbourhood stars in the \gaia\ sample. The radial and vertical action
distributions peak near zero and decline exponentially towards larger actions,
as expected for a dynamically cold disc.
Overall, the distributions are broadly consistent with a dynamically cold disc population
that is limited in coverage spatially, with no obvious additional artefacts attributable
to the action-angle calculation.

The frequencies have localised and approximately skew-Gaussian distributions which is consistent
with the spatial selection effects of the sample.

\subsubsection{Cartesian Representation} \label{sec:cartesian_projection} 
We express the azimuthal action-angle coordinates $(R_{g}, \theta_{\phi})$ in its Cartesian
representation $(X_{g}, Y_{g})$, defined by
\begin{align}
	X_{g} &= R_{g} \cos{\theta_{\phi}} \label{eqn:xg_formula} \\
	Y_{g} &= R_{g} \sin{\theta_{\phi}} \label{eqn:yg_formula}.
\end{align}
This representation is preferred over the polar projection as it allows the construction
of a grid of cells with uniform area and shape, whereas the area of cells in a regular polar
grid depends on the guiding radius. The grid will be used to examine the spatial
variation of the phase spiral in Sec.~\ref{sec:results}.

Before proceeding, we examine the stellar distribution in these coordinates to identify
any prominent structures or selection effects that may influence the results and analysis.

\begin{figure*}
\begin{center}
\includegraphics[width=2\columnwidth]{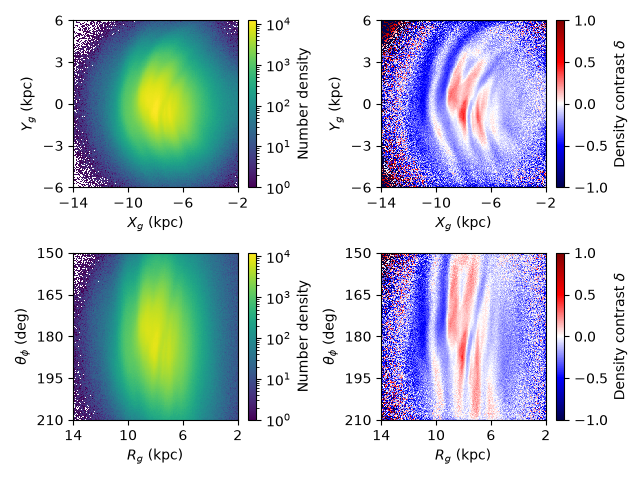}
\end{center}
\caption{
\textit{Top left}: The stellar number density distribution in the Cartesian action-angle plane $(X_{g}, Y_{g})$.
\textit{Top right}: The density contrast in the Cartesian action-angle plane $(X_{g}, Y_{g})$.
\textit{Bottom left}: The stellar number density distribution in the polar action-angle plane $(R_{g}, \theta_{\phi})$.
\textit{Bottom right}: The density contrast in the polar action-angle plane $(R_{g}, \theta_{\phi})$.
}\label{fig:guiding_radius_maps}
\end{figure*}

Fig.~\ref{fig:guiding_radius_maps} shows the stellar distribution in the Cartesian $(X_{g}, Y_{g})$
projection and polar $(R_{g}, \theta_{\phi})$ projections in both number density and
density contrast. For the Cartesian projection, we construct 2D histogram over
$X_{g} \in [-14, -2]~\si{\kilo\parsec}$ and $Y_{g} \in [-6, 6]~\si{\kilo\parsec}$ with a
bin width of $\SI{0.05}{\kilo\parsec}$ along both axes. For the polar projection, we use
bin widths of $\SI{0.05}{\kilo\parsec}$ in $R_{g}$ and ${0.25}^{\circ}$ in $\theta_{\phi}$
over the ranges $R_{g} \in [2, 14]~\si{\kilo\parsec}$ and $\theta_{\phi} \in [150^{\circ}, 210^{\circ}]$.
These ranges encompass at least $97\%$ of the sample and so should not impose any significant
biases or selection effects.

In order to highlight overdensities, we calculate the density contrast $\delta$ which is defined as
\begin{equation}
	\delta = \frac{N}{\tilde{N}} - 1 \label{eqn:density_contrast}
\end{equation}
where $N$ is the binned number stellar number count
and $\tilde{N}$ is the background density estimated by applying a Gaussian filter
to the binned distribution. We adopt a Gaussian smoothing scale of $\sigma = \SI{0.5}{\kilo\parsec}$
along both Cartesian axes. For the polar projection, we use smoothing scales of
$\sigma_{R_{g}} = \SI{0.5}{\kilo\parsec}$ and $\sigma_{\theta_{\phi}} = 1^{\circ}$.

Several prominent ridges can be seen in the density contrast and faintly in the raw number
count maps. These ridges appear to be the same ridges that were previously identified by
\citet{HuntRidges2020} in \gaia\ DR2 \citep[see also][]{yang26}. The physical interpretation of these ridges has been
debated, but they are likely not just the result of selection bias. \citet{KhoperskovRidges2020}
explored ridges in a similar space, the Cartesian form of $(R_{g}, \phi)$ where $\phi$ is
the spatial azimuth and proposed that these ridges are indications of the spiral arms.
\citet{HuntRidges2020} otherwise argues that these ridges do not trace the physical location
of the spiral arms but is rather a projection of the local moving groups, usually identified
in the in-plane velocity plane $(V_{R}, V_{\phi})$ into the action-angle $(X_{g}, Y_{g})$
plane. We investigate the connection between these kinematic structures and the properties
of the phase spiral across the disc later in Sec.~\ref{sec:moving_groups}.

\section{Results}\label{sec:results} 
To investigate the spatial variation of the phase spiral across the disc in the sample,
we divide the sample into cells in the Cartesian projection of the guiding centre plane
$(X_{g}, Y_{g})$, introduced in Sec.~\ref{sec:cartesian_projection}.
We adopt the same coordinate ranges as in that section, but use a coarser bin width of
$\SI{0.3}{\kilo\parsec}$ along both axes to increase the number of stars within each cell
available for fitting the phase spiral. In addition, cells with less than $1000$ stars
are discarded and not considered in further analysis.

Within each cell, we apply the method described in Sec.~\ref{sec:fitting}, to obtain an
amplitude, orientation and scale factor for the fitted phase spiral in each cell. We
choose to bin the stars into $100$ bins in the $z$-axis from $\SI{-1}{\kilo\parsec}$ to
$\SI{1}{\kilo\parsec}$ and $120$ bins in the $V_{z}$-axis from $\SI{-60}{\kilo\meter\per\second}$
to $\SI{60}{\kilo\meter\per\second}$. This discretisation gives bin widths of
$\SI{0.01}{\kilo\parsec}$ and $\SI{1}{\kilo\meter\per\second}$ in $z$ and $V_{z}$, respectively.
Appendix~\ref{appendix:collages} shows the observed and fitted phase spirals across the
chosen grid in the form of a collage.
\subsection{Parameter Maps}\label{sec:parameter_maps} 

\begin{figure}
\begin{center}
\includegraphics[width=0.8\columnwidth]{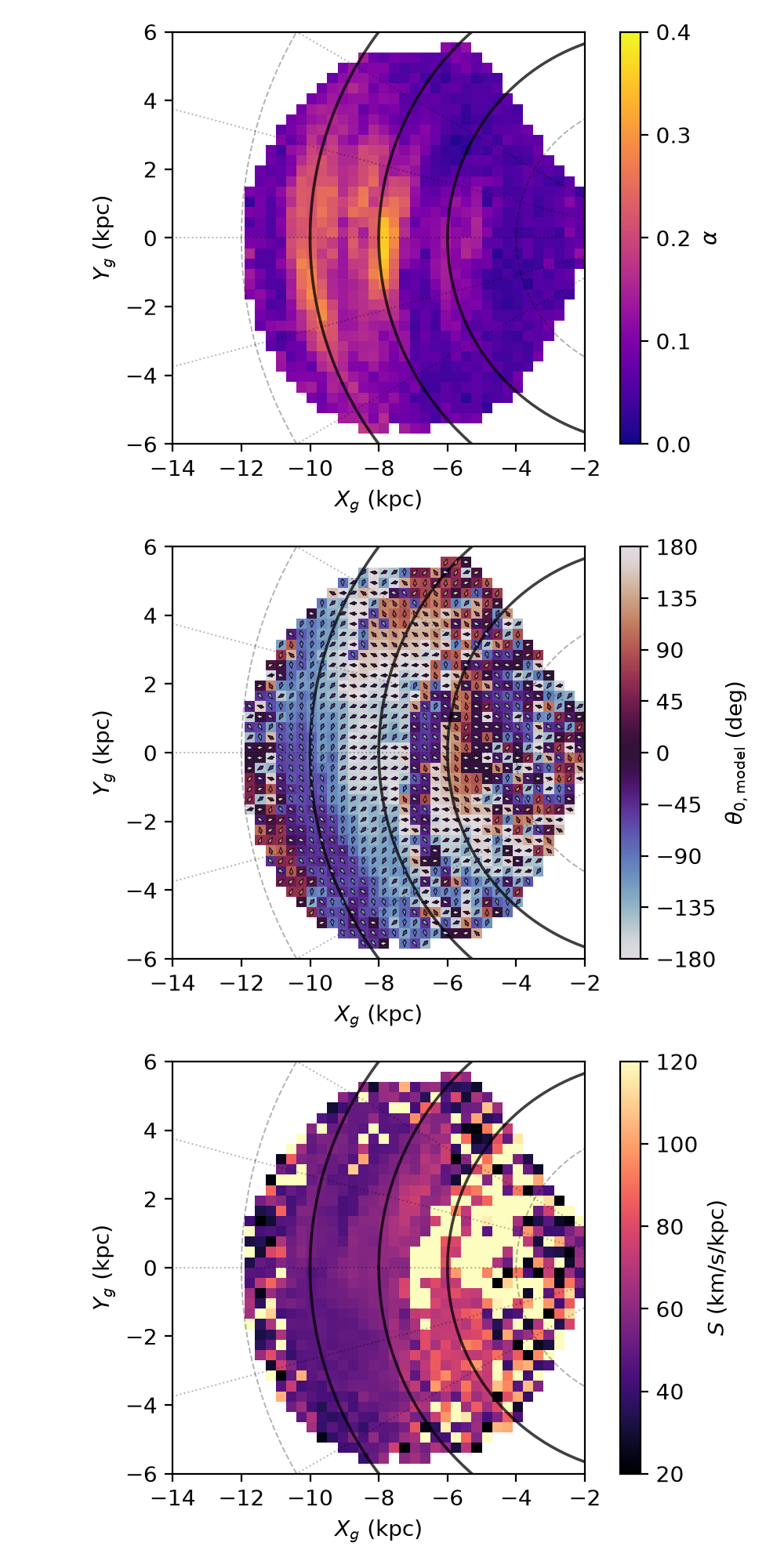}
\end{center}
\caption{
The fitted phase spiral parameters from the \citet{Alinder2023} model shown in the Cartesian
plane $(X_{g}, Y_{g})$.
\textit{Top}: The phase spiral amplitude $\alpha$.
\textit{Middle}: The phase spiral's orientation $\theta_{0,\mathrm{model}}$.
Arrows show the fitted orientation in each cell.
\textit{Bottom}: The phase spiral scale factor $S$.
All maps are overlaid with guiding lines of constant guiding radius $R_{g}$ and conjugate angle $\theta_{\phi}$.
The constant radius lines are separated by $\SI{2}{\kilo\parsec}$ and are represented by dashed lines,
except for the lines at $6, 8$ and $\SI{10}{\kilo\parsec}$ which are drawn as solid lines.
This is to highlight them as they lie close to features in the amplitude map.
The constant azimuth lines are dotted and are separated by $\SI{15}{\degree}$.
}\label{fig:dr4_alinder_maps}
\end{figure}

Maps of these three parameters are shown in Fig.~\ref{fig:dr4_alinder_maps}.
The valid region extends from $2$ to $\SI{12}{\kilo\parsec}$ in $X_{g}$ and almost the entire coordinate
range in $Y_{g}$, from $-6$ to $\SI{6}{\kilo\parsec}$.
The amplitude or $\alpha$ map (top panel) displays peaks forming ridges at approximately
$\SI{6}{\kilo\parsec}$, $\SI{8}{\kilo\parsec}$ and $\SI{10}{\kilo\parsec}$ in $R_{g}$,
along with a noticeable dip at $\SI{7}{\kilo\parsec}$ and a shallower one at
$\SI{9}{\kilo\parsec}$.
For ease of reference, we denote these ridges as R6, R8 and R10, respectively.
The strongest ridge appears to be R8 averaging an amplitude of $\sim 0.35$, while the second strongest is R10 
with an average amplitude of about $0.25$ and finally the innermost ridge, R6, has the weakest
amplitude at around $0.13$. The two outer ridges are consistent with previous studies
such as by \citet{FrankelZebra2023, Alinder2023, Widmark2026, Tavangar2026b} who show similar amplitude
peaks near these guiding radii ranges (see \citet{Tavangar2026b}'s Figure 4 for a comparison).
By visual inspection, R10 extends from approximately $(-9, -4)~\si{\kilo\parsec}$ to $(-9, 4)~\si{\kilo\parsec}$,
a span of $\sim \SI{8}{\kilo\parsec}$.

The orientation field (middle panel) shows both smooth radial and azimuthal variation across
the region. However, there is clear noise at extreme $R_{g}$. The noise at the outskirts is
most likely due to the low number of stars captured by the cell leading to a small amplitude
and an unconstrained orientation. Aside from that effect, there is also a distinct ridge
creating a discontinuity in the map at $\SI{7}{\kilo\parsec}$ spanning from $\SI{150}{\degree}$
to $\SI{210}{\degree}$, which we will from hereon call the phase discontinuity.
This seems to align with the dip in amplitude at the same guiding radius but the orientation
angle is not randomly distributed here like in the outskirts. This appears
to separate the plane into three different populations of phase spirals with different
orientation angle distributions.

The scale factor map (bottom panel) seems to be mostly radially dependent with very minor
azimuthal deviations. The map does show a plateau of high scale factor $S$ which is a
result of the fitting procedure hitting the upper parameter bound of
$\SI{120}{\kilo\meter\per\second\per\kilo\parsec}$ which seems to align with the region
connected to the discontinuity in the orientation field.

All three maps and especially the amplitude map show a great level of spatial coherence
and smoothness across the considered region, mainly displaying significant noise in sparsely
populated bins at the boundary of the sampled region. The survey completeness and selection
effects of \gaia\ DR4 limits us from probing whether the phase spiral pattern extends beyond
the region considered in this paper.

\subsection{Looking at Individual Cells}\label{sec:individual_cells} 
In this section, we will analyse the vertical phase space distributions of the structures
and patterns in the parameter maps we described in Sec.~\ref{sec:parameter_maps}.

\subsubsection{The Amplitude Ridges}\label{sec:amplitude_ridges} 
\begin{figure*}
\begin{center}
\includegraphics[width=2\columnwidth]{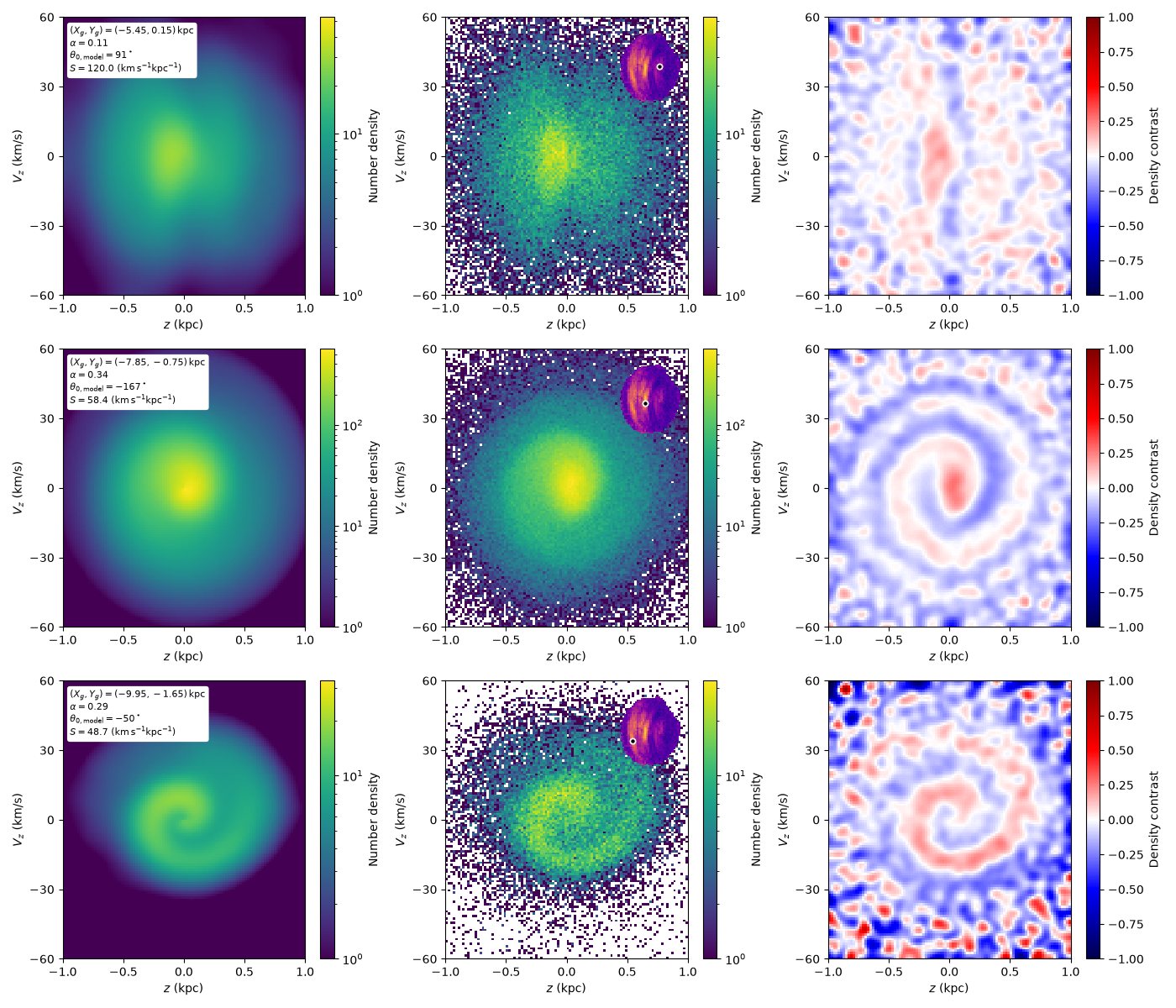}
\end{center}
\caption{
Comparison of the observed and fitted vertical phase space distributions for three cells
in the $(X_{g}, Y_{g})$ plane that fall within three amplitude ridges. Each row
corresponds to a different cell. From left to right, the columns show the fitted
number density, observed number density and the observed density contrast in the $(z, V_{z})$ plane.
The fitted spiral amplitude $\alpha$, orientation $\theta_{0,\mathrm{model}}$ and scale
factor $S$ are annotated in the top left of the leftmost panels. The middle panel
also displays the location of the cell in the $(X_{g}, Y_{g})$ plane overlaid on the fitted
amplitude map.
From top to bottom, the rows correspond to cells centred at
$(X_{g}, Y_{g}) = (-5.45, 0.15)$ (weak ridge R6),
$(-7.85, -0.75)$ (strong ridge R8) and
$(-9.95, -1.65)$ (medium ridge R10), respectively,
with all coordinates in $\si{\kilo\parsec}$.
Each cell has dimensions of
$\SI{0.3}{\kilo\parsec} \times \SI{0.3}{\kilo\parsec}$.
}\label{fig:dr4_alpha_ridges}
\end{figure*}

Fig.~\ref{fig:dr4_alpha_ridges} shows the number density in the $z-V_{z}$ plane of representative
cells along the three ridges of higher phase spiral amplitude identified in Sec.~\ref{sec:parameter_maps}.
The top row shows a cell on the weakest ridge, R6, containing
$\nstarsridgesixcell$ stars and as can be seen from the observed number density in the middle panel, it appears to lack a
visually discernible phase spiral in all three panels despite having $\alpha = \alpharidgesixcell$.
The distribution appears to lack stars near the midplane $z = 0$, likely due to extinction, splitting it into two lobes.
These lobes are not symmetric about $z = 0$ with more stars appearing below the plane $z < 0$,
towards the south Galactic pole. Most cells in this weak ridge region display similar features.
Although the phase spiral is ambiguous in this area, similarly distorted distributions have been
studied before by \citet[see their Fig.~7]{Alinder2023} and so we elect to include such cells here in the analysis.
Nevertheless, the strong selection effects and lack of a clearly identifiable spiral warrant
caution when interpreting this ridge's physical significance.

The middle row shows a cell that lies within the strongest ridge, R8,
containing $\nstarsridgeeightcell$ stars. In contrast to the cell in the top row, the phase spiral is
quite apparent in all three panels and has a relatively high amplitude at $\alpharidgeeightcell$. The spiral
appears to have wrapped around three times within the bounds of the considered vertical phase space.

The bottom row shows a cell within the furthest ridge, R10,
containing $\nstarsridgetencell$ stars. Despite its low stellar count, it has a very noticeable spiral pattern
and amplitude $\alpha = \alpharidgetencell$. It appears less wound than the cell in the middle row
at only two visible wraps.

Overall, the two outer ridges, R8 and R10, display very clear phase spiral patterns whereas the innermost
and weakest ridge, R6, has more ambiguous spirals. R6 also suffers from more selection
function effects making the reliability of the fits there more questionable.

\subsubsection{The Phase Discontinuity}\label{sec:phase_discont} 
\begin{figure*}
\begin{center}
\includegraphics[width=2\columnwidth]{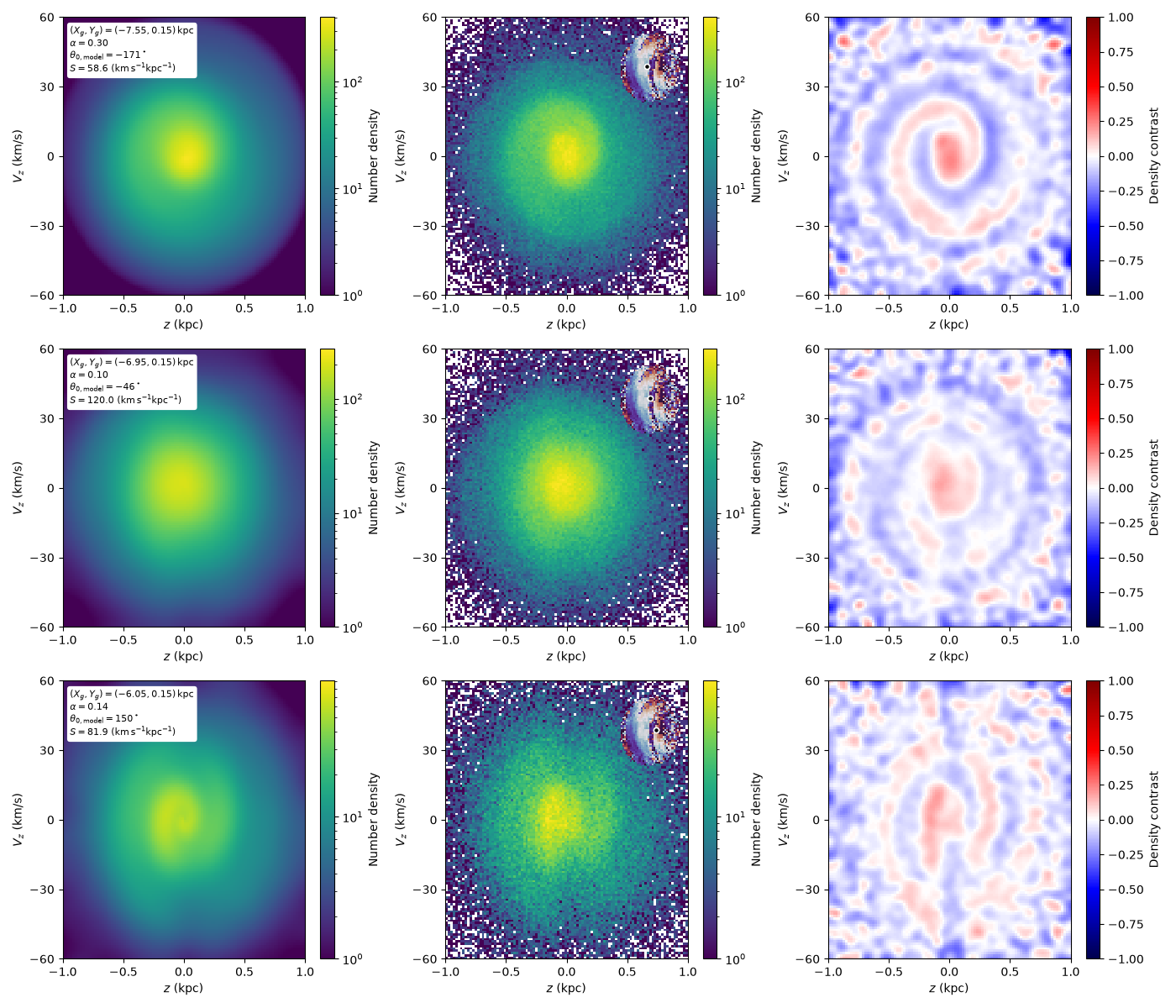}
\end{center}
\caption{
Comparison of the observed and fitted vertical phase space distributions for three cells
in the $(X_{g}, Y_{g})$ plane that go across the phase discontinuity. Each row
corresponds to a different cell. From left to right, the columns show the fitted
number density, observed number density and the observed density contrast in the $(z, V_{z})$ plane.
The fitted spiral amplitude $\alpha$, orientation $\theta_{0,\mathrm{model}}$ and scale
factor $S$ are annotated in the top left of the leftmost panels. The middle panel
also displays the location of the cell in the $(X_{g}, Y_{g})$ plane overlaid on the fitted
orientation map.
From top to bottom, the rows correspond to cells centred at
$(X_{g}, Y_{g}) = (-7.55, 0.15)$ (left of the discontinuity),
$(-6.95, 0.15)$ (inside the discontinuity) and
$(-6.05, 0.15)$ (right of the discontinuity), respectively,
with all coordinates in $\si{\kilo\parsec}$.
Each cell has dimensions of
$\SI{0.3}{\kilo\parsec} \times \SI{0.3}{\kilo\parsec}$.
}\label{fig:dr4_phase_discont}
\end{figure*}

Like in Sec.~\ref{sec:amplitude_ridges} we show the vertical phase space distribution of
three cells across the plane but now across the phase discontinuity we found in Sec.~\ref{sec:parameter_maps}.
Fig.~\ref{fig:dr4_phase_discont} is laid out similarly to Fig.~\ref{fig:dr4_alpha_ridges}
but instead of the inset map showing the amplitude it now shows the orientation field.

The top row shows a cell just to the left of the discontinuity i.e., $X_{g} < X_{g,\mathrm{discont}}$
and it contains $\nstarsphasediscontleft$ stars. The middle row's cell is inside the discontinuity and is situated
just to the right of the top cell, containing $\nstarsphasediscontinside$ stars, and lastly the bottom row is to right of the discontinuity
and contains $\nstarsphasediscontright$ stars.

The amplitudes of the phase spirals not in the discontinuity are higher, with amplitude $\alphaphasediscontleft$ ($\alphaphasediscontright$)
for the side with larger (smaller) guiding radius, than
the phase spiral found inside the phase discontinuity, $\sim \alphaphasediscontinside$, which reflects a slight
dip in the amplitude seen at around $\SI{7}{\kilo\parsec}$.
It seems the discontinuous jump in phase as we go from the top row to the middle row is a
result of the spiral pattern becoming more disconnected and also more wrapped. This causes
its amplitude to decrease, but not completely. The bottom row's cell which is to the right of
the discontinuity also displays a spiral pattern which is most obvious in its density
contrast panel. The fitted orientation differs about $\SI{40}{\degree}$ between the
two cells on either side of the discontinuity, after accounting for angle wrapping, whereas
they both differ with the orientation within discontinuity by more than $\SI{120}{\degree}$.

The examination of these cells suggests that the phase discontinuity may not simply be
an artefact of the fitting procedure but instead reflects a genuine change in the underlying
phase spiral morphology.

\subsection{Modelling the Phase Spiral's Orientation}\label{sec:model_phase_orientation} 
\begin{figure}
\begin{center}
\includegraphics[width=\columnwidth]{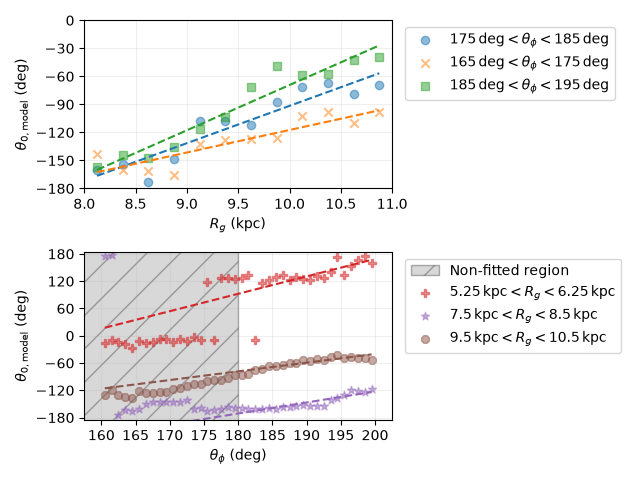}
\end{center}
\caption{The variation of the orientation, $\theta_{0,\mathrm{model}}$,
with guiding radius $R_{g}$ (top) and the conjugate azimuthal angle $\theta_{\phi}$ (bottom).
The top panel features three regions spanning $8\text{--}\SI{11}{\kilo\parsec}$ in $R_{g}$
with different windows in conjugate angle $\theta_{\phi}$.
The bottom panel features three regions which share the same span in conjugate angle
$\theta_{\phi} \in [160, 200]~\si{\degree}$ for different ranges in guiding radius $R_{g}$.
Linear fits are overlaid for each region as dashed lines. In the bottom panel, the linear
fits are restricted to $\theta_{\phi} \geq \SI{180}{\degree}$ with the shaded region to
the left indicating the excluded region.
}\label{fig:dr4_orientation_variation}
\end{figure}

We plot the variation of the orientation of the phase spiral in Fig.~\ref{fig:dr4_orientation_variation}.
The top panel shows the variation over $R_{g}$ for three different windows in
conjugate angle with width $\SI{10}{\degree}$ from $\SI{165}{\degree}$ to $\SI{195}{\degree}$ and
spanning $8$ to $\SI{11}{\kilo\parsec}$ in bins of $\SI{0.25}{\kilo\parsec}$. We chose to start at $\SI{8}{\kilo\parsec}$
to avoid the phase discontinuity discussed in Sec.~\ref{sec:phase_discont}. It can be seen
for all three regions that the orientation angle increases with radius and the increase is
approximately linear. The regions spanning $\SI{175}{\degree}\text{--}\SI{195}{\degree}$
share similar rates of change about $40\text{--}50~\mathrm{deg}/\si{\kilo\parsec}$ whereas the
region from $\SI{165}{\degree}\text{--}\SI{175}{\degree}$ seems to have a shallower slope. This is consistent
with the middle panel of Fig.~\ref{fig:dr4_alinder_maps} which shows a slight asymmetry
in the orientation field about $Y_{g} = 0$.

The bottom panel of Fig.~\ref{fig:dr4_orientation_variation} shows the change in the phase
spiral's orientation as a function of conjugate angle from $\SI{160}{\degree}$ to $\SI{200}{\degree}$
for three different ranges in guiding radius $R_{g}$. These ranges are
$5.25\text{--}\SI{6.25}{\kilo\parsec}$, $7.5\text{--}\SI{8.5}{\kilo\parsec}$, and
$9.5\text{--}\SI{10.5}{\kilo\parsec}$, which approximately cover the three amplitude ridges
discussed in Sec.~\ref{sec:amplitude_ridges}. As \citet{Alinder2023} has shown before,
the phase spiral for all three regions seems to rotate counter-clockwise
(increasing orientation angle) with increasing angle $\theta_{\phi}$. We use linear regression
on each region to fit a line through the points to measure the rate of change with conjugate
angle. Note that we ignore points where $\theta_{\phi} \leq \SI{180}{\degree}$ during
fitting because of the phase discontinuity being prominent in that window, especially
for the innermost region.
The rates of change implied by the fits range from $1.8 \, \mathrm{deg}/\mathrm{deg}$ to
$3.9 \, \mathrm{deg}/\mathrm{deg}$. This agrees with \citet{Alinder2023}'s measured
rate of $3 \, \mathrm{deg}/\mathrm{deg}$. However, their result was measured against the
spatial azimuth $\phi$ rather than the conjugate azimuthal angle $\theta_{\phi}$ and so
the results may not be exactly comparable.

As the phase spiral's orientation seems to vary approximately linearly in both guiding radius
$R_{g}$ and conjugate angle $\theta_{\phi}$, we approximate the spatial variation of the
orientation angle $\theta_{0,\mathrm{model}}$ using a first order linear model
\begin{equation}
    \theta_{0,\mathrm{model}}(R_g, \theta_\phi) \simeq c_{0}
	+ s_{R_{g}} R_{g} + s_{\theta_{\phi}} \theta_{\phi} \label{eqn:phase_map_model}
\end{equation}
where $c_{0}$ is some constant offset, $s_{R_{g}}$ is the change in orientation over
guiding radius and $s_{\theta_{\phi}}$ is dimensionless slope describing the change in orientation over conjugate angle.
To ensure that the orientation field $\theta_{0,\mathrm{model}}(R_{g}, \theta_{\phi})$
remains single-valued under a full revolution in $\theta_{\phi}$, we require that the
function is periodic in $\theta_{\phi}$. This constraint means that $s_{\theta_{\phi}}$
has to be integer-valued, allowing it to be interpreted as an azimuthal winding number.

We determine the best fit model parameters by minimising the mean squared circular
difference between the predicted and observed orientation angles, denoted as $\mathcal{L}_{\mathrm{orient}}$,
\begin{equation}
	\mathcal{L}_{\mathrm{orient}} = \frac{1}{N}\sum_{i=1}^{N}
	\left[\operatorname{wrap}{180}\left(\hat{\theta}_{0,\mathrm{model},i}-\theta_{0,\mathrm{model},i}\right)\right]^2
\end{equation}
where $\hat{\theta}_{0,\mathrm{model},i}$ and $\theta_{0,\mathrm{model},i}$ are the predicted
and observed orientations in degrees in spatial bin $i$, respectively.
$N$ is the number of valid spatial bins and $\operatorname{wrap}{180}$ maps angular differences into the
interval $[-180, 180] \, \mathrm{deg}$. We consider only spatial cells at least 1,000
stars like before.

We use \texttt{differential\_evolution} from \texttt{scipy.optimize} to minimise
$\mathcal{L}_{\mathrm{orient}}$.
We constrain the radial gradient
to $10 \leq s_{R_{g}} \leq 60$ degrees per $\si{\kilo\parsec}$ and the offset to $\SI{-180}{\degree} \leq c_{0} \leq \SI{180}{\degree}$.
Guided by the measurements of rate of change in orientation over conjugate angle earlier,
$1.8\text{--}3.9$ degrees per degree, we consider the five values for the slope $s_{\theta_{\phi}} \in \{1, 2, 3, 4, 5\}$,
performing a separate optimisation of $s_{R_{g}}$ and $c_{0}$ for each fixed value. The optimiser's
polishing step is enabled to refine the parameter estimates. Out of the five values of $s_{\theta_\phi}$
tested, we choose the model with the smallest $\mathcal{L}_{\mathrm{orient}}$.

\begin{figure}
\begin{center}
\includegraphics[width=0.8\columnwidth]{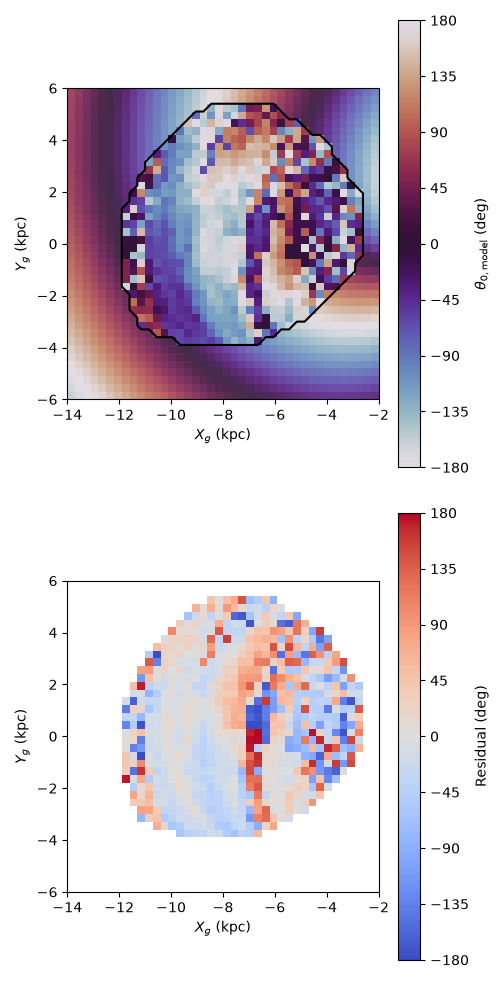}
\end{center}
\caption{\textit{Top}: The observed orientation field in the $(X_{g}, Y_{g})$ plane outlined by a contour,
overlaid on the best-fitting model defined by Eqn.~\ref{eqn:phase_map_model}.
\textit{Bottom}: The residual map between the observed orientation field and the best fitting
model.
}\label{fig:linear_phase_model}
\end{figure}

Fig.~\ref{fig:linear_phase_model} shows the best fitting result beneath the observed model
phase map which is outlined by a contour. The best fitting model yields
$s_{R_{g}} = 43 \pm 1 \, \mathrm{deg}/\si{\kilo\parsec}$, $s_{\theta_{\phi}} = 3$
and $c_{0} = 30 \pm 9 \, \mathrm{deg}$.
The square root of the mean squared circular difference is
$\sqrt{\mathcal{L}_{\mathrm{orient}}} \approx \SI{68.5}{\degree}$ which is substantially lower
than $\sim \SI{104}{\degree}$ expected for uniformly distributed
angular residuals. This suggests that the linear model is able to capture the large-scale
spatial variation in the phase spiral's orientation.
Furthermore, discontinuities in the phase map were included in the fitting process
which might have worsened both our fit and our residual as the linear model can not account for those features.

Although the smallest residual is obtained for $s_{\theta_{\phi}} = 3$, the corresponding
residuals for the adjacent slope values $2$ and $4$ are only slightly larger, at $\SI{68.7}{\degree}$ and $\SI{71.8}{\degree}$, respectively.
The other slopes $1$ and $5$ have residuals of about $\SI{71.6}{\degree}$ and $\SI{77.8}{\degree}$,
respectively. The radial gradients for each slope value also differ ranging from
$40 \, \mathrm{\deg}/\si{\kilo\parsec}$ to $50 \, \mathrm{\deg}/\si{\kilo\parsec}$ across
all tested slopes.
Consequently, the azimuthal dependence is not sufficiently constrained to confidently distinguish
between these models.

\begin{figure}
\begin{center}
\includegraphics[width=\columnwidth]{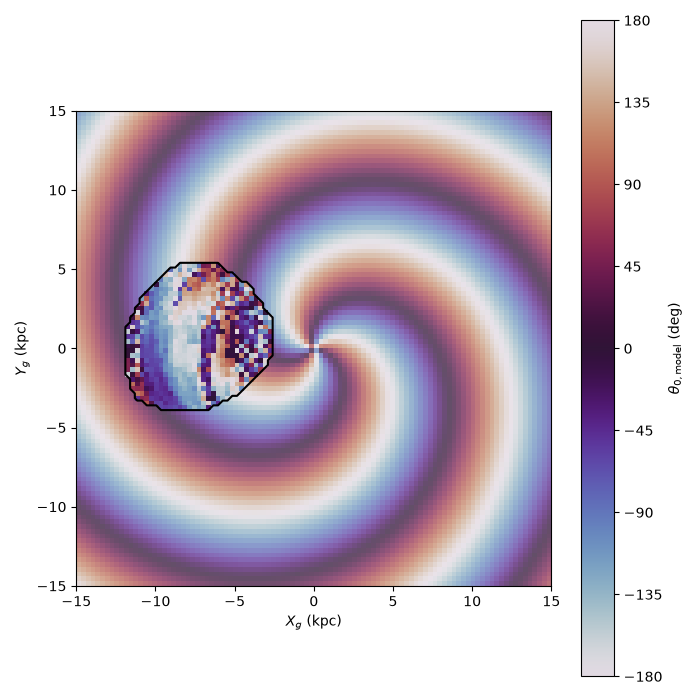}
\end{center}
\caption{The best fitting linear model of the phase spiral orientation field extrapolated
over a larger region of the Galaxy. The observed orientation field is displayed over
the model and is outlined by a contour.
}\label{fig:linear_phase_model_extrapolation}
\end{figure}

As an illustration of the large-scale structure implied by the linear model, we extrapolate
out the best fitting model beyond the observed region in Fig.~\ref{fig:linear_phase_model_extrapolation}.
The field shows a three-fold symmetry arising from the $s_{\theta_{\phi}} = 3$ winding.
Given the limited spatial coverage of our sample and the various artefacts in the model
phase map, this extrapolation should not be interpreted as a prediction of the phase field
beyond the observed region.

Overall, these results indicate that the phase spiral's orientation seems to vary relatively
smoothly across the $(X_{g}, Y_{g})$ plane and its variation can be approximated by
a simple linear dependence on $R_{g}$ and $\theta_{\phi}$. The phase discontinuity
discussed and explored in Sec.~\ref{sec:phase_discont} complicates this picture as the
model fails to account for this feature.

\subsection{The Amplitude of the Phase Spiral}\label{phase_spiral_amplitude} 
\begin{figure}
\begin{center}
\includegraphics[width=\columnwidth]{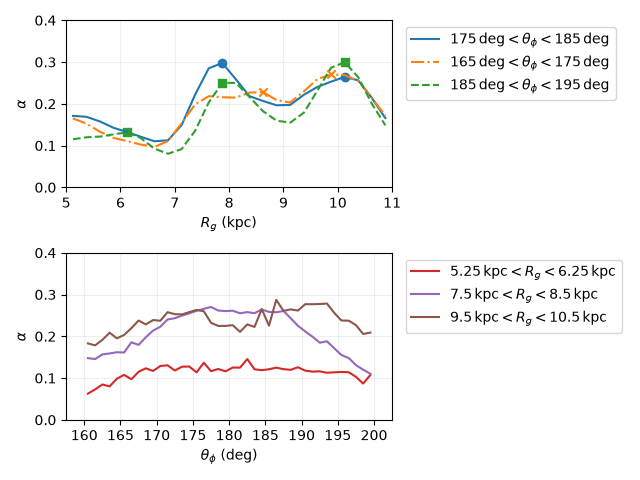}
\end{center}
\caption{The variation of the phase spiral amplitude, $\alpha$, 
with guiding radius $R_{g}$ (top) and the conjugate azimuthal angle $\theta_{\phi}$ (bottom).
The top panel features three regions spanning $5\text{--}\SI{11}{\kilo\parsec}$ in $R_{g}$
with different windows in conjugate angle $\theta_{\phi}$.
The bottom panel features three regions which share the same span in conjugate angle
$\theta_{\phi} \in [160, 200]~\si{\degree}$ for different ranges in guiding radius $R_{g}$.
}\label{fig:dr4_amplitude_trends}
\end{figure}

Fig.~\ref{fig:dr4_amplitude_trends} shows the smoothed amplitude profile over guiding radius
(top panel) and conjugate angle (bottom panel) for three different
regions each. The top panel shows that the amplitude peaks at around the locations
of the three amplitude ridges discussed earlier in
Sec.~\ref{sec:amplitude_ridges}\footnote{The innermost ridge does not appear as an obvious peak
here because it is cut off as the minimum $R_{g}$ starts at $\SI{5}{\kilo\parsec}$.}.
In the $\SI{165}{\degree}\text{--}\SI{175}{\degree}$ window, another ridge near $R_{g} \approx \SI{8.6}{\kilo\parsec}$
seems to appear in addition to the R8 ridge. This extra ridge is not apparent in the
other windows. Generally,
the amplitude tends to peak at $\theta_{\phi} = \SI{180}{\degree}$ weakening slightly
as we sweep away, shown in the bottom panel.

We identify peaks using \texttt{scipy}'s \texttt{find\_peaks} algorithm, in the radial profile
requiring peaks to have a minimum prominence of $0.01$. The region spanning angles
$\SI{165}{\degree}\text{--}\SI{175}{\degree}$ peaks at
$\SI{8.625}{\kilo\parsec}$ and $\SI{9.875}{\kilo\parsec}$, while the region
spanning $\SI{175}{\degree}\text{--}\SI{185}{\degree}$ peaks at
$\SI{7.875}{\kilo\parsec}$ and $\SI{10.125}{\kilo\parsec}$ and finally the region from
$\SI{185}{\degree}\text{--}\SI{195}{\degree}$ peaks at three locations,
$\SI{6.125}{\kilo\parsec}$, $\SI{7.875}{\kilo\parsec}$ and $\SI{10.125}{\kilo\parsec}$.

The separation in peaks has been interpreted by \citet{Tavangar2026a, Tavangar2026b}
to be consecutive wrappings of a ``macro-spiral''. Under this interpretation, the separation
can be used to estimate the winding time of the macro-spiral which is approximately
the time since the perturbation that induced the phase spirals. The winding time
$T_{\mathrm{winding}}$ can be estimated as
\begin{equation}
	T_{\mathrm{winding}} =
	\frac{2\pi}{|\Omega_\phi(R_{g,1})-\Omega_\phi(R_{g,2})|}
\end{equation}
where $\Omega_{\phi}(R_{g,1})$ and $\Omega_{\phi}(R_{g,2})$ are the azimuthal frequencies
evaluated at the guiding radii of two consecutive peaks.

We estimate the range in the estimated winding times by varying the peaks' radii by half a bin
width ($\pm \SI{0.125}{\kilo\parsec}$) to find the lower and upper bounds.
The separation between the peaks at $\SI{7.875}{\kilo\parsec}$ and $\SI{10.125}{\kilo\parsec}$
gives an estimated winding time of $\SIrange{0.8}{1}{\giga\year}$ while the
$\SI{8.625}{\kilo\parsec}$ and $\SI{9.875}{\kilo\parsec}$ pair in the
$\SI{165}{\degree}\text{--}\SI{175}{\degree}$ region has an implied winding time of
$\SIrange{1}{2.1}{\giga\year}$. Finally, the gap
$\SI{6.125}{\kilo\parsec}\text{--}\SI{7.875}{\kilo\parsec}$ in the
$\SI{185}{\degree}\text{--}\SI{195}{\degree}$ region has an implied winding time of
$\SIrange{0.6}{0.9}{\giga\year}$. The reason for the larger discrepancy with the results from
the $\SI{165}{\degree}\text{--}\SI{175}{\degree}$ and the two other regions can be
seen in the amplitude map (top panel) of Fig.~\ref{fig:dr4_alinder_maps}. The region
corresponds to the $Y_{g} > 0$ portion of the map where an extra ridge in between
the two ridges at $R_{g} \approx \SI{8}{\kilo\parsec}$ and $\SI{10}{\kilo\parsec}$ appears.
This ridge does not appear in the other regions, at least as prominently leading to the
large discrepancy. Under the macro-spiral interpretation, this feature may represent a
spur of R8 rather than being another winding of the macro spiral. We therefore favour the
two lower winding-time estimates.

\begin{figure}
\begin{center}
\includegraphics[width=\columnwidth]{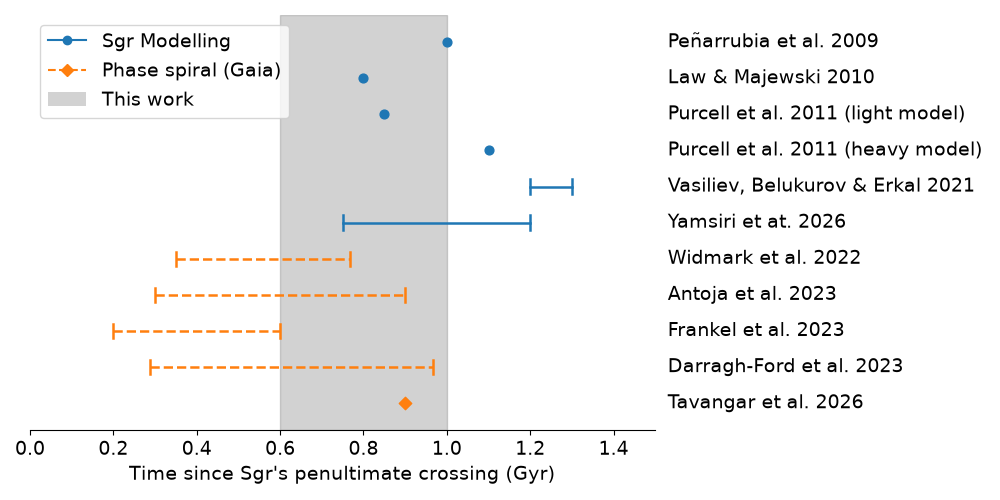}
\end{center}
\caption{Comparison of estimates of the time since Sgr's penultimate crossing
to measurements of the time since the perturbation that incited the phase spiral, in
units of $\si{\giga\year}$.
The two lower winding times measured in this work derived from assuming the macro spiral
model span the shaded region. Dots and solid lines show estimates from models of Sgr
and the MW or similar systems that
are not related to the phase spiral; \citet{PenarrubiaSgr2009, LawMajewskiSgr2010, PurcellSagittarius2011, VBE2021, Yamsiri2026}.
The dashed ranges and diamonds correspond to phase spiral derived values and ranges;
\citet{Widmark2022a, Antoja2023, FrankelZebra2023, DarraghFordESCARGOT2023, Tavangar2026b}.
}\label{fig:winding_time_comparison}
\end{figure}

We plot the implied winding times and their range in Fig.~\ref{fig:winding_time_comparison}
compared with estimates of the time since Sgr's last significant passage and also other
measurements of the time since the perturbation that induced the phase spiral. The two
lower estimates are in good agreement with many of the measurements in the literature.

Although, \gaia\ DR4 has expanded the spatial extent of the region wherein we can study
the phase spiral, the region is still limited and so we can not conclude that these
ridges belong to a single connected macro-spiral structure.

\section{Discussion}\label{sec:discussion} 

\subsection{Comparisons with Other Methods}\label{sec:other_methods} 
Several methods have been developed to characterise the phase spiral since its discovery
by \citet{Antoja2018} in \gaia\ DR2. These methods can vary considerably, ranging from parametric
approaches that assume a particular morphology for the phase spiral (e.g., \citealt{Alinder2023})
to more flexible methods employing basis function expansion (BFE) (e.g., \citealt{Tavangar2026a, Tavangar2026b}).
In this section, we will compare our measured phase spiral amplitude map with maps of
the phase spiral amplitude as measured using different independent methods. Other properties
like phase and scale factor are not always measured with other methods and so we will defer
that comparison to a future paper. Note that the amplitudes measured using different methods
are not necessarily equivalent quantities and so we will only compare them qualitatively.

The three other methods we will explore in this section are described below. Their
implementations can be found in the \texttt{phasmix} Python package
available on GitHub at \url{https://github.com/pavyamsiri/phasmix}.

\subsubsection{Frankel et al. 2023's Stripes Method} 
\citet{FrankelZebra2023} presented a model of the phase spiral exploiting the
vertical frequency angle plane $\Omega_{z}-\theta_{z}$
where $\Omega_{z}$ is the vertical orbital frequency and $\theta_{z}$ is the vertical conjugate angle.
They noticed that the phase spiral pattern usually studied in $z-V_{z}$ would appear as a series of diagonal lines
if plotted in the vertical frequency angle plane $\Omega_{z}-\theta_{z}$.

As the phase spiral is likely the result of an initially asymmetric perturbation that
undergoes phase mixing, a one-armed phase spiral in this picture would show as diagonal
line overdensities in the $\Omega_{z}-\theta_{z}$ plane according to this relation
\begin{equation}
	\theta_{z} = \Omega_{z} t + \theta_{z0} \pmod{2\pi} \label{eqn:frankel_winding}
\end{equation}
where $t$ is the time since the perturbation and $\theta_{z0}$ is its initial phase.

Their model of the plane has three parameters, $A$, the perturbation amplitude, $t$, the
winding time and $\theta_{z0}$ the initial phase offset. They determined these parameters
via maximum likelihood estimation of the log-likelihood $\ln \mathcal{L}$
\begin{equation}
	\ln \mathcal{L} = \sum_{i=1}^{N^*}
	\ln\left[ 1 +
	a\cos(\theta_{z,i} - \Omega_{z,i} t)
	+ b\sin(\theta_{z,i} - \Omega_{z,i} t)
	\right]
	\label{eqn:frankel_likelihood}
\end{equation}
where $N^*$ is the number of stars, $\theta_{z,i}$ and $\Omega_{z,i}$ is the vertical conjugate angle
and vertical orbital frequency of the $i$-th star, respectively. The parameters
$a$ and $b$ are related to $A$ and $\theta_{z0}$ by
\begin{align}
	A &= \sqrt{a^2 + b^2} \label{eqn:frankel_amplitude} \\
	\theta_{z0} &= \operatorname{arctan2}(b, a) \label{eqn:frankel_thetaz0}.
\end{align}

We use \texttt{scipy}'s \texttt{differential\_evolution} optimiser to fit the parameters,
bounding $a$ and $b$ to $[-1, 1]$ and $t$ to $[0, 2]~\si{\kilo\parsec\per\kilo\meter\second}$
and enable polishing.

A map of the measured amplitude $A$ can be seen in top right panel of Fig.~\ref{fig:amplitude_method_comparison}.

\subsubsection{Tepper-Garcia et al. 2025's Fourier Decomposition Method} 
\citet{ThorPhaseSpiral2025} adopted and updated a Fourier decomposition based method first
introduced by \citet{GarciaConde2022} to atuomatically identify one-armed phase spirals
in simulations. The method relies on two properties of a one-armed phase spiral, that is,
its $m=1$ Fourier mode will dominate over higher order modes and the phase of its $m=1$
mode should monotonically increase or decrease with distance from the origin of the vertical phase
space\footnote{\citet{ThorPhaseSpiral2025}'s criteria were stricter,
requiring that the phase is approximately linear and increases with phase space radius.
We relaxed the criteria as \citet{Alinder2023}'s model explicitly allows non-linear phase relations.}.

The stellar distribution is divided into concentric annuli of increasing vertical phase space radius,
defined as $R_{z} = \sqrt{J_{z}}$ where $J_{z}$ is the vertical action. In each annulus, the
distribution is decomposed into Fourier modes from $m=0,\ldots,6$ yielding mode amplitudes
$A_{m}$ and phases $\phi_{m}$ as functions over $R_{z}$.
We decided to bin the distribution into 20 annuli in the range $R_{z} \in [0, 4]~\si{\kilo\parsec\tothe{1/2}\kilo\meter\tothe{-1/2}\second\tothe{1/2}}$.

\citet{ThorPhaseSpiral2025} then requires that the mean $\left\langle \frac{A_{1}}{A_{m}} \right\rangle \geq 1$
for all $m \geq 2$ over all
valid bins\footnote{A few bins near the centre and the outer parts of the phase plane are excluded.},
and that the phase profile is approximately linear with thresholds on the slope and the scatter.
The measured strength of the spiral is then defined as the median $\frac{A_{1}}{A_{0}}$ across
all of the bins.

While the criteria used by \citet{ThorPhaseSpiral2025} are useful in determining whether a
distribution contains a phase spiral or not, we find that these criteria when applied to
our data need to be recalibrated as they tend to be too restrictive. As we are mostly
concerned with comparing measurements of the amplitude, we do not enforce
the criteria at all and simply measure the strength.

Applying this method to the grid of cells in $(X_{g}, Y_{g})$ we have studied so far,
results in the bottom left panel in Fig.~\ref{fig:amplitude_method_comparison}.

\subsubsection{Tavangar et al. 2026's Basis Function Expansion Method}\label{sec:tavangar_bfe} 
Another similar method to \citet{ThorPhaseSpiral2025}'s Fourier decomposition method is
a method developed and presented by \citet{Tavangar2026a, Tavangar2026b}. In this method,
the stars are analysed in the vertical action-angle plane $(J_{z}, \theta_{z})$.

They then model the distribution using a basis function expansion in a Fourier-Laguerre basis.
The distribution is a linear combination of radial basis functions and azimuthal Fourier modes
\begin{equation}
	f(\theta_{z}, J_{z}) = \sum_{n,m} A_{nm} G_{n}(J_{z}) e^{i m \theta_{z}}. \label{eqn:tavangar_expansion}
\end{equation}
The BFE coefficients $A_{nm}$ are given by
\begin{equation}
	A_{nm} = \left[\frac{\pi}{2}\left(1 + \delta_{m0}\right)\right]^{-\frac{1}{2}} \sum_{k} G_{n}(J_{z,k}) e^{-i m \theta_{z,k}} \label{eqn:tavangar_bfe_coeff}
\end{equation}
where $\delta_{ab}$ is the Kronecker-delta, $(\theta_{z,k}, J_{z,k})$ are the vertical action-angle
coordinates for the $k$-th star and $n$ and $m$ are the radial and azimuthal indices, respectively.

The radial basis functions $G_{n}(J_{z})$ are chosen to be terms of Laguerre polynomials
defined as
\begin{equation}
	G_{n}(J_{z}) = \frac{1}{a\sqrt{n + 1}} \exp\left(-\frac{J_{z}}{a}\right) L^{1}_{n}\left(\frac{2 J_{z}}{a}\right) \label{eqn:tavangar_laguerre_basis}
\end{equation}
where $L_{n}^{1}$ is the associated Laguerre polynomial of order 1 and degree $n$. The
parameter $a$ represents the scale length of the approximately exponential vertical action profile,
which we estimate as the mean vertical action of the stars in each sample, $a = \langle J_{z} \rangle$.

The amplitude of the spiral is then defined as $\frac{C_{1}}{C_{0}}$ where $C_{m}$ is
the strength of a $m$-armed spiral feature equal to
\begin{equation}
	C_{m} = \sqrt{\sum_{n} |A_{nm}|^2} \label{eqn:tavangar_strength}
\end{equation}
for $n$ up to some defined limit.

We adopt the same limits as \citet{Tavangar2026a}, that is, we only consider Laguerre
polynomials for $n=0,\ldots,19$ and only consider the $m=0$ and $m=1$ Fourier modes.

Note that for our comparison, we will actually use a slightly different basis, replacing
the order-1 Laguerre polynomials with order-0 Laguerre polynomials which will change the
measurements slightly. The reasons for why we chose to replace the basis is explained in
Appendix~\ref{appendix:tavangar_basis}.

The amplitude map of $\frac{C_{1}}{C_{0}}$ is shown in bottom right panel of Fig.~\ref{fig:amplitude_method_comparison}.

\subsubsection{Comparing Amplitude Maps} 
Applying the methods described previously to the data analysed in Sec.~\ref{sec:results}
we obtain three new maps of the phase spiral amplitude using three independent methods. We
again exclude cells with less than 1000 stars.

\begin{figure*}
\begin{center}
\includegraphics[width=2\columnwidth]{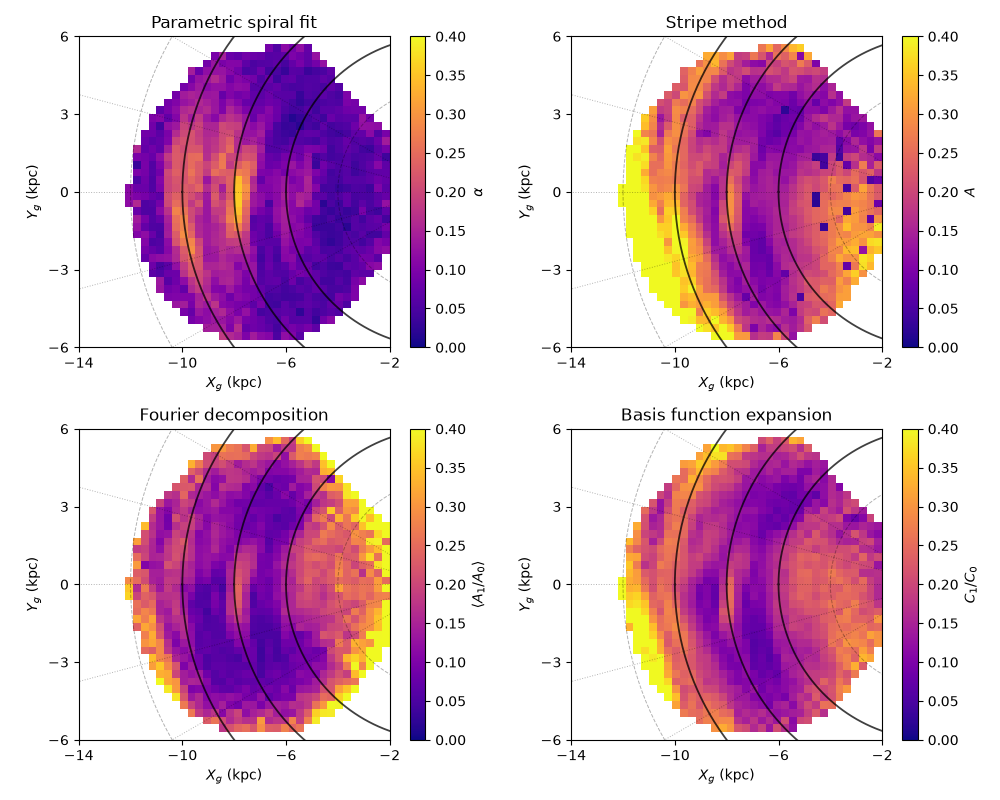}
\end{center}
\caption{
\textit{Top left}: The phase spiral amplitude $\alpha$ map measured with the method described
in Sec.~\ref{sec:fitting}, based on the method introduced by \citet{Alinder2023}.
\textit{Top right}: The 1-arm perturbation amplitude measured with \citet{FrankelZebra2023}'s stripe method.
\textit{Bottom left}: The normalised $m=1$ Fourier amplitude measured with \citet{ThorPhaseSpiral2025}'s Fourier decomposition method.
\textit{Bottom right}: The normalised $m=1$ BFE amplitude measured with \citet{Tavangar2026a}'s BFE method and the basis described
in Appendix~\ref{appendix:tavangar_basis}.
All maps are overlaid with guiding lines of constant guiding radius $R_{g}$ and conjugate angle $\theta_{\phi}$.
The constant radius lines are separated by $\SI{2}{\kilo\parsec}$ and are represented by dashed lines,
except for the lines at $6, 8$ and $\SI{10}{\kilo\parsec}$ which are drawn as solid lines.
This is to highlight them as they lie close to features in the amplitude map.
The constant azimuth lines are dotted and are separated by $\SI{15}{\degree}$.
}\label{fig:amplitude_method_comparison}
\end{figure*}

Fig.~\ref{fig:amplitude_method_comparison} compares amplitude maps from our
parametric spiral fit (Sec.~\ref{sec:fitting}, top left), the stripe method
\citep{FrankelZebra2023} (top right), Fourier decomposition
\citep{ThorPhaseSpiral2025} (bottom left) and basis function expansion
\citep{Tavangar2026a} (bottom right).

The four maps show remarkable similarity in their structure, especially having common peaks
near $R_{g} \approx \SI{8}{\kilo\parsec}$ and $R_{g} \approx \SI{10}{\kilo\parsec}$. The innermost
ridge described in Sec.~\ref{sec:amplitude_ridges} seems to form a larger region of higher
amplitude in the newer maps, perhaps indicating a poor fits or data. This is not 
unexpected as these cells often contain very peculiar distributions due to selection effects
that may skew the results.

\citet{FrankelZebra2023}'s stripe method differs from the other two maps in that it finds
its parameters by maximum likelihood estimation and hence requires a global optimiser. This
optimiser can fail in cells where the model struggles to fit the data which can be seen
by region of large $R_{g}$ showing the amplitude being fit to the upper boundary and the various
cells of low amplitude scattered throughout the map. The two methods that utilise function decomposition
show much smoother maps although some artefacts may still be present in the outskirts of the valid region.

Overall, the four amplitude maps exhibit broadly consistent structures in the $(X_{g}, Y_{g})$
plane despite the differences in the four methods' definition of the amplitude and how it is measured.
In particular, the correspondence between the two outer amplitude ridges suggests that these
methods are tracing a common underlying feature of the sample. The inner disc region is
less consistent between the maps likely due to the strong selection effects present and so
it is difficult to disentangle genuine variations in the phase spiral amplitude from
each method's sensitivity to the biases in the selection function. As the amplitude
measures are defined differently, preventing a direct quantative comparison, this agreement
provides independent validation of the structures we described in Sec.~\ref{sec:results},
showing that they are not simply a result of artefacts or issues specific to our fitting procedure.

\subsection{Connection to the Moving Groups}\label{sec:moving_groups} 
A possible connection between the phase spiral and the kinematic moving groups has been
studied before in previous studies. Shortly after its discovery in \gaia\ DR2 by \citet{Antoja2018},
\citet{MichtchenkoMG2019} proposed that the phase spiral was simply the result of a superposition
of different moving groups in the vertical phase plane, rather than arising from a dynamical
perturbation. \citet{LiShenSnail2020} challenged this interpretation by examining the phase
spiral along kinematic arches associated with the moving groups. They found that some regions,
such as the Hercules slow branch, exhibited little evidence of a phase spiral despite
containing a relatively large number of stars, although in some regions such as the Sirius
and Hyades--Pleiades branches, they found relatively strong phase spirals. Their findings
suggest that while there is no simple correspondence between overdensities in the kinematic
plane, i.e, the moving groups, and phase spiral amplitude, the relationship between the
two may be more complex.

To investigate this connection in our fitted phase spiral parameter maps, we first consider
how the local moving groups are surfaced in the $(X_{g}, Y_{g})$ plane.
\citet{HuntRidges2020} demonstrated that for a spatially localised sample such as the Solar neighbourhood,
the structures in the $(X_{g}, Y_{g})$ plane can be understood as projections of kinematic
substructures in the $(V_{R}, V_{\phi})$ plane, such as the local moving groups.

This correspondence arises from the observation that for a sufficiently localised sample,
all stars have approximately the same Galactocentric radius $R \approx R_{\odot}$, and so their angular
momentum $L_{z}$ and azimuthal velocity $V_{\phi}$ are related by a single common factor $R_{\odot}$.
The guiding radius $R_{g}$ and $L_{z}$ are similarly related by the MW's velocity curve which
is approximately flat across the SN leading to the relation
\begin{equation}
	R_{g} \propto L_{z} \propto V_{\phi}, \qquad \text{for } R \approx R_{\odot} \text{ and } V_{c} \approx \text{const.} \label{eqn:rg_relation}
\end{equation}
where $V_{c}$ is the approximate circular velocity of the SN.

\begin{figure}
\begin{center}
\includegraphics[width=\columnwidth]{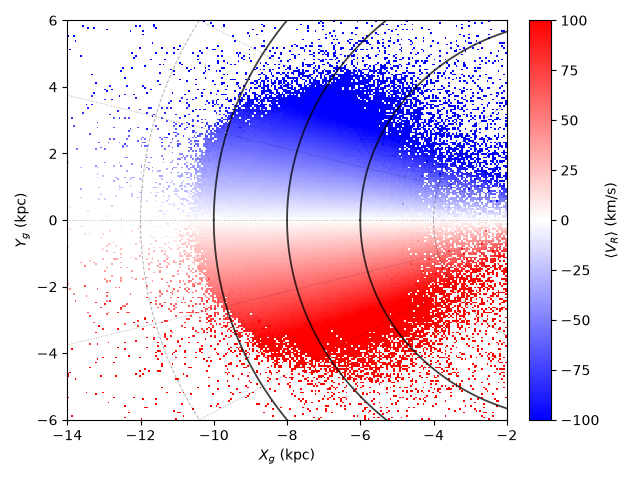}
\end{center}
\caption{
The mean radial velocity map of a SN sample.
Grid lines of constant radius $R$ and azimuth $\phi$ are shown.
The constant radius lines are separated by $\SI{2}{\kilo\parsec}$ and are represented by dashed lines,
except for the lines at $6, 8$ and $\SI{10}{\kilo\parsec}$ which are drawn as solid lines.
This is to highlight them as they lie close to features in the amplitude map.
The constant azimuth lines are dotted and are separated by $\SI{15}{\degree}$.
}\label{fig:vr_bias}
\end{figure}

Additionally, the radial velocity $V_{R}$ is related to the conjugate azimuthal angle $\theta_{\phi}$
due to radial epicyclic motion. Stars observed at a similar spatial azimuthal $\phi$ but
with differing radial velocities must be on different phases of their radial epicycles,
resulting in systematic offsets between their conjugate azimuthal angles $\theta_{\phi}$ and their
physical azimuths $\phi$. In our adopted coordinate frame, stars with guiding centres
ahead of the Sun in the direction of Galactic rotation ($\theta_{\phi} < \theta_{\phi,\odot}$)
preferentially move towards the Galactic centre ($V_{R} < 0$), while those with guiding centres
behind the Sun ($\theta_{\phi} > \theta_{\phi,\odot}$) preferentially move outwards ($V_{R} > 0$).
This relationship is illustrated in Fig.~\ref{fig:vr_bias}, which shows the mean radial velocity
across the $(X_{g}, Y_{g})$ plane of a Solar neighbourhood sample.

Together, these relations approximately link the local kinematic
plane $(V_{R}, V_{\phi})$ and the guiding-centre coordinates $(R_{g}, \theta_{\phi})$,
which are simply the polar representation of the Cartesian plane, $(X_{g}, Y_{g})$ we have been studying.
Although this relationship between the two planes only holds for localised samples, we still
see this effect in our more extended sample first described in Sec.~\ref{sec:selection}. This
is because \gaia\ has a strong bias to observe nearby stars in the SN, which means the
local kinematic moving groups can still impart a strong effect on the density map in the
$(X_{g}, Y_{g})$ plane.

\begin{figure*}
\begin{center}
\includegraphics[width=2\columnwidth]{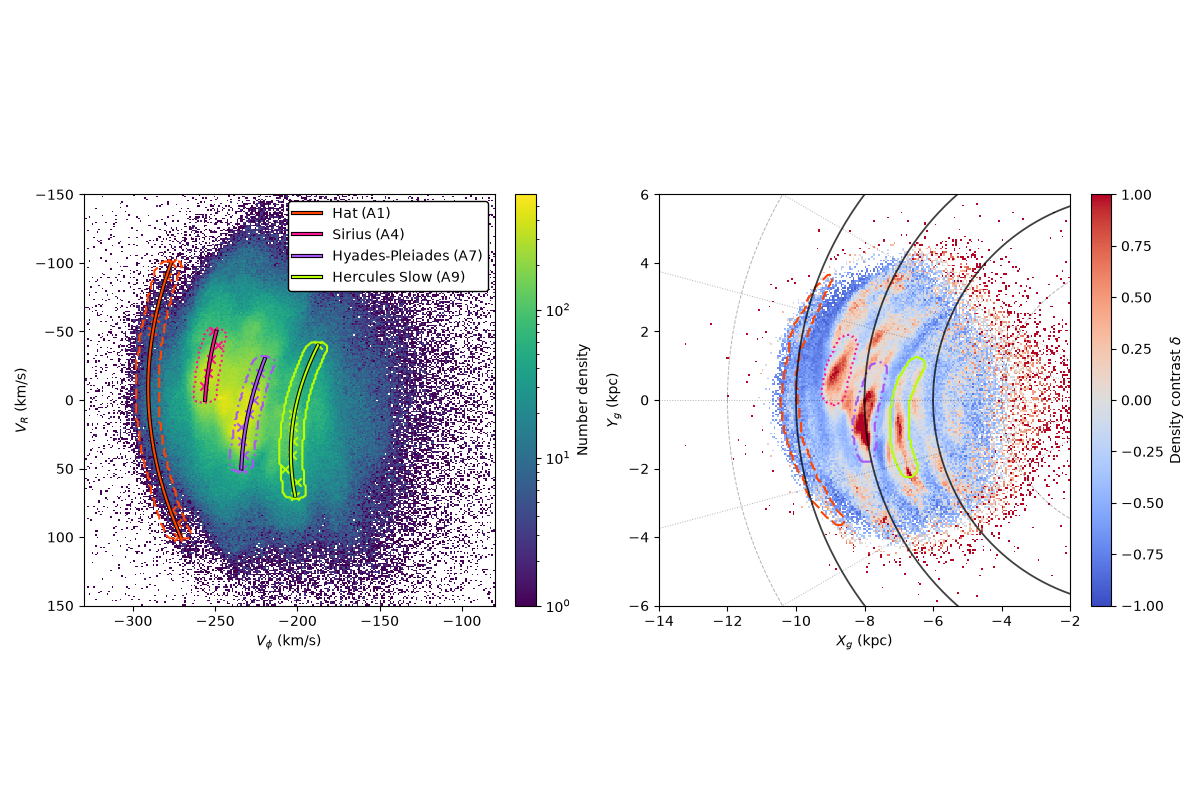}
\end{center}
\caption{
Contours of the Hat, Sirius, Hyades--Pleiades and Hercules (Slow) moving groups overlaid on
the number density in the kinematic plane $V_{R}-V_{\phi}$ (left) and density contrast
in the guiding centre $X_{g}-Y_{g}$ plane (right), over a local SN sample.
The crosses on the left panel mark locations of identified overdensities assigned to
their respective arches using the arches from \citet{RamosMovingGroups2018} as seeds. The solid curves
show polynomial fits to these points, while the surrounding contours show the regions used
to select stars associated with each moving group.
In the right panel, grid lines of constant radius $R$ and azimuth $\phi$ are shown.
The constant radius lines are separated by $\SI{2}{\kilo\parsec}$ and are represented by dashed lines,
except for the lines at $6, 8$ and $\SI{10}{\kilo\parsec}$ which are drawn as solid lines.
This is to highlight them as they lie close to features in the amplitude map.
The constant azimuth lines are dotted and are separated by $\SI{15}{\degree}$.
}\label{fig:moving_group_contours}
\end{figure*}

To illustrate this correspondence, Fig.~\ref{fig:moving_group_contours}
shows overdensity contours of four prominent moving groups, the Hat, Sirius, Hyades--Pleiades and Hercules (Slow) moving groups in
both the $(V_{R}, V_{\phi})$ plane and the $(X_{g}, Y_{g})$ plane for a SN sample (stars with $r_{50} \leq \SI{0.25}{\kilo\parsec}$).
These contours were constructed by identifying and fitting the kinematic arches associated
with the moving groups catalogued by \citet{RamosMovingGroups2018}, with the Hat, Sirus,
Hyades--Pleiades and Hercules (Slow) moving groups corresponding to arches A1, A4, A7 and A9,
respectively. The contours were then derived from the relative density of stars associated with each arch in the kinematic plane.
A more detailed explanation of the process is provided in Appendix~\ref{appendix:moving_group_method}.

\begin{figure}
\begin{center}
\includegraphics[width=0.8\columnwidth]{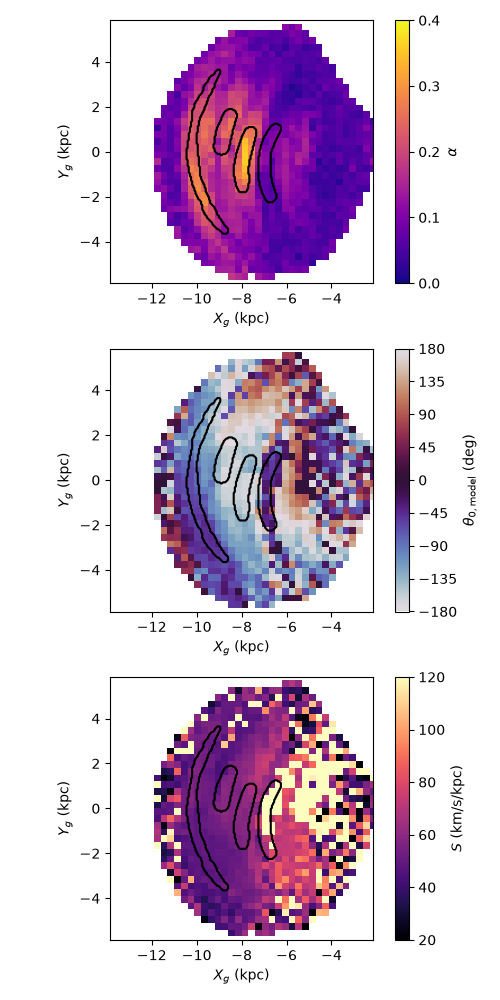}
\end{center}
\caption{
The fitted phase spiral parameters from the \citet{Alinder2023} model shown in the Cartesian
plane $(X_{g}, Y_{g})$ overlaid with four regions associated with the Hat, Sirius, Hyades--Pleiades
and Hercules moving groups, from largest guiding radius to smallest guiding radius.
\textit{Top}: The phase spiral amplitude $\alpha$.
\textit{Middle}: The phase spiral orientation angle $\theta_{0,\mathrm{model}}$.
Arrows show the fitted orientation in each cell.
\textit{Bottom}: The phase spiral scale factor $S$.
}\label{fig:dr4_alinder_maps_moving_group_contours}
\end{figure}

We then overlay these contours around the moving groups onto the fitted phase spiral parameter
maps in Fig.~\ref{fig:dr4_alinder_maps_moving_group_contours}. We find that there are
several correspondences between the structures in the phase spiral amplitude and the
moving group overdensities.
The outermost amplitude ridge, R10, aligns well with
the Hat moving group, while the ridge, R8, is split into
two components linked to the Hyades--Pleiades arch, concentrated near $\SI{8}{\kilo\parsec}$
and the Sirius arch located closer to $\SI{8.8}{\kilo\parsec}$. In contrast, the region encompassing
the Hercules slow branch exhibits very low phase spiral amplitude. These results are broadly consistent
with \cite{LiShenSnail2020}'s findings except for the Hat moving group which may be explained by
its limited sampling in DR2 compared to DR4.

The orientation field shows some alignment with the chosen moving groups. In particular,
the Hercules slow branch seems to be entirely encompassed by the phase discontinuity, strengthening
the evidence that this region differs kinematically from its surroundings. The Hat arch
also seems to demarcate a relatively sharp radial change in orientation.

In contrast to both the amplitude and orientation maps, the scale factor map shows
relatively little to no correspondence to the moving group contours, aside from a small
alignment of the Hercules slow branch with a region of large scale factor.

The coincidence of the Hat moving group and the outermost amplitude ridge, R10,
is particularly interesting given previous studies associating the Hat with resonances of
the Galactic bar \citep{HuntOLR2019, TrickOLR2022, WheelerOLR2022, BernetArches2022}. Several
other moving groups have also been linked to bar resonances, indicating that the observed
variations in the phase spiral amplitude in the $(X_{g}, Y_{g})$ plane may be related to
the resonances of the MW's bar. However, the low phase spiral amplitude of the Hercules
slow branch suggests that any relationship is likely to be complicated.

The correspondence between the high phase spiral amplitude ridges with the moving groups
raises the question of whether these features share a common dynamical origin or are
connected through a more indirect mechanism. The nature of this relationship remains an
open question.

\subsection{Phase Spirals in Stellar Mass}\label{sec:mass_spirals} 
Using \gaia\ DR3 and asteroseismology from TESS data, \citet{Frankel2025} showed that the vertical phase space distribution could also show phase spiral like patterns when encoded in mean mass (and other stellar labels).
In this section we explore this phenomena in DR4, using asteroseismic masses from \citet{HonStello2026}.

We select stars from \citet{HonStello2026}'s mass catalogue with \gaia's kinematic subsample
which yields $\nstarsstellohonfull$ stars in total. Like in Sec.~\ref{sec:selection} we apply
cuts in vertical height ($z \in [-1, 1]~\si{\kilo\parsec}$), vertical velocity ($V_{z} \in [-60, 60]~\si{\kilo\meter\per\second}$),
relative distance error ($r_{84} - r_{16} < 0.1 r_{50}$) and require that stars have prograde
orbits. We restrict stars to the Solar neighbourhood
by adding a cut in heliocentric planar distance $d_{\mathrm{helio}} < \SI{1}{\kilo\parsec}$.
Using these cuts, our sample reduces to $\nstarsstellohonmaincuts$ stars, which is $7.5$ times
larger than \citet{Frankel2025}'s TESS sample. The remaining stars
have a median relative mass error of about $17\%$ and a median mass of $\sim \SI{1.22}{\msol}$.

\begin{figure*}
\begin{center}
\includegraphics[width=2\columnwidth]{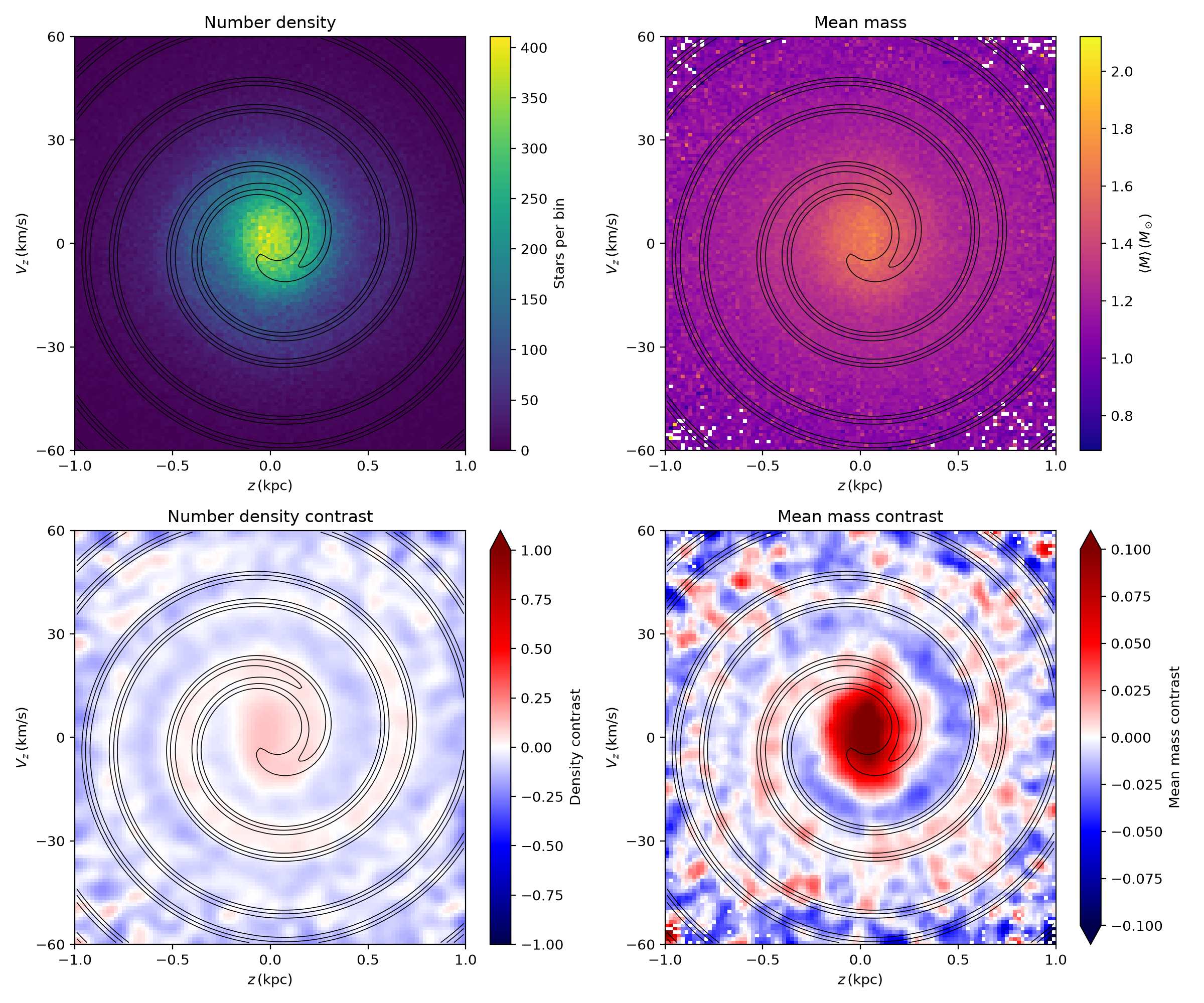}
\end{center}
\caption{
The vertical phase space distribution in a Solar neighbourhood volume of the sample
with asteroseismic masses. The top row shows the number density (top left) and mean mass
maps (top right). The bottom row shows the corresponding number density contrast
and mean mass contrast. All four
panels are overlaid with contours of the perturbation of a phase spiral fit to
the stellar number density.
The colour scale for mean mass
contrast is 10 times smaller compared to the colour scale for number density contrast
to enhance visual clarity as the phase spiral in mean mass is relatively weak.
}\label{fig:mass_spirals_local_volume}
\end{figure*}

We transform the stars using the same coordinate frame described in Sec.~\ref{sec:coordinate_frame}.
Fig.~\ref{fig:mass_spirals_local_volume} shows the number counts and mean mass in the $z-V_{z}$
plane along with their contrast with respect to a smooth background. The number count
density contrast is calculated like in earlier sections, however, the mean mass contrast is
derived from a bivariate kernel density estimation method, described in Appendix~\ref{appendix:bivariate_kde}.
We fit phase spiral parameters to the number count distribution and overlay its perturbation's
contours in each panel. The mean mass contrast map shows an excess in its centre, which is
connected to a weaker arm that spirals outwards and approximately follows the density spiral fit. The alignment of the elevated mean stellar mass spiral
with the number density spiral is consistent with younger stars
contributing significantly to the overdensity.

The approximate fitted amplitude relative background of the mass spiral is $\sim 0.5\%$,
while the number density spiral's amplitude is about $6\%$. The amplitudes were calculated by fitting a phase spiral to
the mean mass and number density maps, respectively.

\begin{figure*}
\begin{center}
\includegraphics[width=2\columnwidth]{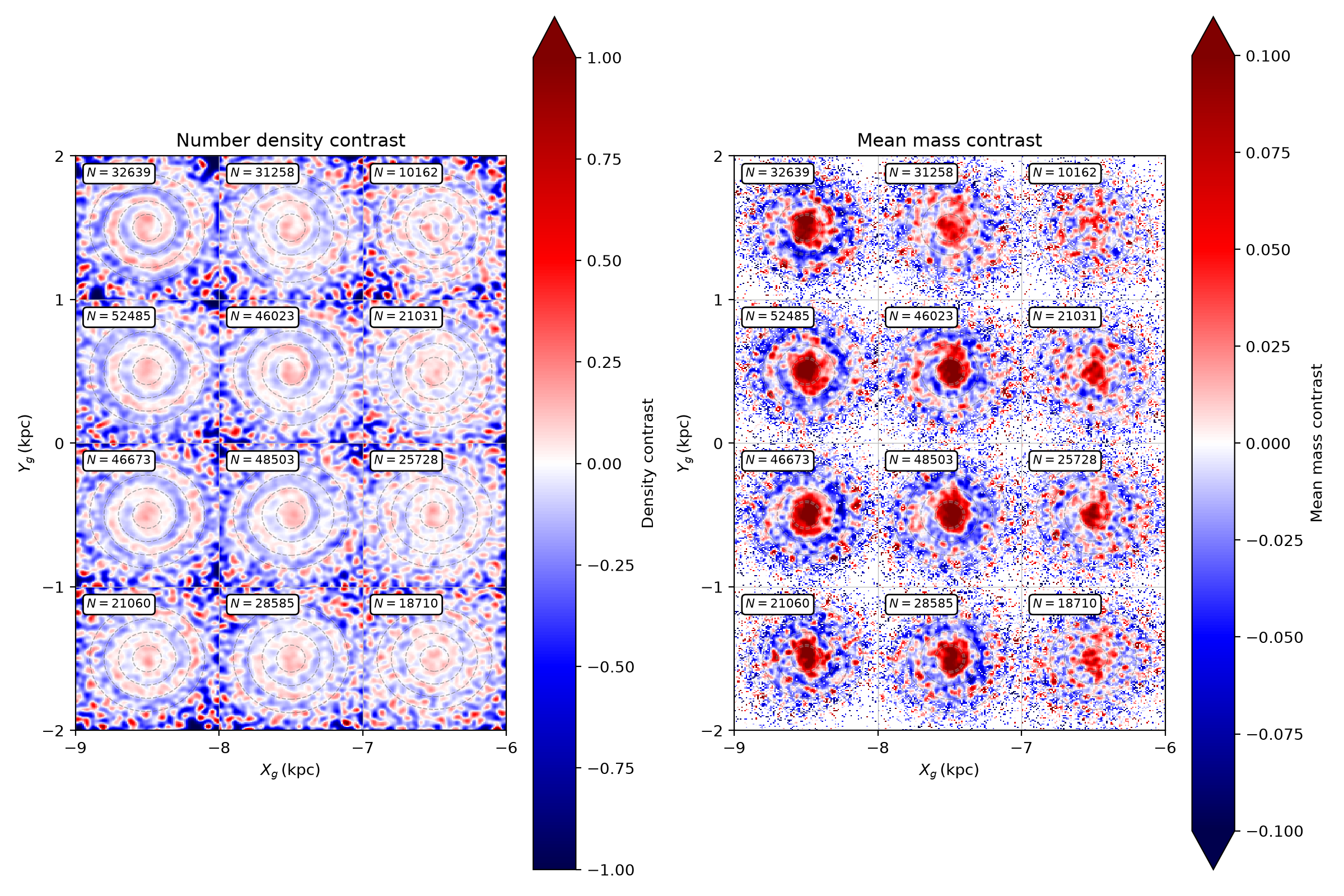}
\end{center}
\caption{
The number density and mean mass contrast maps of the Solar neighbourhood sample with
asteroseismic masses, grouped into 12 cells in guiding centre coordinates $(X_{g}, Y_{g})$.
Each cell shows the distribution in $(z, V_{z})$, with number density contrast on the left
and mean mass contrast on the right, plotted within the bounds
$z \in [-1, 1]~\si{\kilo\parsec}$ and $V_{z} \in [-60, 60]~\si{\kilo\meter\per\second}$.
Dashed ellipses mark phase space radii of $0.2, 0.4, 0.6$ and $\SI{0.8}{\kilo\parsec}$,
scaled using a scale factor fitted to each cell. The number of stars contained within
each cell is annotated in the top left of each cell.
The colour scale for mean mass
contrast is 10 times smaller compared to the colour scale for number density contrast
to enhance visual clarity as the phase spiral in mean mass is relatively weak.
}\label{fig:mass_spirals}
\end{figure*}

The size of the \gaia\ DR4 sample compared to previous studies, prompted us to investigate
whether the mass spiral could be resolved in regions across guiding centre space. 
The local volume was split into cells in the $X_{g}-Y_{g}$ plane, creating a grid of 12 cells
of size $\SI{1}{\kilo\parsec}\times\SI{1}{\kilo\parsec}$, spanning
$X_{g}$ from $\SI{-9}{\kilo\parsec}$ to $\SI{-6}{\kilo\parsec}$ and $Y_{g}$ from
$\SI{-2}{\kilo\parsec}$ to $\SI{2}{\kilo\parsec}$.
Fig.~\ref{fig:mass_spirals} shows the number density contrast and mean mass contrast maps
for each cell in the grid. Several cells show spiral-like features in mean mass contrast,
though these are less distinct and clear compared to the spirals in the corresponding
number density contrast maps.

Spirals being less clear in mean mass contrast could be due to a few reasons.
As the cells contain $\sim \num{50000}$ stars or fewer, sampling noise and individual mass
uncertainties could weaken the mass spiral, which we already know from the full volume
is relatively weak at $0.5\%$. The mass contrast could also differ between cells and
as \citet{Frankel2025} showed, the prominence of spirals in mean mass, and in mean stellar labels in general,
is dependent on the mass gradient with respect to vertical action. A more in-depth analysis
of the mass spiral and its variance across the disc is beyond the scope of this study.

\subsection{Limitations and Future Work}\label{sec:limitations} 
\subsubsection{Survey Limitations}\label{sec:survey_limitations} 
Despite the improvements in the spatial coverage and stellar sample size in \gaia\ DR4 over
\gaia\ DR3, the analysis of the phase spiral's spatial variation is still limited by the survey.
In particular, dust extinction near the midplane suppresses the observed stellar density
around $z = 0$, which can severely distort or obscure phase spirals in certain regions.
As extinction becomes increasingly severe along more distant or dust-obscured lines of sight,
it limits the spatial extent over which the phase spiral can be reliably characterised.

A more careful treatment of the survey's selection function, such as those developed by the
\texttt{GaiaUnlimited} project for \gaia\ DR3 \citep{GaiaUnlimitedDR32023}, may help mitigate these effects and improve
the reliability of phase spiral measurements. Nevertheless, such corrections can not
fully compensate for regions where dust extinction renders the underlying stellar population
practically unobservable.

The fifth \gaia\ data release (DR5) is expected to provide even more precise astrometry
and more reliable radial velocity measurements, likely extending the region where we can study
the phase spiral further, although the limitations imposed by optical extinction will still remain.

Astrometry from future infrared observations, including those from the proposed GaiaNIR mission and NASA's Galactic
Nancy Grace Roman Space Telescope's Galactic Plane Survey, may offer a new means to probe
the dust-obscured regions of the Galaxy, enabling a more thorough study of the phase spiral
especially in distant regions currently obscured by dust.

\subsubsection{Planar Velocity Phase Spirals}\label{sec:planar_phase_spirals} 
Our analysis has focused exclusively on the phase spiral as seen in stellar number density,
however, it is well known that the \gaia\ phase spiral also appears when the
vertical phase space distribution is coloured by the planar velocities $V_{R}$ and $V_{\phi}$
\citep{Antoja2018}. As discussed earlier in Sec.~\ref{sec:moving_groups}, \citet{HuntRidges2020} demonstrated that spatially localised samples can exhibit coherent
patterns in mean radial velocity (see Fig.~\ref{fig:vr_bias}), when projected into $(X_{g}, Y_{g})$.
This complicates the analysis of planar velocity coloured phase spirals in the $(X_{g}, Y_{g})$ plane.

Additionally, the method adopted in this work is only suitable for characterising the phase
spiral in number count and can not characterise the planar velocity phase spirals
without substantial extensions. Some of the other
methods discussed in Sec.~\ref{sec:other_methods} have similar limitations as well.

The study of the planar velocity phase spirals would therefore require development or use
of a different fitting procedure along with careful accounting for the systematic effects
on the planar velocities in the $(X_{g}, Y_{g})$ plane, which is beyond the scope of the
this study.

\subsubsection{Model Limitations and Potential Improvements}\label{sec:model_limitations} 
Aside from its inability to characterise planar velocity phase spirals, the model and
fitting procedure presented in this work has several limitations.
It pre-supposes a particular phase spiral morphology which might not be applicable to all
observed phase spirals and it needs significant development to extend the method to be
able to characterise phase spirals coloured in different properties.

Currently, the implemented fitting procedure only supports the study of one-armed phase spirals. However, work
has been done by \citet{Alinder2024} to extend to two-armed spirals. We have explored
implementing this extension while introducing a new automated procedure to determine the
number of arms supported by the data. This would
help in studies of the two armed phase spiral which was found in the inner disc by \citet{HuntDR32022}.
However, we encountered a few problems with the implementation of this procedure in that increasing
the number of arms can lead to overfitting making it difficult to select the model and
selection criteria like the Akaike Information Criterion and the Bayesian Information Criterion
need to be calibrated against more realistic mocks.

Another gap in the framework is a lack of robust parameter uncertainties. As we elected
to use maximum likelihood estimation instead of the MCMC-based approach that was taken by \citet{Alinder2023},
we do not have quotable uncertainties or quantiles. As the process has a non-trivial background refinement step,
uncertainties estimated via bootstrap resampling might be useful to capture the uncertainty
of the fitting procedure. Such uncertainties can be used to characterise the fluctuations
from low particle count and noise that might be present in the parameter maps of Fig.~\ref{fig:dr4_alinder_maps},
helping to distinguish genuine structures from noise.

\section{Conclusion}\label{sec:conclusion} 
In this work, we have investigated the spatial variation of the \gaia\ phase spiral
using data from \gaia\ DR4. We applied a fitting procedure based on the model
introduced by \citet{Alinder2023} across the Galactic disc in the guiding centre coordinates
$(X_{g}, Y_{g})$. We constructed maps of the fitted phase spiral amplitude, orientation
and scale factor across this plane.

Our analysis reveals several coherent ridges of higher phase spiral amplitude at
$R_{g} \approx \SI{6}{\kilo\parsec}$, $R_{g} \approx \SI{8}{\kilo\parsec}$ and 
$R_{g} \approx \SI{10}{\kilo\parsec}$. We also measured the phase spiral amplitude across
the same region with three other independent methods developed by \citet{FrankelZebra2023, ThorPhaseSpiral2025} and \citet{Tavangar2026a}
and see that the two outermost ridges were recovered, lending confidence that these are
not simply artefacts of our particular chosen method. The innermost ridge was not clearly
recovered by the three other methods and as it lies in a region strongly affected by
observational selection effects, particularly dust extinction, its significance is uncertain.

Following the interpretation proposed by \citet{Tavangar2026b}, the three
ridges may represent successive windings of a larger scale spiral of high phase spiral amplitude in the MW,
called the ``macro-spiral'', arising from a past perturbation of the MW's disc.
Measuring the separation of adjacent ridges in guiding radius, $R_{g}$, we calculate the implied macro spiral
winding time to be around $0.6\text{--}\SI{1}{\giga\year}$ which is broadly consistent
with estimates of the phase spiral winding time and Sgr's penultimate crossing. We also
measured a winding time of $\SIrange{1}{2.1}{\giga\year}$ which is much longer than the other
two measurements, likely due to a possible spur of the R8 ridge. However, the
limited spatial extent of our DR4 sample prevents us from establishing whether these ridges
truly belong to a single disc-spanning structure.

The two outermost ridges at $R_{g} \approx \SI{8}{\kilo\parsec}$ and 
$R_{g} \approx \SI{10}{\kilo\parsec}$ also appear to align with the kinematic moving groups,
with the $R_{g} \approx \SI{8}{\kilo\parsec}$ ridge being associated with the Sirius and Hyades--Pleiades
moving groups while the $R_{g} \approx \SI{10}{\kilo\parsec}$ is coincident with the Hat
moving group. As the moving groups have been linked to the Galactic bar's resonances before,
there is a possible connection between the phase spiral and bar resonances that may explain
the correspondence between these features, although this is complicated by the region
associated with the Hercules slow branch exhibiting low phase spiral amplitude.

The orientation and scale factor maps show relatively smooth large-scale
variations. The orientation shows an approximately linear dependence on both guiding radius
$R_{g}$ and conjugate azimuthal angle $\theta_{\phi}$ which we characterised with a simple
linear model. Despite its relative smoothness, there is also a prominent discontinuous region.
Visual inspection of the vertical phase space on either side of the discontinuity and inside
it showed a distinct change in the orientation and morphology of the phase spiral, suggesting
that it may not be simply an artefact of the fitting procedure. In contrast, the scale factor
shows relatively little variation with conjugate angle
and is mostly radially dependent. A few regions also contain fitted scale factors that reach
the imposed parameter bounds, potentially indicating that the scale factor is poorly constrained
there.

The high degree of smoothness and coherent structures found in all three parameter maps
indicate that the phase spiral is present across large parts of the disc and varies smoothly,
suggesting that the phase spiral is a large-scale and coherent feature of the Milky Way's
disc. This suggests that formation scenarios featuring a common large-scale perturbation
are favoured opposed to more localised excitation mechanisms.

We also examined the phase spiral encoded in mean mass using asteroseismic masses from
\citet{HonStello2026} in a Solar neighbourhood sample,
showing that the mass spiral roughly follows the shape of the
usual number density spiral with a fitted amplitude of about $0.5\%$. Additionally, we studied the mean mass phase spiral in a
grid in the guiding centre plane $(X_{g}, Y_{g})$ finding that spirals in mean mass are
often less resolved than spirals in number density.
This may be due to sampling issues, uncertainties in the mass or other physical factors
like varying mass gradients which will need to be explored in future studies.

Although we have studied a relatively large region of the disc, spanning $\SIrange{2}{12}{\kilo\parsec}$
in guiding radius and about $\SI{60}{\degree}$ in conjugate azimuthal angle,
the spatial extent of our analysis remains limited by the survey's selection function,
despite \gaia\ DR4's improvements over DR3.
This is due to the number of stars declining with distance from the Sun and
also the effects of dust extinction, especially in the midplane. A more careful treatment
of \gaia's selection function may allow our analysis to be extended even more while
also providing greater confidence in the structures we have identified already.
Future \gaia\ releases will further improve the sampling of more distant stars,
allowing our analysis to extend even further in the $(X_{g}, Y_{g})$ plane.
Nevertheless, dust extinction will still remain a significant limitation especially
as the study extends far beyond the Solar neighbourhood, as even with an increased number
of sources, dust will still continue to obscure large portions of the Galactic midplane.
This will distort the vertical phase space distributions of distant regions
making analysis of the phase spiral difficult. Future infrared astrometric surveys
such as the proposed GaiaNIR mission and NASA's Nancy Grace Roman
Space Telescope's Galactic Midplane survey may help to probe the
more dust obscured regions of Galaxy.

\section*{Acknowledgements}\label{sec:acknowledgements} 
We would like to thank Marie Barbillon and Nicolas Cristi for their assistance
and providing the data used in this work. We also like to acknowledge the members of the
\textit{Galacticos} research group at the University of Sydney for their helpful discussions
and constructive feedback.
This work has made use of data from the European Space Agency (ESA) mission
{\it Gaia} (\url{https://www.cosmos.esa.int/gaia}), processed by the {\it Gaia}
Data Processing and Analysis Consortium (DPAC,
\url{https://www.cosmos.esa.int/web/gaia/dpac/consortium}). Funding for the DPAC
has been provided by national institutions, in particular the institutions
participating in the {\it Gaia} Multilateral Agreement.
D.S. is supported by the Australian Research Council (DP250104267).
We used the following Python packages during the analysis and creation of figures presented in this paper,
\verb|AGAMA| \citep{Agama},
\verb|Numpy| \citep{Numpy2020},
\verb|SciPy| \citep{Scipy2020},
\verb|astropy| \citep{Astropy2013, Astropy2018, Astropy2022},
\verb|galpy| \citep{galpy2015},
and \verb|matplotlib| \citep{matplotlib2007}.

\section*{Data Availability}\label{sec:data_availability}
The data associated with this article is available to be shared on request.
The source code for the phase spiral fitters and mock data generator are available at:
\begin{enumerate}
\item{Phase spiral fitter\\
	\url{https://github.com/pavyamsiri/phasmix}
}
\item{Mock spiral generator\\
	\url{https://github.com/pavyamsiri/phasmix-mock}
}
\end{enumerate}

\section*{AI Disclosure}\label{sec:ai_disclosure} 
Generative AI tools, primarily OpenAI's GPT models (GPT-5.6 and later GPT-6 models)
and, to a lesser extent, Anthropic's Claude were used throughout this research to assist
with software development, literature exploration and manuscript preparation.

During software development, generative AI tools were used extensively through both
chat interfaces and coding agents to assist with code generation,
prototyping, debugging and optimisation,
particularly in the implementation of the software libraries developed for this work.
Development involved a combination of manually written code and AI-assisted implementations,
with AI-generated prototypes often serving as references for subsequent manual implementation
which might be further refined with AI-assisted edits.
AI-assisted code used in the scientific analysis was subject to human review,
testing and validation, with code that was mostly AI-generated and could not be
adequately understood or verified excluded from the analysis.
These tools were also used for routine programming tasks and the development and
refinement of some figures, with the resulting visualisations checked against the underlying
data.

During the research and analysis process, generative AI was used as a discussion aid to
explore possible interpretations of the results along with extensive discussion amongst
peers. As part of the process, AI was used to help identify potentially relevant
literature which was subsequently studied by the authors.

In preparing the manuscript, generative AI tools were used to suggest improvements to
wording, structure, clarity and the logical flow of arguments. In some instances, preliminary
notes or loosely structured arguments were provided to generate more coherent passages to
serve as inspiration. The resulting suggestions were critically reviewed and often
rewritten or substantially edited by the authors.

All scientific conclusions, methological decisions and final manuscript content remain the
responsibility of the authors.

\bibliographystyle{mnras}
\begingroup
\raggedright
\bibliography{references}
\endgroup

\appendix
\section{Details of Phase Spiral Model and Fitting Procedure}\label{appendix:model_details} 
We describe the adopted phase spiral model and fitting procedure in greater detail than
in Sec.~\ref{sec:model}.

We retain the model of \citet{Alinder2023} but modify their fitting procedure, such as
their background estimation and optimisation procedures, which may make our implementation
behave slightly differently.

\subsection{The Model}
A phase spiral in the vertical phase plane $z-V_{z}$ can be thought of as the product
of a smooth background $B(z, V_{z})$ and a perturbation $P(z, V_{z})$ that encodes
the shape of the phase spiral
\begin{equation}
	N(z, V_{z}) \approx P(z, V_{z}) \cdot B(z, V_{z})
	\label{app_eqn:model_product}
\end{equation}
where $N(z, V_{z})$ is the observed number density.

The perturbation is modelled in $(r_{\mathrm{ps}}, \theta_{\mathrm{ps}})$,
the polar coordinates of the scaled vertical phase plane $(z, V_{z}/S)$:
\begin{equation}
	P(z, V_{z}) = P(r_{\mathrm{ps}}, \theta_{\mathrm{ps}})
	= 1 + \alpha \cdot g(r_{\mathrm{ps}})
	\cos\left(\theta_{\mathrm{ps}} - \phi_{s}(r_{\mathrm{ps}}) - \theta_{0}\right)
	\label{app_eqn:widmark_perturbation_form}
\end{equation}
where $\alpha$ is the perturbation's dimensionless amplitude, $g(r_{\mathrm{ps}})$ is a flattening
function that suppresses the perturbation towards the centre of the phase plane and
$\theta_{0}$ is a constant phase offset.

In the scaled plane, $r_{\mathrm{ps}}$ is the distance from the origin
and $\theta_{\mathrm{ps}}$ is the angle from the positive $z$-axis.
Curves of constant $r_{\mathrm{ps}}$ are ellipses in the original
$(z, V_{z})$ plane. The coordinates are defined by
\begin{align}
    r_{\mathrm{ps}}      &= \sqrt{z^2 + \frac{V_{z}^2}{S^2}} \label{app_eqn:phase_distance} \\
    \theta_{\mathrm{ps}} &= \mathrm{arctan2}\left(V_{z}, S \cdot z\right) \label{app_eqn:phase_angle}
\end{align}
where $S$ is the scale factor that encodes the relative scaling between the $z$ and $V_{z}$
axes.

Assuming the units of $z$ are in terms of $\si{\kilo\parsec}$ and $V_{z}$ is in $\si{\kilo\meter\per\second}$,
then we say that $S$ has units $\si{\kilo\meter\per\second\per\kilo\parsec}$ meaning that
$r_{\mathrm{ps}}$ has units of length $\si{\kilo\parsec}$. In these assumed units, $S$ has units equivalent to
frequency, and so $S$ is in a way an indirect measure of the vertical orbital frequency
of the distribution.

The phase radius $r_{\mathrm{ps}}$ has at most a quadratic dependence on the spiral's phase $\phi_{s}(r_{\mathrm{ps}})$
\begin{equation}
	r_{\mathrm{ps}} = b\phi_{s} + c \phi_{s}^2
\end{equation}
where $b$ is the linear winding parameter and $c$ is the quadratic winding parameter.
In this model we require $b > 0$ and $c \geq 0$. In the
case where the quadratic winding parameter is zero, $c = 0$, the spiral reduces to the Archimedean spiral which means the
spiral phase $\phi_{s}(r_{\mathrm{ps}})$ has the solution
\begin{equation}
	\phi_{s}(r_{\mathrm{ps}}) = \frac{r_{\mathrm{ps}}}{b} \label{app_eqn:archimedean_spiral_solution}
\end{equation}
and in the case where $c$ is strictly positive\footnote{
We impose a small tolerance such that when $c \leq 10^{-10}$ in the adopted units, we treat it as if $c = 0$ to avoid numerical instabilities.
} we instead have the solution
\begin{equation}
	\phi_{s}(r_{\mathrm{ps}}) = -\frac{b}{2c}
	+ \sqrt{{\left(\frac{b}{2c}\right)}^{2} + \frac{r_{\mathrm{ps}}}{c}}
	\label{app_eqn:quadratic_spiral_solution}
\end{equation}

The central flattening function $g(r_{\mathrm{ps}})$ is taken to be sigmoid like in \citet{Alinder2023}
who in turn have adopted it from \citet{Widmark2021b}
\begin{equation}
	g(r_{\mathrm{ps}}) = \mathrm{sigm}\left(\frac{r_{\mathrm{ps}} - \rho}{\SI{0.1}{\kilo\parsec}}\right)
	\label{app_eqn:flattening_function}
\end{equation}
with the sigmoid function being defined as
\begin{equation}
\mathrm{sigm}(x) = \frac{1}{1 + e^{-x}} \label{app_eqn:pure_sigmoid}
\end{equation}
and $\rho$ is the radius parameter, determining the scale radius of the flattened region. The
aim of this flattening term is to suppress the spiral pattern in the centre of the phase
plane as stars in that region are affected by small perturbations that weaken the phase spiral.

The perturbation is thus described by six free parameters, i.e. 
\begin{enumerate}
\item{The amplitude $\alpha$}
\item{The linear winding parameter $b$}
\item{The quadratic winding parameter $c$}
\item{The angle offset $\theta_{0}$}
\item{The scale factor $S$}
\item{The flattening function distance $\rho$}
\end{enumerate}
whose adopted uniform priors are shown in Table~\ref{tab:prior}.
The smooth background and perturbation are fit in an iterative process that we will
describe in the next section.

\subsection{Fitting Process}
We first outline the fitting procedure, then describe each stage in detail. We highlight
departures from \citet{Alinder2023} and specify our choices where the published procedure
leaves ambiguity.

\subsubsection{High Level Overview}
We fit the six free parameters of the model given a distribution of stars on the $z-V_{z}$
plane by first constructing a 2D histogram in which $N_{ij}$ is the number of stars
in the bin with indices $i$ and $j$ along the $V_{z}$ and $z$ axes, respectively.
In our chosen convention, the $z$-axis is indexed by the column $j$ (horizontal) and the
$V_{z}$ axis by the row $i$ (vertical). The bin width and extent of the region
considered in the histogram can be freely chosen to fit with the datasets studied, but it should contain most of the stars.

The parameters of the perturbation $P$ are fit by considering the likelihood $\mathcal{L}$
given by
\begin{equation}
\ln{\mathcal{L}} = -\frac{1}{2}\sum_{ij}
\frac{\mathrm{mask}_{ij}^{2} \cdot {\left(N_{ij} - P_{ij} \cdot B_{ij}\right)}^{2}}
{P_{ij} \cdot B_{ij}} \label{app_eqn:likelihood}
\end{equation}
where $N$ is the observed count, $B$ is the background and $P$ is the
perturbation. The subscripts $ij$ indicate that these quantities are evaluated at the
centre of the bin indexed by $ij$.
The likelihood also features a mask term which is a weighting function used to reduce
contributions from the sparsely
populated outer regions in the phase plane to limit the effect of noise in the fitting.
The mask is given by
\begin{equation}
\mathrm{mask}(z, V_{z}) =
-\mathrm{sigm}\left(
    {\left(\frac{z}{\SI{1}{\kilo\parsec}}\right)}^{2}
    + {\left(\frac{V_{z}}{\SI{40}{\kilo\metre\per\second}}\right)}^{2}
    - 1
\right)
+ 1 \label{app_eqn:alinder_mask}
\end{equation}
which we have adopted from \citet{Alinder2023}. The exact scalings were determined via data
analysis by \citet{Alinder2023}. Note that the sum will only run over bins
where the expected count $P_{ij}B_{ij}$ is strictly positive.
There is a potential issue here where backgrounds with an excessive number of zeroed bins
can have an artificially inflated log-likelihood despite being a poor fit otherwise
as we skip summing over these bins. This tends to not be a problem as the number of zeroed
bins can't be arbitrarily increased by fitting.

The log-likelihood $\ln\mathcal{L}$ and log-prior $\ln P_{\mathrm{prior}}$ together define
the log-probability $\ln p$
\begin{equation}
\ln p = \ln\mathcal{L} + \ln P_{\mathrm{prior}}
\label{app_eqn:probability}
\end{equation}
which we use to evaluate the best fitting perturbation. The log-prior $\ln P_{\mathrm{prior}}$
is defined to be zero for parameter vectors which are in bounds and is $-\infty$ otherwise.

The best fitting parameters is measured by evaluating this log-probability either through
Markov chain Monte Carlo (MCMC) sampling or a maximum likelihood estimation (MLE).

This fitting process, however, requires a suitable smooth background for the perturbation
to be fit against. \citet{Alinder2023} proposed an iterative method to fit a background
which we will call ``background refinement''.

We first estimate the background by deriving it from the data itself, the details of which
we will defer to a later section.

From that initial estimated background which we will denote $B_{0}$, we fit against it to get
a perturbation $P_{0}$. This forms the first accepted perturbation and background pair
$(P_{0}, B_{0}$ which we will update according to the following rule
\begin{equation}
	\widetilde{B}_{n+1} = \mathrm{smooth}(N / \max(P_{n}, \epsilon)) \label{app_eqn:background_update}
\end{equation}
that is, given the accepted pair $(P_{n}, B_{n})$ at iteration $n$, the next smooth
unnormalised background candidate $\widetilde{B}_{n+1}$ is the observed distribution $N$
divided by our current best fitting spiral perturbation $P_{n}$
which is then smoothed out by some function (we will describe this later).
In order to avoid singularities from division, we regularise the division by dividing
by a fixed small value, $\epsilon = 10^{-10} > 0$ in cells where $P_{n} < \epsilon$.

We then normalise this candidate $\widetilde{B}_{n+1}$ such that the total predicted count
is equal to the total observed count
\begin{equation}
B_{n+1}
=
\widetilde{B}_{n+1}
\frac{\sum_{i,j}N_{ij}}
     {\sum_{i,j}(\widetilde B_{n+1})_{ij}(P_n)_{ij}} \label{eqn:background_normalisation}.
\end{equation}

At iteration $n$ we denote the change in log-probability between pairs as
\begin{equation}
	\Delta \ln p_{n} = \ln p_{n+1} - \ln p_{n}
    \label{eqn:delta_lnp}.
\end{equation}
The new pair $(P_{n+1}, B_{n+1})$ is accepted if $\Delta \ln p_{n} > 0$, otherwise refinement terminates.
We avoid unbounded iterations by terminating refinement after a maximum of 50 iterations.
In both termination cases, the last accepted pair is returned.

To summarise the procedure:
\begin{enumerate}
\item{Estimate the initial background $B_{0}$ by constructing suitable background from the data.}
\item{Find the best fitting spiral perturbation to $B_{0}$ to get $P_{0}$ using Eqn.~\ref{app_eqn:probability}
as the log-probability. This gives the first accepted pair $(P_/{0}, B_{0})$.}
\item{Propose a new background $B_{n+1}$ via Eqn.~\ref{app_eqn:background_update} based on
the current accepted perturbation $P_{n}$.}
\item{Find the best fitting spiral perturbation $P_{n+1}$ to background $B_{n+1}$, using
$P_{n}$ as one of the starting guesses.}
\item{For the candidate pair $(P_{n+1}, B_{n+1})$, calculate $\Delta \ln p_{n}$.
If $\Delta \ln p_{n} > 0$, accept the candidate. Repeat the process
until a candidate fails to improve the log-probability or 50 refinement iterations have been
performed, then return the last accepted pair.
}
\end{enumerate}

\subsubsection{Initial Estimate of the Background}
In \citet{Alinder2023}'s original implementation of the method, they estimate the background
by applying \scipy's Gaussian kernel density estimation (KDE) to the observed stars
using Scott's rule \citep{ScottRule1992} to determine the kernel's size. This process
reduces phase spiral features in order to isolate out the background distribution.
In addition to the smoothing by the KDE process, they also impose a symmetry
about the axis $V_{z} = 0$ as they assume the background velocity distribution to
be symmetric. However, the method in which this symmetry was imposed
was not explicitly explained.

We surmised that this was done by duplicating the stars that fell within the bounds of
the histogram $N_{ij}$ and then negating the duplicates' vertical velocity $V_{z}$. This
set of stars was then supplied into \scipy's \texttt{stats.gaussian\_kde} where it was evaluated
at the histogram bins' centres. We normalised the
evaluated KDE so that its summed expected count equals the observed count within the grid,
$N = \sum_{i,j} N_{ij}$.

This process should smooth out and hence remove the phase spiral features from the data
while keeping the overall morphology of the background distribution.
The imposed $V_{z} = 0$ symmetry will also help to remove some of the non-background
features as well.

A problem we have encountered with \citet{Alinder2023}'s KDE based method is that computing
the background can be computationally expensive. As the KDE relies on the stars' heights
and velocities directly, its performance scales with the number of stars, and can take
several minutes. This cost limited its application when we required large numbers of fits
when studying the spatial variation of the phase spiral.

We experimented with approximating the KDE method's result by smoothing the binned data
$N_{ij}$ and then taking the average of that smoothed data with a version of itself flipped
about the $V_{z} = 0$ axis to impose the symmetry. This process tends to be much faster,
with a speedup of roughly $\num{3000}$ times ($\sim \SI{0.03}{\second}$) over the KDE method ($\sim \SI{90}{\second}$)
for a mock data sample of $\num{500000}$ stars on a $100 \times 100$ grid.

We also explored imposing axisymmetry on the initial background with respect to some scaled
coordinates for application in fitting spirals in vertical action-angle space. In this
space, an equilibrium distribution is uniform in vertical conjugate angle, barring any observational
effects. We tried adopting this estimator in $z-V_{z}$ coordinates as well. This imparts a
few benefits, namely, that $V_{z} = 0$ symmetry is insufficient in removing phase spiral
structure from the background. By averaging the distribution azimuthally in scaled coordinates,
we can produce a background without any spiral structure present. In our tests, this yielded
more visually plausible backgrounds, particularly when background refinement was disabled.

Note that for the backgrounds used in the fitting procedure, the imposed symmetries are only applied
for the initial estimate and these constraints are relaxed during refinement, allowing the
backgrounds to be flexible to the observed data.

The axisymmetric background in the $z-V_{z}$ plane was estimated as follows.

We construct this estimate by assuming axisymmetry in scaled
coordinates $(r_{\mathrm{bg}}, \theta_{\mathrm{bg}})$, which removes non-axisymmetric structures
like the phase spiral from the background. The assumption of axisymmetry is only used
for this initial estimate and is relaxed during the subsequent background refinement process.

The coordinates $(r_{\mathrm{bg}}, \theta_{\mathrm{bg}})$ are defined in the same way as
$(r_{\mathrm{ps}}, \theta_{\mathrm{ps}})$ in Eqn.~\ref{app_eqn:phase_distance}
and Eqn.~\ref{app_eqn:phase_angle},
differing only in the scale factor used\footnote{The scale factor of the phase spiral need
not be the same as that of the background, as the former describes the spiral perturbation
while the latter is derived from the entire distribution.}.
The scale factor of the background is estimated by
\begin{equation}
	S_{\mathrm{bg}} = \frac{\operatorname{std}(V_z)}{\operatorname{std}(z)} \label{eqn:background_sfactor}
\end{equation}
where $\operatorname{std}(z)$ and $\operatorname{std}(V_{z})$ denote the standard deviations
of the stars in $z$ and $V_{z}$, respectively.

We divide $r_{\mathrm{bg}}$ into 100 equally spaced bins from $r_{\mathrm{bg}} = 0$ to the largest value of
$r_{\mathrm{bg}}$ implied by the $(z, V_{z})$ grid used to histogram the data earlier\footnote{
The rightmost edge of the bins was actually chosen to be $1.001$ times larger
than the largest value of $r_{\mathrm{bg}}$ so that the outermost grid points also fall within the bins.
}. We then construct an azimuthally averaged number density profile $\rho_{\mathrm{prof}}(r_{\mathrm{bg}})$
where the values in each radial bin $k$ are given by
\begin{equation}
	\rho_{\mathrm{prof},k} = \frac{n_k} {\pi\left(r_{k+1}^{2}-r_k^{2}\right)}
\end{equation}
where $n_{k}$ denotes the number of stars in the $k$-th radial bin, and $r_{k}$ and $r_{k+1}$
are its lower and upper edges.
This profile is then smoothed by a 1D Gaussian filter with a smoothing width of two radial bins
with boundary mode set to reflect.

Finally, we linearly interpolate the binned profile onto the $(z, V_{z})$ grid and normalise
the resulting background $B_{0}$ such that its total count is equal to the observed number of stars.

\subsubsection{Updating the Background During Refinement}
The updated background $B_{n+1}$ at iteration $n$ is constructed by following Eqn.~\ref{app_eqn:background_update}.
Essentially it is the data divided by the previous best fitting perturbation $P_{n}$ which is
then smoothed by some function.

As the background is multiplied with the perturbation to get the observed count,
the smoothing step is essential to avoid overfitting the data as without smoothing it is
possible that the background will be a direct fit to the data itself.

\citet{Alinder2023} chose to use a uniform box filter of kernel size $3\times3$, meaning for
every pixel in the unsmoothed background, the filter would average the pixel with its 8 nearest
neighbours to smooth the data.

In our tests, this smoothing was insufficient to remove residual spiral structure, leading
to the phase spiral signal gradually being absorbed into the background in successive iterations.

We attempted to remedy this by instead using a Gaussian filter where kernel widths
calibrated to the data to remove the spiral features more effectively.
For this work in particular, we chose kernel widths of $\sigma(z) = \SI{0.1}{\kilo\parsec}$
and $\sigma(V_{z}) = \SI{5}{\kilo\meter\per\second}$, determined after testing.

\subsubsection{Finding the Best Fitting Parameters}
\citet{Alinder2023} chose to fit the parameters using the log-probability defined in Eqn.~\ref{app_eqn:probability}
by using an MCMC-based approach. They used the Python package \texttt{emcee} \citep{emcee2013}
to sample the parameters, choosing the median sample as the best fitting perturbation.

When testing, we found that the posterior could be multimodal, making the median parameters
poor representatives of the best fitting parameter vector. To avoid this, we elected to
estimate the best fit parameters by optimising the log-likelihood within the adopted
parameter bounds. This is equivalent to maximum likelihood estimation (MLE).

MLE no longer requires posterior sampling allowing us to use a global optimisation
algorithm instead of a MCMC sampler. This approach no longer provides posterior uncertainties
or quantiles but from our tests does greatly increase the speed of the fits.

In our implementation we have implemented a differential evolution global optimiser \citep{DifferentialEvolution1997}
which we have based off the implementation in \scipy\ \citep{Scipy2020} and also a multistart based
optimiser called \texttt{TikTak} \citep{TikTak2019}.

\section{Comparison with Alinder et al. 2023}\label{appendix:alinder_comparison} 
In this section, we compare our implementation of \citet{Alinder2023}'s phase spiral model
and fitting procedure to their published figures. Unless stated otherwise, we adopt their
selections and plotting conventions. Please refer to their paper for a thorough description
of how the figures were produced.

To reproduce their input \gaia\ DR3 sample, we apply their selection criteria to \gaia\ DR3,
using the photogeometric distances from \citet{BailerJones2021}. The corresponding
ADQL query is
\begin{lstlisting}[style=githublight,language=ADQLGH]
SELECT source_id, ra, dec, pmra, pmdec, r_med_photogeo, radial_velocity
FROM external.gaiaedr3_distance
JOIN gaiadr3.gaia_source USING (source_id)
WHERE parallax_over_error>=3
AND radial_velocity IS NOT NULL
AND r_med_photogeo IS NOT NULL
\end{lstlisting}
This selection yields $\num{31552449}$ stars, matching the reported sample size.

We transform the stellar positions and velocities into Galactocentric coordinates using
the described frame, placing the Sun at a distance $\SI{8.122}{\kilo\parsec}$ from the
Galactic centre and height of $\SI{20.8}{\parsec}$ above the Galactic midplane. The
Sun is located on the negative $x$-axis, at Galactic azimuth $\phi = \SI{180}{\degree}$
with $\phi$ decreasing in the direction of Galactic rotation. The adopted Solar cylindrical velocity
is $(V_{R,\odot}, V_{\phi,\odot}, V_{z,\odot}) = (-12.9, -245.6, +7.78)~\si{\kilo\meter\per\second}$\footnote{
\citet{Alinder2023} reports a negative Solar vertical velocity which seems to be a typographical
error as they report the positive $z$ direction to be towards the north Galactic pole which
would imply a positive vertical velocity for the Sun. Using a negative vertical velocity
produces very different results to their published work and so we chose to change the sign.
}.

In order to reasonably match their described fitting procedure, we choose to estimate the initial
background only imposing $V_{z} = 0$ symmetry, although we still utilise the Gaussian
smoothing based approach as opposed to the KDE method. We also elect to still use our
Gaussian smoother for the proposed background candidates in the background refinement process,
instead of the uniform box filter used by \citet{Alinder2023}. Instead of the dynamic binning
depending on the distribution's number of stars, we use a uniform binning of $\SI{25}{\parsec}$
bins in $z$ for $\SIrange{-1.2}{1.2}{\kilo\parsec}$ and $\SI{2}{\kilo\meter\per\second}$ bins
along the $V_{z}$ axis in the range $\SIrange{-60}{60}{\kilo\meter\per\second}$.

\begin{figure*}
\begin{center}
\includegraphics[width=1.7\columnwidth]{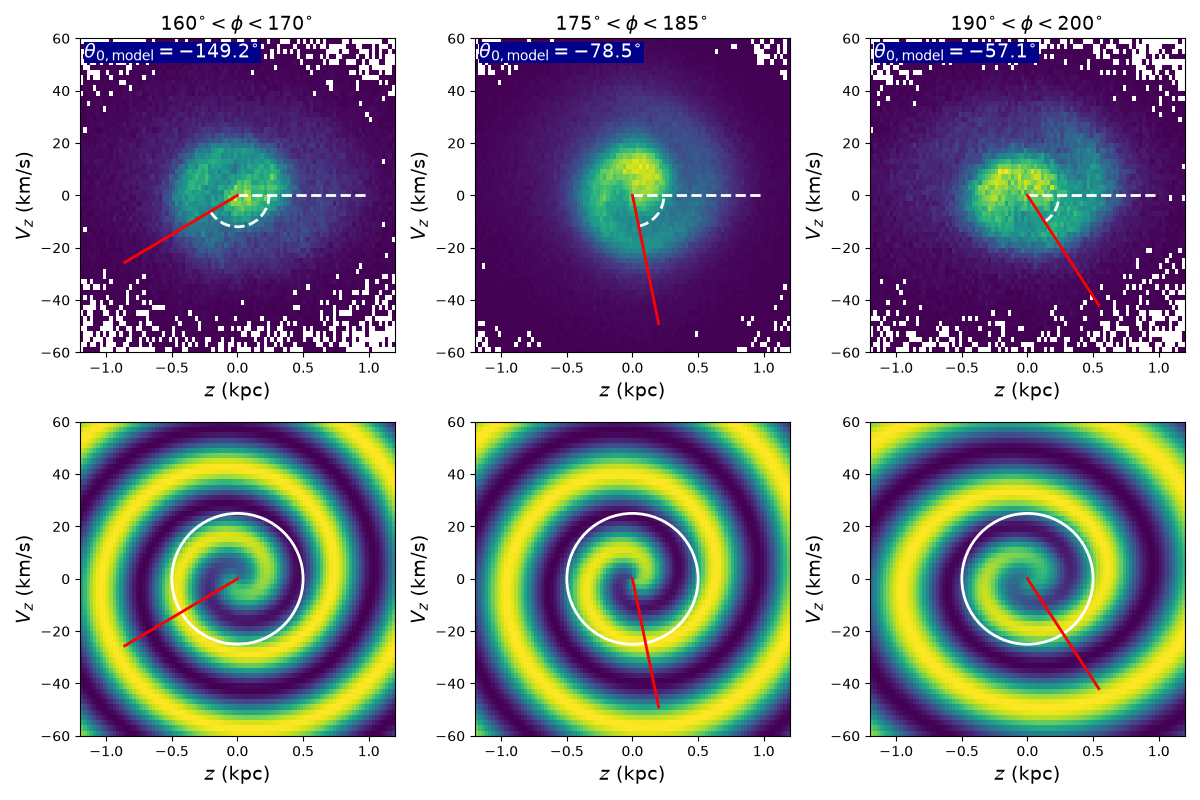}
\end{center}
\caption{
Our reproduction of \citet{Alinder2023}'s Fig.~8. This is a demonstration of the
phase spiral's rotation with Galactic azimuth $\phi$.
\textit{Top}: The phase spiral at low, medium and high Galactic azimuth marked with
its measured orientation angle in the solid line. A dashed line represents
$\theta_{0,\mathrm{model}} = 0$.
\textit{Bottom}: The corresponding fitted spiral perturbations marked with their measured
orientations as lines pointing outwards and rings representing the measurement distance
$r_{\mathrm{ps}} = \SI{500}{\parsec}$ used to define $\theta_{0,\mathrm{model}}$.
}\label{fig:alinder_fig8}
\end{figure*}

Their Fig.~8 is reproduced in our Fig.~\ref{fig:alinder_fig8}. This figure is a demonstration
of the rotation of the phase spiral across spatial azimuth $\phi$.
The underlying stellar vertical distributions are well reproduced in our figure, along
with the spiral perturbations on the bottom row. There is a noticeable difference in the measured model phases or orientations however.
This difference ranges from $\sim \SI{6}{\degree}$ in the sector bounded in azimuth by
$\SI{160}{\degree} < \phi < \SI{170}{\degree}$ to around $\SI{20}{\degree}$ in the other
sectors.

\begin{figure*}
\begin{center}
\includegraphics[width=2.0\columnwidth]{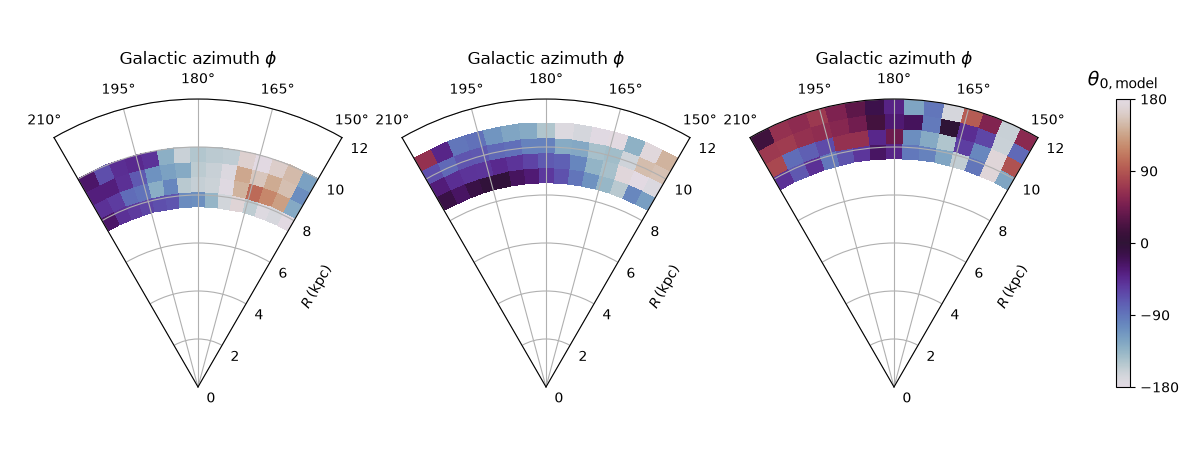}
\end{center}
\caption{
Our reproduction of \citet{Alinder2023}'s Fig.~10. This figure shows the measured
orientation of the phase spiral varying with radius and azimuth for three different angular
momentum selections.
\textit{Left}: Stars with angular momentum $|L_{z}|$ in the range $\SIrange{2000}{2200}{\kilo\parsec \kilo\meter\per\second}$.
\textit{Middle}: Stars with angular momentum $|L_{z}|$ in the range $\SIrange{2200}{2400}{\kilo\parsec \kilo\meter\per\second}$.
\textit{Right}: Stars with angular momentum $|L_{z}|$ in the range $\SIrange{2400}{2600}{\kilo\parsec \kilo\meter\per\second}$.
}\label{fig:alinder_fig10}
\end{figure*}

This difference in measurements of the orientation are also shown in Fig.~\ref{fig:alinder_fig10}
which shows our reproduction of their Fig.~10. This plot shows three polar plots of the phase
spiral's orientation varying with azimuth and radius in three different angular momentum bins.
Our reproduction is able to roughly capture the same patterns as in their figure, however,
there does seem to be more noise making the variations seem less smooth.

\begin{figure*}
\begin{center}
\includegraphics[width=2.0\columnwidth]{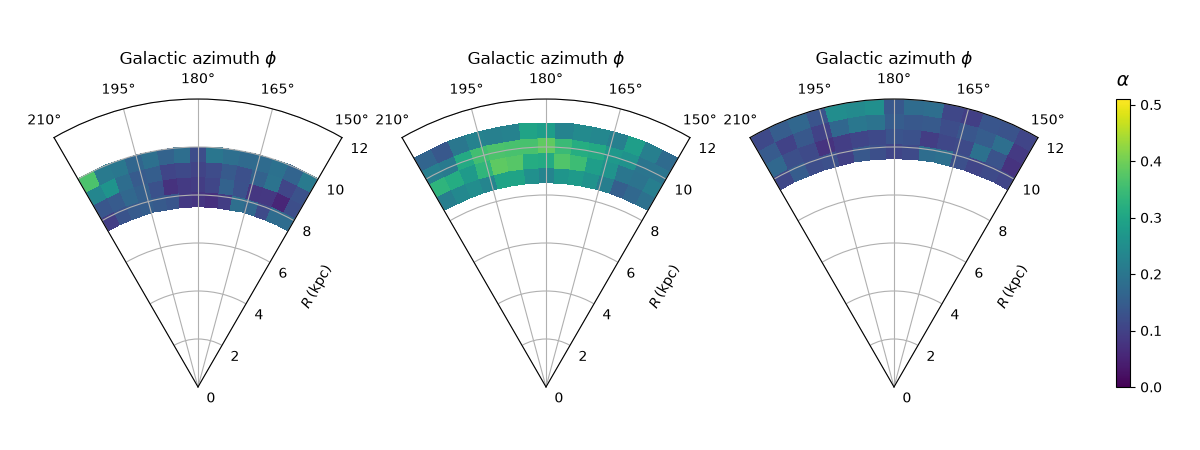}
\end{center}
\caption{
Our reproduction of \citet{Alinder2023}'s Fig.~12. This figure shows the measured
amplitude of the phase spiral varying with radius and azimuth for three different angular
momentum selections.
\textit{Left}: Stars with angular momentum $|L_{z}|$ in the range $\SIrange{2000}{2200}{\kilo\parsec \kilo\meter\per\second}$.
\textit{Middle}: Stars with angular momentum $|L_{z}|$ in the range $\SIrange{2200}{2400}{\kilo\parsec \kilo\meter\per\second}$.
\textit{Right}: Stars with angular momentum $|L_{z}|$ in the range $\SIrange{2400}{2600}{\kilo\parsec \kilo\meter\per\second}$.
}\label{fig:alinder_fig12}
\end{figure*}

\citet{Alinder2023}'s Fig.~12 shows similar plots of three different angular momentum
bins' variation in radius and azimuth for phase spiral amplitude $\alpha$. Our reproduction
can be seen in Fig.~\ref{fig:alinder_fig12}. Note that our colour bar differs from theirs
as in the maximum value is slightly lower $\sim 0.5$ rather than $\sim 0.6$. Even without
this change, it is clear that our amplitudes are slightly weaker than their plotted values.
It does not seem like we are able to match their amplitude maps in the left and right polar
plots, however, we still were able to reasonably match their middle polar plot barring
the weakened amplitude.

\begin{figure*}
\begin{center}
\includegraphics[width=2.0\columnwidth]{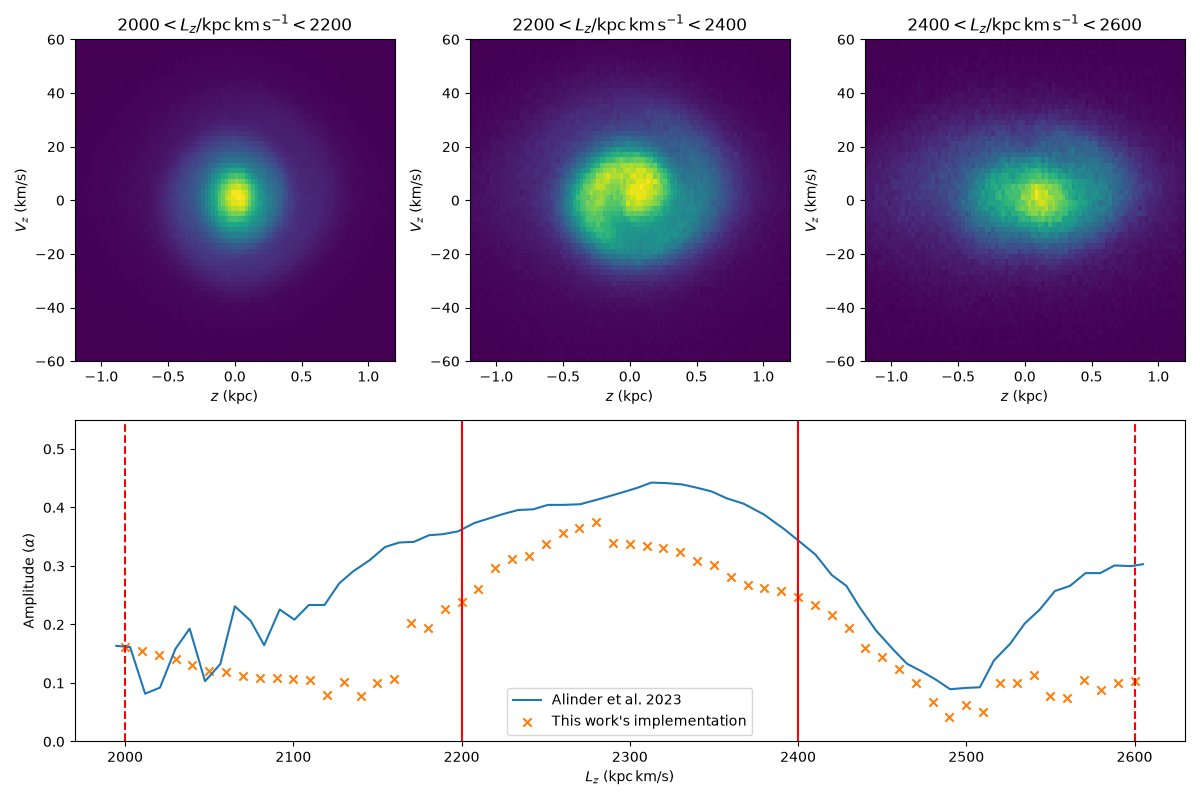}
\end{center}
\caption{
Our reproduction of \citet{Alinder2023}'s Fig.~11, showing the phase spiral
amplitude as a function of angular momentum.
\textit{Top}: The phase spiral in number density in low, medium and high angular momentum
bins.
\textit{Bottom}: The amplitude as a function of angular momentum. We plot reference values
as a solid line and overlay our measured amplitude as crosses.
The reference values were digitised from the published figure using \texttt{PlotDigitizer}
(\url{https://plotdigitizer.com/app}).
}\label{fig:alinder_fig11}
\end{figure*}

Finally, we reproduce their Fig.~11 in our Fig.~\ref{fig:alinder_fig11} which shows the
phase spiral amplitude as a function of angular momentum for stars that have cold radial orbits.
We see that again our measured amplitudes are often weaker than \citet{Alinder2023}'s
reported amplitudes, however, the approximate shape of the profile is kept. We do see
that our amplitude is noticeably weaker at high angular momentum.

Overall, we see that our phase spiral orientation is approximately equivalent to \citet{Alinder2023}'s
implementation on large-scales although it can noticeably differ even with approximately
the same distribution. There does seem to be a systematic bias weakening our measured
amplitudes compared to their measured amplitudes, although generally variations in the
amplitude tend to agree.

\section{Characterising Parameter Recovery}\label{appendix:parameter_recovery} 
To assess the accuracy and reliability of the fitting procedure, we apply it to idealised mock
data generated from the same parametric model. We consider the simple case of a single phase
spiral perturbation superimposed on a Gaussian background. Following Eqn.~\ref{eqn:model_product}
we construct an unnormalised probability density $f_{\mathrm{mock}}$
\begin{equation}
	f_{\mathrm{mock}}(z, V_{z}) = B(z, V_{z}) \cdot P(z, V_{z}) \label{eqn:mock_model_product}
\end{equation}
where the background is described by $B(z, V_{z})$
\begin{equation}
	B(z, V_{z}) = \exp\left[-\frac{1}{\sigma^2} \left(z^2 + \frac{V_{z}^2}{S_{\mathrm{bg}}^2}\right)\right] \label{eqn:mock_background}
\end{equation}
and $P(z, V_{z})$ has the same form as Eqn.~\ref{eqn:widmark_perturbation_form}. The
background is characterised by its variance $\sigma^{2}$ and scale factor $S_{\mathrm{bg}}$.

The resulting probability density is evaluated on a regular grid in the $z-V_{z}$ plane
and normalised to obtain a discrete probability distribution. From this distribution we
can sample the grid cells according to their probability to generate mock particles. Each
particle is assigned a random position in its selected cell to lessen discretisation
artefacts. Although we have only considered a single spiral component and a single background
component, the mock data generation procedure can be easily extended to accommodate more
complex backgrounds and perturbations as we only need to modify $f_{\mathrm{mock}}$ to
change the distribution of sampled particles. The mock data generator code is available
as the python package \texttt{phasmix-mock} and can be accessed on GitHub at
\url{https://github.com/pavyamsiri/phasmix-mock}.

Using the described mock data generator, we generate mock catalogues of varying spiral
and background parameters and compare the recovered parameters against
their known input values which we will call their ``true'' values.

We generate a scrambled eight-dimensional Sobol sequence of 256 points representing the
mock data generator parameters. The first six dimensions are scaled to the parameter bounds
laid out in Table.~\ref{tab:prior} to generate the phase spiral component while the last
two dimensions are used to determine the Gaussian background. The bounds for the Gaussian
background parameters were chosen to be $S_{\mathrm{bg}} \in [20, 120]~\si{\kilo\meter\per\second\per\kilo\parsec}$
and $\sigma^2 \in [0.01, 5]~\si{\kilo\parsec\squared}$. For each parameter combination
we sample four different catalogues with 1000, 10000, 100000 and 500000 particles. This
produces four sets of catalogues differing in number count, resulting in $256 \times 4 = 1024$
mocks in total.
The mock particles are then binned into 100 bins along $z$ in the range $[-1, 1]~\si{\kilo\parsec}$
and 120 bins along $V_{z}$ from $\SI{-60}{\kilo\meter\per\second}$ to $\SI{60}{\kilo\meter\per\second}$.

\begin{figure*}
\begin{center}
\includegraphics[width=2\columnwidth]{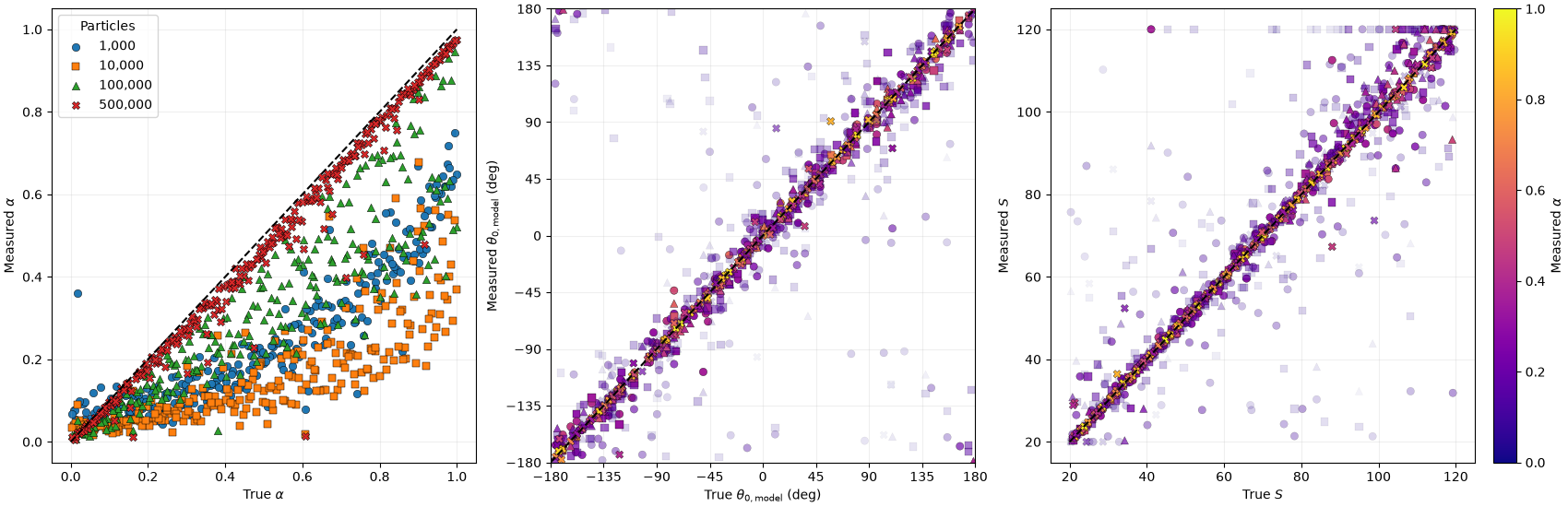}
\end{center}
\caption{
Recovery of mock phase spiral parameters by the phase spiral fitter with background refinement
enabled. The points represent mock data with parameters sampled using a Sobol sampler across
the parameter bounds specified in Table.~\ref{tab:prior}. Each point represents either
a mock spiral sampled with $\num{1000}$, $\num{10000}$, $\num{100000}$ or $\num{500000}$ particles, distinguished
by their marker shape shown in the left panel's legend.
\textit{Left}: The measured $\hat{\alpha}$ compared with its true $\alpha_{\mathrm{true}}$.
Each point is coloured by the number of particles it was sampled with.
\textit{Middle}: The measured $\theta_{0,\mathrm{model}}$ as a function of true $\theta_{0,\mathrm{model}}$.
\textit{Right}: The measured $S$ as a function of true $S$.
The dashed lines represent perfect recovery of the true parameters.
In the middle and right panels, colour denotes the recovered amplitude $\hat{\alpha}$
and marker shape denotes the particle count. Points with low measured amplitude are
shown with a reduced opacity to enhance visual clarity of the 1-to-1 line as their
orientation and scale factor are weakly constrained and exhibit large scatter.
}\label{fig:parameter_recovery_with_refinement}
\end{figure*}

Fig.~\ref{fig:parameter_recovery_with_refinement} shows the results of applying the fitting
procedure to these mock catalogues in the three parameters of interest; spiral
amplitude $\alpha$ (leftmost panel), orientation $\theta_{0,\mathrm{model}}$ (middle panel)
and scale factor $S$ (rightmost panel). Each panel shows a dashed line indicating
perfect recovery of the input parameters. The orientation and scale factor panels show
great recovery of the input parameters for most points. However, points with a low
measured $\alpha$ can have a large amount of scatter. This is because when the model
fits for low $\alpha$, the scale factor and orientation are not well constrained as they
do not meaningfully change the morphology of the predicted distribution, leading to poor
recovery. In contrast, the $\alpha$ recovery plot shows significant systematic trends.
For the 500000 particle catalogue, measured amplitude is close to perfect recovery but tends
to underestimate slightly. This underestimate tends to be more dramatic as the number of
particles decreases, although the 10000 particle catalogue seems to underestimate
even more than the 1000 particle catalogue. At very low true $\alpha$, measured amplitudes
can be overestimates but only for the catalogues with a low particle count.

The systematic underestimate of $\alpha$ can be partly explained by background refinement.
The refinement process, although useful for fitting more flexible backgrounds, can
absorb part of the spiral signal. If the fitted spiral is not an exact match
to the data, dividing the data by the fitted perturbation can leave residual spiral structure
in the proposed background. Some of this residual structure can survive the smoothing step,
leading to a systematic reduction in the recovered amplitude.

\begin{figure*}
\begin{center}
\includegraphics[width=2\columnwidth]{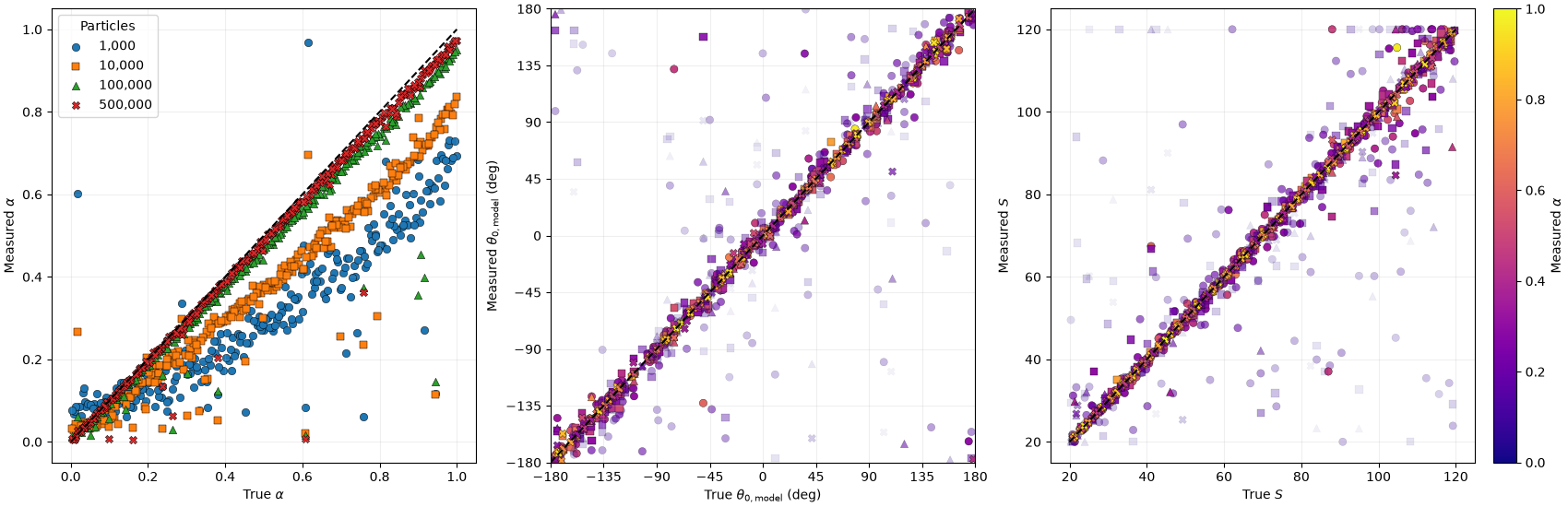}
\end{center}
\caption{
Recovery of mock phase spiral parameters by the phase spiral fitter using the true background,
with background refinement disabled.
The points represent mock data with parameters sampled using a Sobol sampler across
the parameter bounds specified in Table.~\ref{tab:prior}. Each point represents either
a mock spiral sampled with $\num{1000}$, $\num{10000}$, $\num{100000}$ or $\num{500000}$ particles, distinguished
by their marker shape shown in the left panel's legend.
\textit{Left}: The measured $\hat{\alpha}$ compared with its true $\alpha_{\mathrm{true}}$.
Each point is coloured by the number of particles it was sampled with.
\textit{Middle}: The measured $\theta_{0,\mathrm{model}}$ as a function of true $\theta_{0,\mathrm{model}}$.
\textit{Right}: The measured $S$ as a function of true $S$.
The dashed lines represent perfect recovery of the true parameters.
In the middle and right panels, colour denotes the recovered amplitude $\hat{\alpha}$
and marker shape denotes the particle count. Points with low measured amplitude are
shown with a reduced opacity to enhance visual clarity of the 1-to-1 line as their
orientation and scale factor are weakly constrained and exhibit large scatter.
}\label{fig:parameter_recovery_without_refinement}
\end{figure*}

To separate this effect from other sources of bias, we repeat the recovery experiment
with background refinement disabled while supplying the true Gaussian background.
The results are  shown in Fig.~\ref{fig:parameter_recovery_without_refinement}.
The measured orientation and scale factor show great recovery like in the case
with refinement while the recovery of $\alpha$ shows much less scatter. This improvement
is most pronounced with the 100000 particle catalogue which much more closely tracks
the 1-to-1 correspondence line, represented by the dashed line.

Nevertheless, there is still a particle count dependent attenuation of the amplitude
showing that background refinement and estimation does not account for all of the bias.
The attenuation seems to grow stronger as the number of particles decreases. This can
be explained by the setup of the model itself. The proposed background is always smoothed
whereas the number count histograms for the lower particle count catalogues tend to be
more sparse and noisy. In these cases, the fitter will favour lower contrast but smooth
models creating this bias. As the particle count increases, the smoothed background and
perturbation model fit the data better, leading to a more accurate measurement
of the amplitude.

Aside from the systematic trends in the amplitude recovery plots for the four catalogues,
there are also a few outliers. These outliers most often have very extreme spiral parameters
such as very low winding parameters $b$ and $c$ creating a very tightly wound spiral. These
solutions appear very narrow in the optimiser's parameter space leading to them being
missed. We do not see phase spirals with such an extreme winding like in these scenarios
and so these failures are not likely to affect the subsequent analysis significantly.

Overall, these experiments demonstrate that the fitting procedure can accurately recover
the orientation and scale factor of the spiral under idealised conditions. Their recovery
becomes less reliable when the spiral amplitude is very small, exhibiting large scatter
due to the spiral parameters being not well constrained. 
In contrast, the spiral amplitude $\alpha$ is more sensitive to particle count and
the background refinement process showing a pronounced systematic underestimate.

Despite these biases, we still choose to enable background refinement for the observational
analysis. In the case of observations, the true background is unknown and can exhibit much
more diversity in its structure stemming from spatially varying selection effects
than the simple Gaussian backgrounds mocked in these tests. Refinement therefore provides
the flexibility required to model these variations, at the cost of a systematic amplitude
underestimate.

Maps showing the variation in the scale factor and orientation should remain reliable
in regions of moderate spiral amplitude. The nature of the systematic biases in measuring
the amplitude can make the interpretation of the structures in amplitude maps more difficult.

Finally, these tests use very idealised mocks containing a single spiral component and a simple
Gaussian background. No additional noise was added aside from noise introduced by only sampling
a finite number of particles and so parameter recovery may be less accurate for observational
data which can have more complex backgrounds, multiple perturbations, selection effects or
a different phase spiral morphology.

\section{Collages}\label{appendix:collages} 
\begin{figure*}
\begin{center}
\includegraphics[width=2\columnwidth]{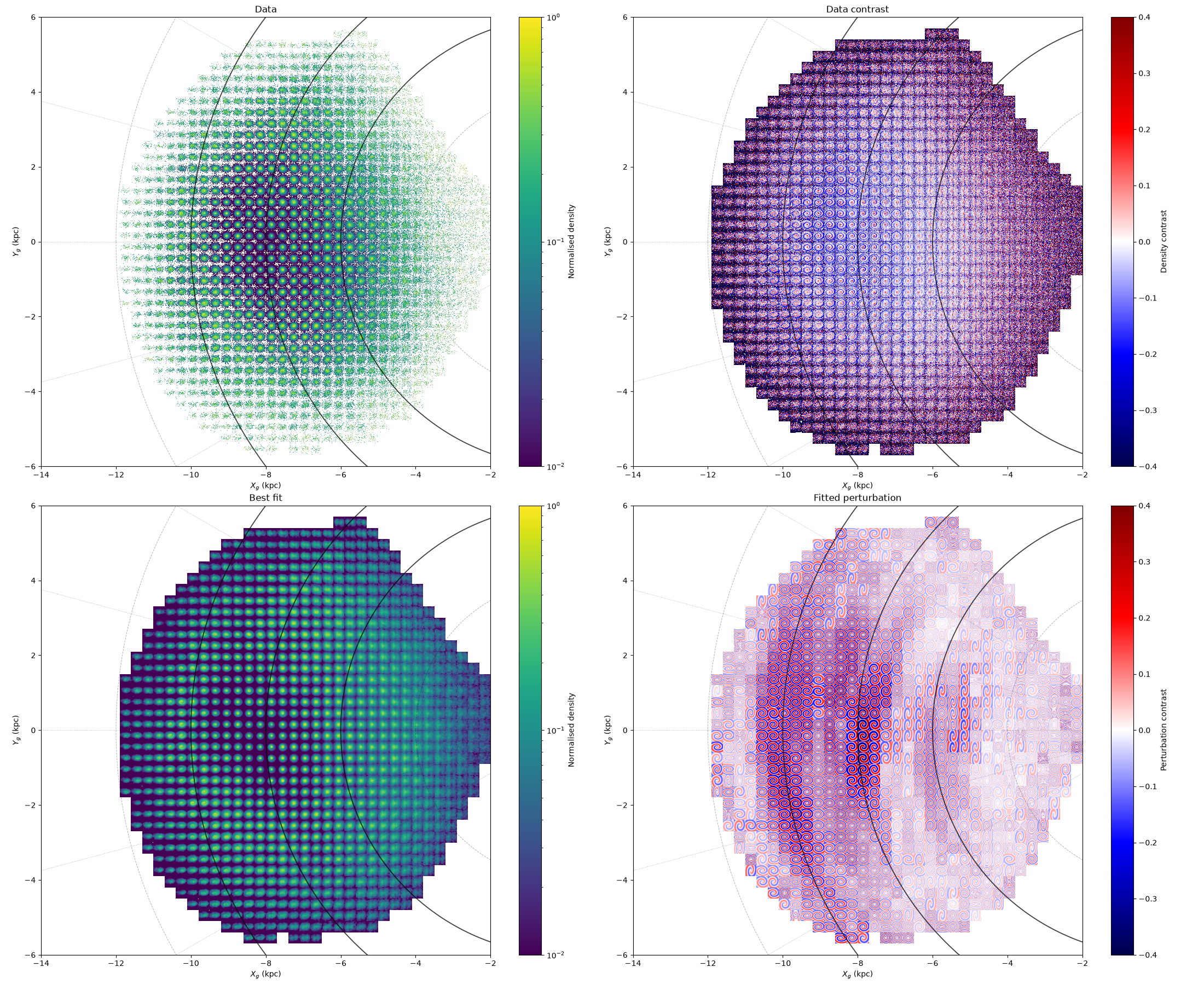}
\end{center}
\caption{
The vertical phase space distribution across the $(X_{g}, Y_{g})$ plane shown as a collage
of cells.
\textit{Top left}: The normalised observed vertical phase space number density.
\textit{Top right}: The observed vertical phase space density contrast.
\textit{Bottom left}: The normalised best fit vertical phase space number density.
\textit{Bottom right}: The best fit spiral perturbation.
The radial lines correspond to lines of constant conjugate angle $\theta_{\phi}$ and
the curved lines represent lines of constant guiding radius $R_{g}$.
}\label{fig:dr4_alinder_collages}
\end{figure*}

In Fig.~\ref{fig:dr4_alinder_collages}, we present a collage of the vertical phase space
distributions across the $(X_{g}, Y_{g})$ plane, showing its observed and best fitted number
densities, the observed density contrast and the fitted phase spiral perturbation. This
is meant as a visual aid to better understand the variation of the vertical phase space
across the plane.

As the observed number density varies across the plane due to the limitations of the sample's
selection, the number density maps in the left column are normalised separately within each
spatial cell using a common normalisation factor. For a cell indexed by $(i, j)$, the
factor $N_{i,j,\max}$ is defined as
\begin{equation}
	N_{i,j,\max} = \max\left[ \max_{i,j}{N_{\mathrm{obs}}(z, V_{z})}, \max_{i,j}{N_{\mathrm{fit}}(z, V_{z})} \right]
\end{equation}
where $N_{\mathrm{obs}}$ and $N_{\mathrm{fit}}$ are the observed and fitted number densities, respectively.
The normalised number density $n_{i, j}$ is then
\begin{equation}
	n_{i, j}(z, V_{z}) = \frac{N_{i, j}(z, V_{z})}{N_{i,j, \max}(z, V_{z})}
\end{equation}
where $N_{i, j}$ denotes either the observed or fitted distribution. This normalisation
allows each the phase space morphology in each cell to remain visible across regions with
substantially different stellar counts. Both maps in the left column share a common logarithmic
colour scale.

The density contrast of the observed vertical phase space is shown in the top right panel
and is constructed only from the observed distribution. It is calculated similarly to
Eqn.~\ref{eqn:density_contrast} but both the numerator and denominator are smoothed instead
of just the denominator. This was done in order to enhance visual clarity due to the
limited visual resolution of the plot.
The numerator uses a smoothing scale of 2 bins along each axis,
corresponding to physical lengths of $\SI{0.02}{\kilo\parsec}$ in $z$
and $\SI{2}{\kilo\meter\per\second}$ in $V_{z}$. The denominator which represents
the estimated background distribution is smoothed using 4 bins along each axis which
represents $\SI{0.04}{\kilo\parsec}$ along $z$ and $\SI{4}{\kilo\meter\per\second}$ in $V_{z}$.

It is clear from the top right panel, that phase spirals are visible across the disc from
guiding radii about $6$ to $\SI{10.5}{\kilo\parsec}$. This pattern is also reflected in
the bottom right panel which shows the fitted spiral perturbation. The contrast peaks
form ridges that correspond to the same ridges in the perturbation amplitude map shown
in top panel of Fig.~\ref{fig:dr4_alinder_maps}.

\section{Maps in DR3}\label{appendix:dr3_maps} 
\gaia\ DR4 greatly improves the number of stars with 6D phase space measurements over \gaia\
DR3. In this section, we apply the same method of analysis of DR4 to DR3 to briefly
compare the results and the improvement of DR4 over DR3.

We use the same quality cuts presented in Sec.~\ref{sec:selection} to the full 6D subsample
of \gaia\ DR3, resulting in $\nstarsdrthreemaincuts$ stars out of a total of $\nstardrthreefull$ stars.
This is about $\nstardrthreefromfourpercent\%$ of the amount of stars in our DR4 subsample.

\begin{figure*}
\begin{center}
\includegraphics[width=2\columnwidth]{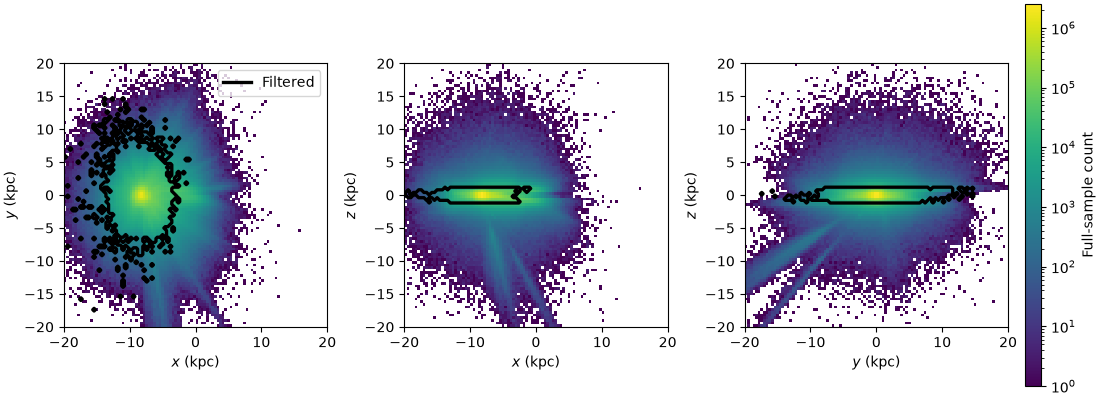}
\end{center}
\caption{The distribution of the full \gaia\ DR3 kinematic subsample in the $x-y$
projection (leftmost panel), $x-z$ projection (middle panel) and $y-z$ projection (rightmost panel).
A solid contour indicates the extent of the filtered sample across all
three projections.
}\label{fig:dr3_selection_sample}
\end{figure*}

A comparison of the 2D Cartesian projections of $(x, y, z)$
is shown in Fig.~\ref{fig:dr3_selection_sample} akin to Fig.~\ref{fig:dr4_selection_sample}.
The filtered DR3 sample extends less far in the plane than DR4 while having less stars, showcasing
the improvements in the number of stars with 6D phase space information in DR4. The contours
are less uniform and more ragged indicating a sparser outer region compared to DR4 which
has a much smoother outline. The errors are also overall larger with the median error
in the proper motions on the order of $\SI{20}{\micro\arcsecond\per\year}$ compared to
around $\SI{10}{\micro\arcsecond\per\year}$ in the DR4 sample. The median of the radial velocity
and distance errors are also larger.

\begin{figure}
\begin{center}
\includegraphics[width=1\columnwidth]{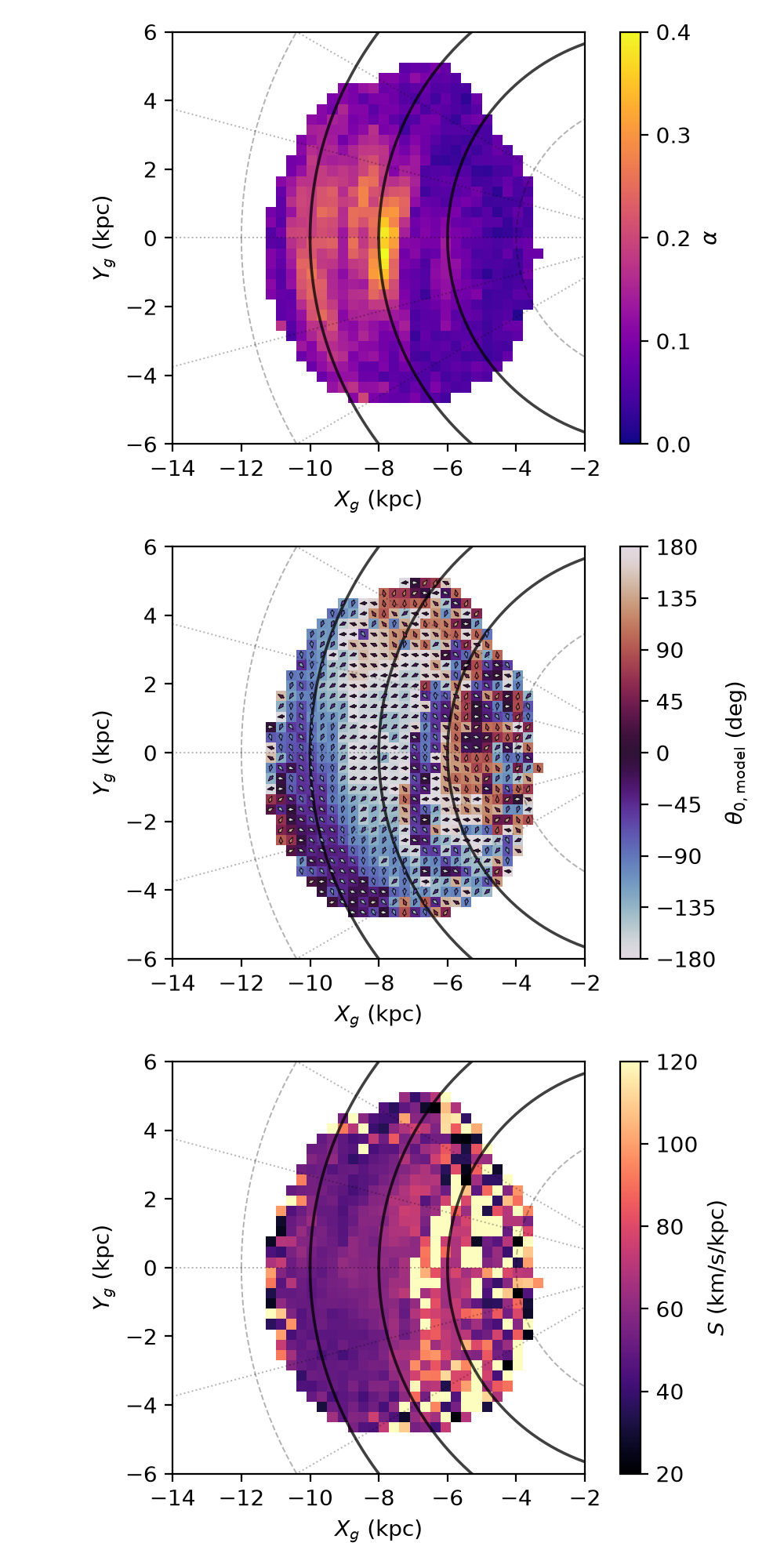}
\end{center}
\caption{
The fitted phase spiral parameters from the \citet{Alinder2023} model for the
\gaia\ DR3 sample, shown in the Cartesian plane $(X_{g}, Y_{g})$.
\textit{Top}: The phase spiral amplitude $\alpha$.
\textit{Middle}: The phase spiral orientation angle  $\theta_{0,\mathrm{model}}$.
Arrows show the fitted orientation in each cell.
\textit{Bottom}: The phase spiral scale factor $S$.
All maps are overlaid with guiding lines of constant guiding radius $R_{g}$ and conjugate angle $\theta_{\phi}$.
The constant radius lines are separated by $\SI{2}{\kilo\parsec}$ and are represented by dashed lines,
except for the lines at $6, 8$ and $\SI{10}{\kilo\parsec}$ which are drawn as solid lines.
This is to highlight them as they lie close to features in the amplitude map.
The constant azimuth lines are dotted and are separated by $\SI{15}{\degree}$.
}\label{fig:dr3_alinder_maps}
\end{figure}

Applying the same method as in DR4, we produce the fitted phase spiral parameter maps shown
in Fig.~\ref{fig:dr3_alinder_maps}. It is clear that the extent of the valid region in
the \gaia\ DR3 sample is much smaller than the extent of the DR4 sample. In particular,
the R10 ridge's range in $\theta_{\phi}$ is reduced, showing that DR4 extends these structures
out further. The improvement therefore seems to mostly come from
the increased size of the kinematic dataset and reduced errors allowing more cells to contain a
sufficient number of stars for fitting.

\section{Stricter Sample}\label{appendix:stricter_cuts} 
The main DR4 sample we studied in this work used relatively permissive cuts, removing
stars with poor relative distance errors along with cuts in height, vertical
velocity and excluding retrograde orbits. We show in this section
that applying stricter cuts to the sample does not materially affect our results and the
recovered structures within the regions which are sufficiently sampled.

In this stricter sample, we apply the following cuts removing stars that fit these criteria
\begin{enumerate}
\item{
	The relative distance error: $r_{84} - r_{16} > 0.1 r_{50}$ where $r_{16}, r_{50}$
	and $r_{84}$ are the \nth{16}, \nth{50} and \nth{84} percentiles of the distance posterior distribution, respectively.
}
\item{
	The on sky position errors: $\sigma_{\alpha^{*}}, \sigma_{\delta} > \SI{1}{\milli\arcsecond}$,
	where $\sigma_{\alpha^{*}}$ is the error in right ascension and $\sigma_{\delta}$ is the
	error in declination.
}
\item{
	The line of sight velocity error: $\sigma_{V_{\mathrm{los}}} > \SI{5}{\kilo\meter\per\second}$.
}
\item{
	The number of visibility periods: $N_{\mathrm{vis}} < 30$.
}
\end{enumerate}
along with the cuts in height and vertical velocity described in Sec.~\ref{sec:selection}.
We also exclude stars with orbits that rotate opposite to the MW's rotation as well.
This selection yields $\nstarsdrfourstrictcuts$ stars, a decrease of about
$\nstardrfourmaintostrictdecrease\%$ from the more broad sample studied.

\begin{figure}
\begin{center}
\includegraphics[width=1\columnwidth]{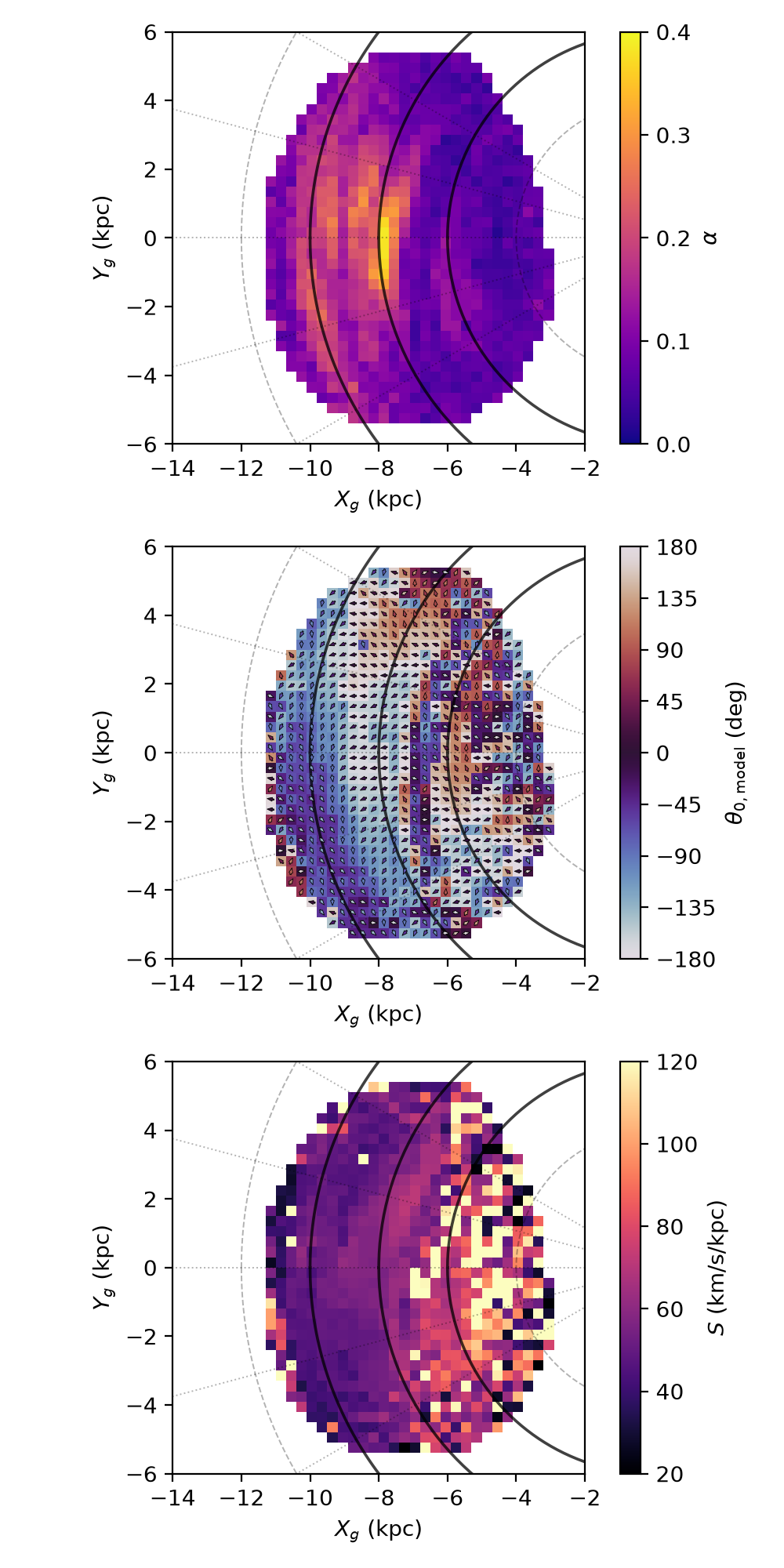}
\end{center}
\caption{
The fitted phase spiral parameters from the \citet{Alinder2023} model for the
stricter DR4 sample described in Appendix~\ref{appendix:stricter_cuts}, shown in
the Cartesian plane $(X_{g}, Y_{g})$.
\textit{Top}: The phase spiral amplitude $\alpha$.
\textit{Middle}: The phase spiral orientation angle  $\theta_{0,\mathrm{model}}$.
Arrows show the fitted orientation in each cell.
\textit{Bottom}: The phase spiral scale factor $S$.
All maps are overlaid with guiding lines of constant guiding radius $R_{g}$ and conjugate angle $\theta_{\phi}$.
The constant radius lines are separated by $\SI{2}{\kilo\parsec}$ and are represented by dashed lines,
except for the lines at $6, 8$ and $\SI{10}{\kilo\parsec}$ which are drawn as solid lines.
This is to highlight them as they lie close to features in the amplitude map.
The constant azimuth lines are dotted and are separated by $\SI{15}{\degree}$.
}\label{fig:strict_maps}
\end{figure}

We plot the three phase spiral parameter maps in Fig.~\ref{fig:strict_maps}, ignoring
cells with less than $\num{1000}$ stars. The spatial extent of the sample is smaller,
extending slightly less into the inner and outer disc regions. The structures in the three parameter maps
overall seem to be consistent with those seen in Fig.~\ref{fig:dr4_alinder_maps}.
The innermost ridge R6 does seem to be missing some structure in the region $Y_{g} > 0$
and the phase discontinuity is also a bit smaller in coverage.
Similarly, the region of high scale factor is reduced as well.

The stricter sample therefore does not seem to change our main findings. As we aimed to
study as the phase spiral across as large of a span as possible, we therefore opted to
use the more permissive sample in our main study.

\section{Sensitivity to Assumed Potential}\label{appendix:different_potential} 
In this work, we used a model MW potential by \citet{McMillan17} to obtain our action-angle
coordinates. We will show in this section that our results are not particularly sensitive
to the assumed model potential by applying the same analysis method to our data using
the potential, MWPotential2014, found in \texttt{galpy} \citep{galpy2015}.
We normalise its rotation curve the same way as \citet{McMillan17}'s potential in Sec.~\ref{sec:action_angle}.

\begin{figure}
\begin{center}
\includegraphics[width=1\columnwidth]{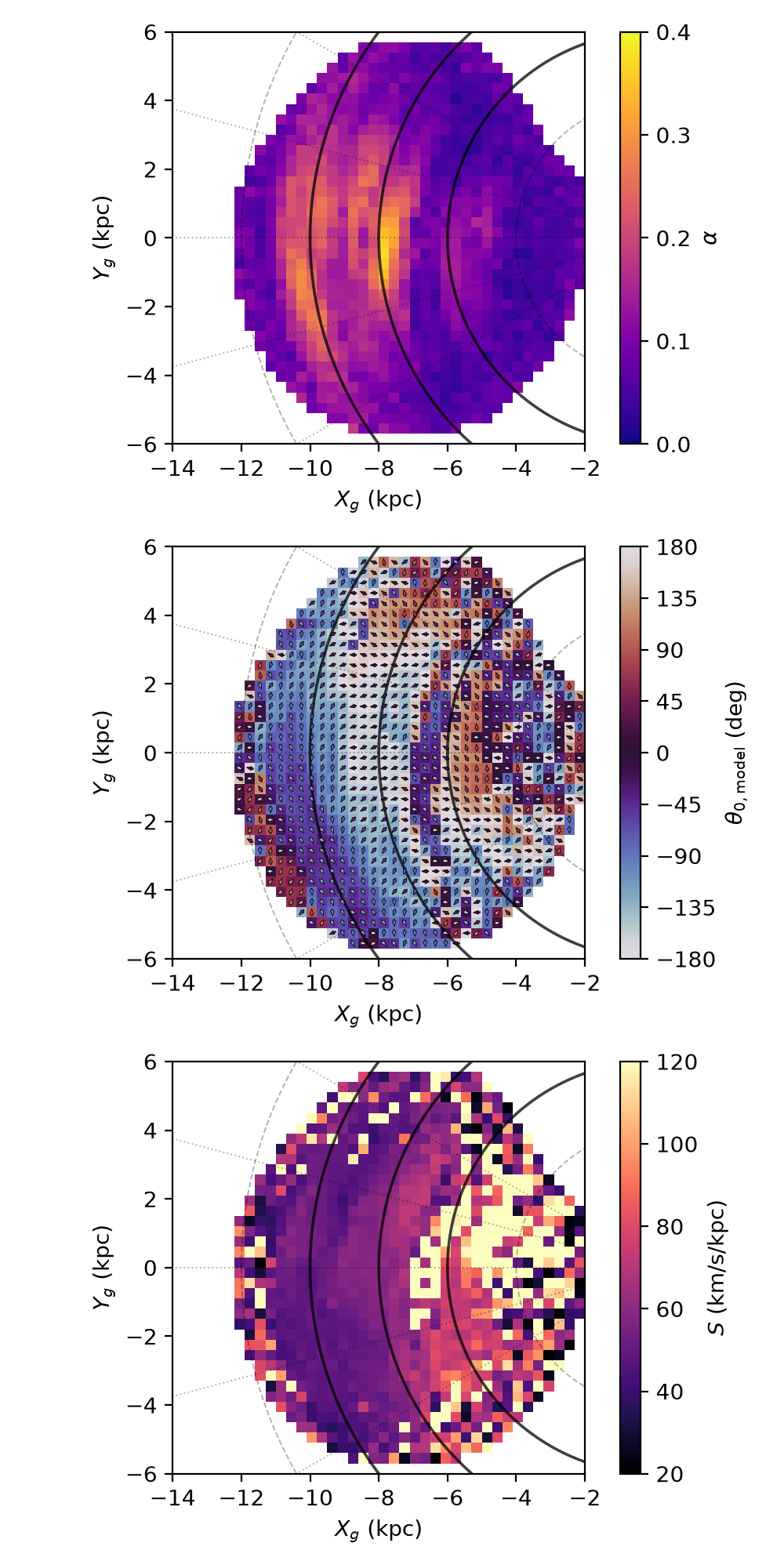}
\end{center}
\caption{
The fitted phase spiral parameters from the \citet{Alinder2023} model shown in the Cartesian
plane $(X_{g}, Y_{g})$ of the broad sample described in Sec.~\ref{sec:selection} but
using \citet{galpy2015}'s MWPotential2014 as the assumed model potential when calculating
the action-angle coordinates.
\textit{Top}: The phase spiral amplitude $\alpha$.
\textit{Middle}: The phase spiral orientation angle  $\theta_{0,\mathrm{model}}$.
Arrows show the fitted orientation in each cell.
\textit{Bottom}: The phase spiral scale factor $S$.
All maps are overlaid with guiding lines of constant guiding radius $R_{g}$ and conjugate angle $\theta_{\phi}$.
The constant radius lines are separated by $\SI{2}{\kilo\parsec}$ and are represented by dashed lines,
except for the lines at $6, 8$ and $\SI{10}{\kilo\parsec}$ which are drawn as solid lines.
This is to highlight them as they lie close to features in the amplitude map.
The constant azimuth lines are dotted and are separated by $\SI{15}{\degree}$.
}\label{fig:mwpot_maps}
\end{figure}

Fig.~\ref{fig:mwpot_maps} shows the three parameter maps with actions and angles
using the MWPotential2014 potential.
The most discernable difference appears to be a slight scaling in radius, shifting structures further
out radially compared to \citet{McMillan17}'s potential, but otherwise there are no
clear differences between the maps in Fig.~\ref{fig:mwpot_maps}
compared to Fig.~\ref{fig:dr4_alinder_maps}. This shows that our results are not
substantially different under different potentials, assuming they are reasonable models
of the MW's potential.

\section{Maps in Physical Space}\label{appendix:physical_maps} 
The main results presented in this work analysed stars in the action-angle derived $(X_{g}, Y_{g})$ plane.
This was motivated by previous studies \citep{HuntDR32022, FrankelZebra2023, Alinder2023, Tavangar2026a}
that showed the phase spiral pattern at least in number count becomes more prominent by sorting in
angular momentum $L_{z}$ or equivalently azimuthal action $J_{\phi}$. As seen in Sec.~\ref{sec:results},
various structures in the fitted phase spiral parameters emerge in this plane. It is therefore
of interest to examine whether similar structures are also present in the
Galactocentric Cartesian plane $(x, y)$.

\begin{figure}
\begin{center}
\includegraphics[width=1\columnwidth]{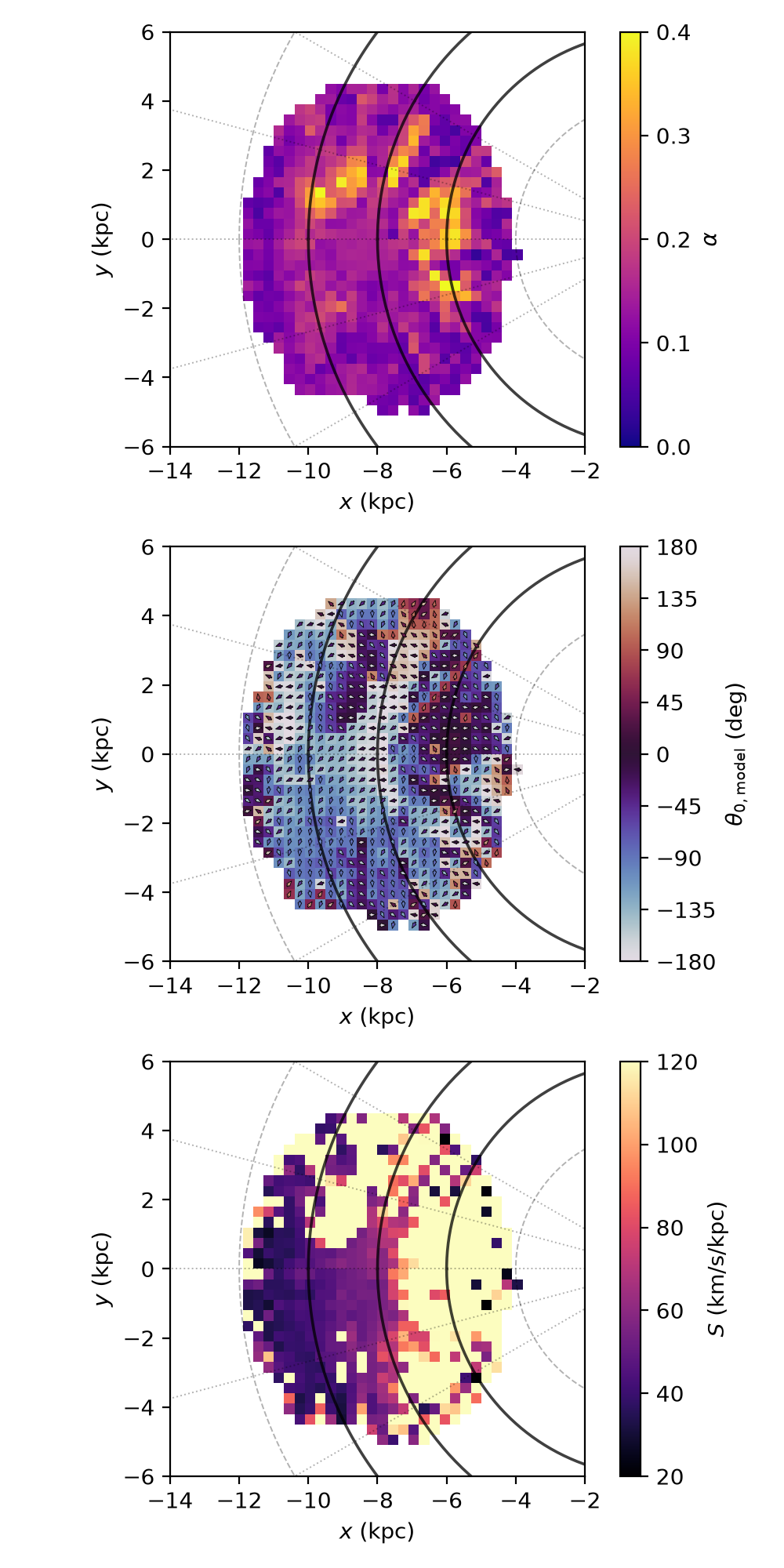}
\end{center}
\caption{
The fitted phase spiral parameters from the \citet{Alinder2023} model shown in the Cartesian
plane $(x, y)$.
\textit{Top}: The phase spiral amplitude $\alpha$.
\textit{Middle}: The phase spiral orientation angle $\theta_{0,\mathrm{model}}$.
Arrows show the fitted orientation in each cell.
\textit{Bottom}: The phase spiral scale factor $S$.
All maps are overlaid with guiding lines of constant radius $R$ and azimuth $\phi$.
The constant radius lines are separated by $\SI{2}{\kilo\parsec}$ and are represented by dashed lines,
except for the lines at $6, 8$ and $\SI{10}{\kilo\parsec}$ which are drawn as solid lines.
This is to highlight them as they lie close to features in the amplitude map.
The constant azimuth lines are dotted and are separated by $\SI{15}{\degree}$.
}\label{fig:dr4_alinder_maps_gc_xy}
\end{figure}

Repeating the same analysis but in the $(x, y)$ plane yields the maps shown in
Fig.~\ref{fig:dr4_alinder_maps_gc_xy}. The orientation field shows relatively smooth and
continuous variation across the valid region. However, there are clear discontinuities
to the top and the right of the sample, that is, when $y > \SI{0}{\kilo\parsec}$ and also
when $x > \SI{-8}{\kilo\parsec}$. These regions also have a scale factor fitted to the
upper boundary and also high amplitude, indicating that these are likely poor fits to
the data. Manual inspection of these cells shows that they suffer heavily from extinction
in the midplane and vertical asymmetry, indicating that the maps are heavily influenced by
selection effects.

\begin{figure*}
\begin{center}
\includegraphics[width=2\columnwidth]{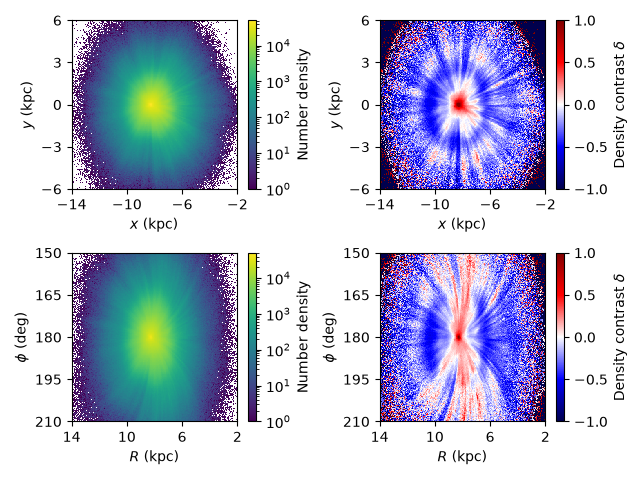}
\end{center}
\caption{
\textit{Top left}: The stellar number density distribution in the Cartesian plane $(x, y)$.
\textit{Top right}: The density contrast in the Cartesian plane $(x, y)$.
\textit{Bottom left}: The stellar number density distribution in the polar plane $(R, \phi)$.
\textit{Bottom right}: The density contrast in the polar plane $(R, \phi)$.
}\label{fig:cartesian_maps}
\end{figure*}

Fig.~\ref{fig:cartesian_maps} which shows the number density and density contrast in the Cartesian
plane $(x, y)$, reinforces that the sample is heavily influenced by selection effects.
There are clear line of sight artefacts or ``fingers-of-god'' that seem to also be imprinted
into the parameter maps. It is therefore difficult to disentangle genuine spatial variations in the phase spiral
maps in $(x, y)$ from these observational effects.

Although these selection effects are not eliminated by transforming to the $(X_{g}, Y_{g})$
plane, their influence may be reduced by grouping stars by their orbital properties instead
of their instantaneous position. Since observational selection effects such as extinction
depend primarily on the physical positions of stars in $(x, y)$, stars affected by similar
biases can be redistributed across different bins in guiding radius $R_{g}$ and conjugate angle $\theta_{\phi}$.
This sorting can reduce the spatial coherence of these artefacts which may explain
the stark contrast in the structure of the maps in these two coordinate systems.
 
\section{Modified Fourier--Laguerre Basis}\label{appendix:tavangar_basis} 
In Sec.~\ref{sec:tavangar_bfe} we described the basis function expansion (BFE) method developed
by \citet{Tavangar2026a} for measuring the phase spiral amplitude. In implementing this
method, we found it difficult to reconstruct the observed number density in the vertical
action-angle plane that was demonstrated to be possible with this method (see their Fig.~2).
After some investigation, we found that some modifications to the published expressions
were necessary to ensure the orthogonality of the basis functions which would allow us
to reconstruct the distributions directly from the expansion coefficients. In this
section we will justify our changes to the basis.

\subsection{Non-orthogonality of Original Radial Basis}
The reconstructions shown in \citet{Tavangar2026a} are in the Cartesian representation of
the vertical action-angle plane $(X_{z}, Y_{z})$ which have coordinates
\begin{align}
	X_{z} &= \sqrt{J_{z}}\cos{\theta_{z}} \label{eqn:cartesian_xz} \\
	Y_{z} &= \sqrt{J_{z}}\sin{\theta_{z}} \label{eqn:cartesian_yz}
\end{align}
where $J_{z}$ is the vertical orbital action and $\theta_{z}$ is the vertical conjugate angle.
It is clear here, that $\sqrt{J_{z}}$ and $\theta_{z}$ are the polar representation of this
plane, and so let us denote $\sqrt{J_{z}}$ as $r_{z}$ or the phase radius in the vertical
action-angle plane.
The area element $\mathrm{d}A$ in polar coordinates is defined as
\begin{equation}
	\mathrm{d}A = r_{z}\mathrm{d}r_{z} \mathrm{d} \theta_{z}
\end{equation}
and since
\begin{equation}
	\frac{\mathrm{d}r_{z}}{\mathrm{d}J_{z}} = \frac{1}{2\sqrt{J_{z}}}
\end{equation}
the area element becomes
\begin{equation}
\begin{aligned}
	\mathrm{d}A &= \sqrt{J_{z}} \frac{1}{2\sqrt{J_{z}}} \mathrm{d} J_{z} \mathrm{d} \theta_{z} \\
	\implies \mathrm{d}X_{z} \mathrm{d} Y_{z} &= \frac{1}{2} \mathrm{d}J_{z}\mathrm{d}\theta_{z}.
\end{aligned}
\end{equation}
In order for the separable Fourier--Laguerre basis to be orthogonal under this measure, the
radial basis functions $G_{n}(J_{z})$ must satisfy the inner product $\langle \cdot, \cdot \rangle$
\begin{equation}
	\left\langle {G}_{n}, {G}_{n'} \right\rangle =
	\int_{0}^{\infty} {G}_{n}(J_{z}) {G}_{n'}(J_{z}) \, \mathrm{d}J_{z}
	\propto \delta_{n n'} \label{eqn:orthogonality_condition}
\end{equation}
where $n$ and $n'$ are the radial order and $\delta_{n n'}$ is the Kronecker-delta.

Note that the generalised Laguerre polynomials $L_{n}^{(\alpha)}$ over the argument $u$
satisfy the orthogonality relation
\begin{equation}
\int_{0}^{\infty} u^{\alpha} e^{-u}
L_{n}^{(\alpha)}(u)L_{n'}^{(\alpha)}(u) \, \mathrm{d}u
= \frac{\Gamma(n+\alpha+1)}{n!}\delta_{n n'} \label{eqn:gen_laguerre_orthogonality}
\end{equation}
where $\Gamma$ is the Gamma function and $\alpha$ is the order of the Laguerre polynomial.
If we were to choose as our radial basis, $\tilde{G}_{n} = G_{n}(J_{z})$, defined in Eqn.~\ref{eqn:tavangar_laguerre_basis}
(and \citet{Tavangar2026a}'s Eqn.~5) and evaluate their inner product we first get that
\begin{equation}
\begin{split}
	\int_{0}^{\infty} G_{n}(J_{z}) G_{n'}(J_{z}) \, \mathrm{d}J_{z}
	&= \frac{1}{a^2\sqrt{(n+1)(n' + 1)}} \\
	&\quad \times \int_{0}^{\infty} \exp\left({-\frac{2J_{z}}{a}}\right) \\
	&\qquad \times L_{n}^{(1)}\left(\frac{2J_{z}}{a}\right)
	L_{n'}^{(1)}\left(\frac{2J_{z}}{a}\right) \, \mathrm{d}J_{z}
\end{split}
\label{eqn:tavangar_basis_inner_product_jz}
\end{equation}
which when we change variables from $J_{z}$ to $u = \frac{2J_{z}}{a}$
\begin{equation}
\begin{split}
	\int_{0}^{\infty} G_{n}(J_{z}) G_{n'}(J_{z}) \, \mathrm{d}J_{z}
	&= \frac{1}{2a\sqrt{(n+1)(n' + 1)}} \\
	&\quad \times \int_{0}^{\infty} e^{-u}
	L_{n}^{(1)}(u) L_{n'}^{(1)}(u) \, \mathrm{d}u
\end{split}
\label{eqn:tavangar_basis_inner_product_u}
\end{equation}
we see that the integrand is missing an additional $u$ weighting function to make the inner
product orthogonal under orthogonality relation given by Eqn.~\ref{eqn:gen_laguerre_orthogonality}
in the case where $\alpha = 1$.

We can demonstrate the non-orthogonality by considering the particular case of $n = 0$ and $n' = 1$,
first noting that
\begin{align}
	L_{0}^{(1)}(u) &= 1 \\
	L_{1}^{(1)}(u) &= 2 - u
\end{align}
meaning the inner product becomes
\begin{equation}
\left\langle G_{0}, G_{1} \right\rangle = \frac{1}{2\sqrt{2}a} \int_{0}^{\infty} e^{-u}(2 - u) \, \mathrm{d}u
= \frac{1}{2\sqrt{2}a} \neq 0
\label{eqn:laguerre_order_1_example}
\end{equation}
where the integral can be solved via integration by parts. As the inner product is non-zero
for different radial orders $n$ and $n'$, the radial basis $G_{n}(J_{z})$ is not orthogonal
in the $(X_{z}, Y_{z})$ plane.

\subsection{Constructing an Orthonormal Radial Basis}
We can make a simple change to get orthogonal radial basis functions by changing the order
of the Laguerre polynomials from $\alpha = 1$ to $\alpha = 0$. If we change the Laguerre
polynomials from $\alpha = 1$ to $\alpha = 0$ in Eqn.~\ref{eqn:tavangar_basis_inner_product_u}
letting $\tilde{G}_n$ represent the new $\alpha = 0$ radial basis, we obtain
\begin{equation}
\begin{split}
	\int_{0}^{\infty} \tilde{G}_{n}(J_{z}) \tilde{G}_{n'}(J_{z}) \, \mathrm{d}J_{z}
	&= \frac{1}{2a\sqrt{(n+1)(n' + 1)}} \\
	&\quad \times \int_{0}^{\infty} e^{-u}
	L_{n}^{(0)}(u) L_{n'}^{(0)}(u) \, \mathrm{d}u \\
	&= \frac{1}{2a\sqrt{(n+1)(n'+1)}} \delta_{n n'}
\end{split}
\label{eqn:zeroth_basis_inner_product_u}
\end{equation}
which satisfies the orthogonality condition.

We can also make $\tilde{G}_n$ orthonormal by redefining it as
\begin{equation}
	\tilde{G}_n(J_{z}) = \sqrt{\frac{2}{a}} \exp\left(-\frac{J_{z}}{a}\right) L_{n}^{(0)}\left(
	\frac{2J_{z}}{a}
	\right).
\end{equation}

This choice to modify the order of the Laguerre polynomial recovers orthonormality in the
radial basis but also preserves the property that the $n = 0$ function retains the form
of an exponential which models the vertical action distribution of the disc well \citep{Tavangar2026a}.

Combining this orthonormal radial basis with the orthonormal complex Fourier basis we get
that the distribution function in the vertical action angle plane is given by
\begin{equation}
	f(J_{z}, \theta_{z}) = \frac{1}{\sqrt{2\pi}}\sum_{n=0}^{\infty}\sum_{m=-\infty}^{\infty} \tilde{A}_{nm} \tilde{G}_{n}(J_{z}) e^{im\theta_{z}} \label{eqn:modified_bfe_expansion}
\end{equation}
where $n$ and $m$ denote the radial and angular orders, respectively. Projecting the expansion
onto its basis functions and exploiting their orthonormality, we obtain
\begin{equation}
	\tilde{A}_{nm} = \frac{1}{\sqrt{2\pi} N} \sum_{k=1}^{N} \tilde{G}_{n}(J_{z,k}) e^{-im\theta_{z,k}}
\end{equation}
for a discrete distribution of particles, where $J_{z,k}$ and $\theta_{z,k}$ are the vertical action and conjugate angle
of the $k$-th particle, respectively\footnote{In contrast to \citet{Tavangar2026a} we do not absorb the multiplicity
of the conjugate angular modes into the coefficients.}.

\begin{figure}
\begin{center}
\includegraphics[width=0.8\columnwidth]{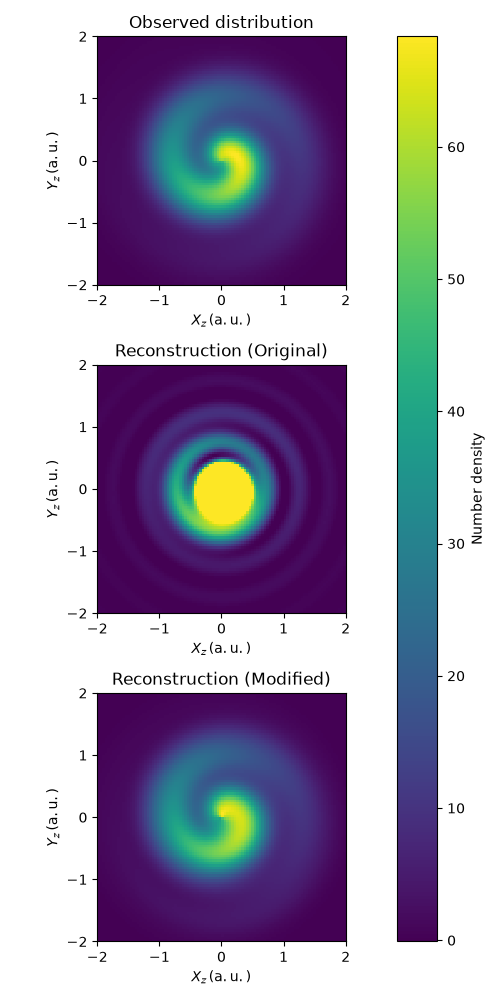}
\end{center}
\caption{
Comparisons of the reconstructions of a mock phase spiral using the original and modified
basis functions in the Cartesian representation of the vertical action-angle plane $(X_{z}, Y_{z})$.
\textit{Top}: The number density distribution of the mock phase spiral.
\textit{Middle}: The reconstruction using the original basis functions.
\textit{Bottom}: The reconstruction using the modified basis functions.
}\label{fig:tavangar_basis_comparison}
\end{figure}

The corresponding distribution function in the Cartesian representation of the vertical
action--angle plane, $(X_{z}, Y_{z})$ can be related to Eqn.~\ref{eqn:modified_bfe_expansion}
by the Jacobian of the coordinate transformation between $(X_{z}, Y_{z})$ and $(J_{z}, \theta_{z})$,
yielding
\begin{equation}
	f(X_{z}, Y_{z}) = 2f(J_{z}, \theta_{z}).
\end{equation}
We have verified that the modified basis allows us to accurately reconstruct the observed
stellar distribution. See Fig.~\ref{fig:tavangar_basis_comparison} for a comparison between
reconstructions of using the original basis and our modified basis against a mock spiral,
generated by our phase spiral mock data generator (\url{https://github.com/pavyamsiri/phasmix-mock}).

The strength of the $m$-th angular mode can be defined similarly to Eqn.~\ref{eqn:tavangar_strength} as
\begin{equation}
	\tilde{C}_{m} = \sqrt{\sum_{n}\sum_{|m'|=m}|\tilde{A}_{nm'}|^{2}}, \qquad m \geq 0 \label{eqn:modified_bfe_strength}
\end{equation}
where the inner summation over $m'$ accounts for the contribution of the $m$-th mode and its conjugate when $m > 0$.
Hence, the strength of the one-armed phase spiral in our basis is $\tilde{C}_{1}/\tilde{C}_{0}$. 

This was the phase spiral amplitude measure we used when constructing Fig.~\ref{fig:amplitude_method_comparison}.

\subsection{Remarks}
Given that \citet{Tavangar2026a} demonstrate successful reconstructions
of the observed stellar distribution in the vertical action--angle plane, it may be
that our issues reproducing their method result from typographical errors in the published expressions.
Nevertheless, we have tried to retain the original formulation as closely as possible while
ensuring that the basis functions are orthonormal and that the distribution can be reconstructed
directly from the expansion coefficients $\tilde{A}_{nm}$ alone.

\section{Moving Group Identification Method}\label{appendix:moving_group_method} 
Fig.~\ref{fig:moving_group_contours} shows arches and associated selection contours for the Hat,
Sirius, Hyades--Pleiades and Hercules (Slow) branch moving groups. In this section,
we describe how we trace these arches in the kinematic plane $(V_{R}, V_{\phi})$ and construct
the selection contours to aid in visualising how the moving groups are transformed into the
guiding centre plane $(X_{g}, Y_{g})$. Our intention with these contours and arches are not
to independently verify the moving groups, but rather to obtain approximate representations
for the purpose of illustration.

As the location and morphology of the kinematic arches in the $(V_{R}, V_{\phi})$ plane are known to
vary across the disc \citep{BernetArches2022}, combining stars over a large volume can
obscure these structures and make identifying associated stars difficult. We therefore
restrict our sample to stars within the local Solar neighbourhood (SN), where the
individual arches are more clearly discernible by only considering stars with $r_{50} \leq \SI{0.25}{\kilo\parsec}$.

We trace the arches by first identifying overdense points in the kinematic plane in our
sample. We follow the methods described in \citet{BernetArches2022}, in which the distribution
of stars is divided into narrow slices of $V_{R}$. In particular, we collect stars into
overlapping bins in $V_{R}$ of width $\SI{20}{\kilo\meter\per\second}$, centred at intervals
of $\SI{10}{\kilo\meter\per\second}$ between $\SI{-100}{\kilo\meter\per\second}$ and $\SI{100}{\kilo\meter\per\second}$.

In each slice, we construct a 1D histogram along $V_{\phi}$ with bins of width $\SI{1}{\kilo\meter\per\second}$
ranging from $\SIrange{-330}{-80}{\kilo\meter\per\second}$. We then identify overdensities in
each histogram by applying a continuous wavelet transform (CWT) peak-finding algorithm,
specifically, \scipy's \texttt{signal.find\_peaks\_cwt} function with a Ricker wavelet.
We use wavelets with scales from $\SI{5}{\kilo\meter\per\second}$ to $\SI{10}{\kilo\meter\per\second}$ in
increments of $\SI{1}{\kilo\meter\per\second}$, keeping peaks only if they appear in at least
three consecutive wavelet scales. The remaining peaks are assigned the $V_{R}$ velocity
of its slice's centre and the $V_{\phi}$ velocity of the corresponding histogram bin.

To associate the detected overdensities with previously characterised moving groups, we first
reconstruct the kinematic arches reported by \citet{RamosMovingGroups2018}'s by fitting
a quadratic polynomial to their reference points listed in their Table.~2. These reconstructed
arches are then used as reference curves for grouping the detected peaks.

For each reference arch, we collect the overdensities lying within $\SI{5}{\kilo\meter\per\second}$
of the reference curve in $V_{\phi}$, for overdensities with radial velocity $V_{R}$ within
$\SI{2.5}{\kilo\meter\per\second}$ of the reference minimum and maximum radial velocities.
When multiple overdensities satisfy this criteria at the same $V_{R}$ we retain only the
peak closest to the reference arch in $V_{\phi}$.

The resulting collection of peaks are visually inspected and manually trimmed to exclude points
that seem not well supported by overdensities in the $(V_{R}, V_{\phi})$ plane. We then
fit a quadratic polynomial through these retained points for each arch and thereby obtain
an updated representation of \citet{RamosMovingGroups2018}'s arches in our sample and
adopted coordinate frame. These updated arches form the solid lines shown in the left panel of
Fig.~\ref{fig:moving_group_contours}, while the associated peaks are shown as crosses.

The contours are obtained by selecting stars lying within $\SI{5}{\kilo\meter\per\second}$
of each fitted curve in $V_{\phi}$ and are within the minimum and maximum radial velocity
of the curves. These selected stars are then binned into 2D histograms in both the
kinematic plane $(V_{R}, V_{\phi})$ and the guiding centre plane $(X_{g}, Y_{g})$ which
are then Gaussian smoothed. The histograms are then divided by the smoothed stellar
distribution of the entire SN sample in the respective plane, yielding a map of the local
fraction of stars associated with each arch compared to the full sample.
We then construct contours delineating regions where this local fraction are above $20\%$,
which give us the contours seen in both the left and right panels of Fig.~\ref{fig:moving_group_contours}.

\section{Calculating mean mass contrast with a bivariate kernel smoothing}\label{appendix:bivariate_kde} 
Throughout this work, we typically estimate the background for a contrast map by applying
Gaussian smoothing to a histogram. In a map of mean stellar mass, the mean is undefined
in bins containing no stars. Smoothing an array containing these undefined values can
propagate NaNs to neighbouring cells and reduce the coverage of the contrast map.

Hencem, we adapt the bivariate kernel smoothing method from \citet[see their Appendix C]{PoggioMetalSpiral2022}
to calculate the mean mass contrast in the $z-V_{z}$ plane.
Let $\overline{M}_{i}$ be the mean stellar mass in bin $i$, and $z_{i}, V_{z,i}$ be
the height and vertical velocity at the centre of that bin. At each point $(z, V_{z})$,
the smoothed mean mass is
\begin{equation}
	\langle M \rangle_{h_z,h_{V_z}}(z,V_z)
	=
	\frac{\sum_{i} \overline{M}_i K(u_i)}
	     {\sum_{i} K(u_i)},
	\qquad
\end{equation}
where $\langle M \rangle_{h_z,h_{V_z}}(z,V_z)$ is the mean mass at $(z, V_{z})$,
$h_{z}$ and $h_{V_{z}}$ are the kernel scale lengths in $z$ and $V_{z}$, and $i$ is
an index over all bins with finite mean masses. The kernel input $u_{i}$ is given by
\begin{equation}
u_i =
\sqrt{
	\left(\frac{z - z_{i}}{h_{z}}\right)^2
	+
	\left(\frac{V_{z} - V_{z,i}}{h_{V_z}}\right)^2
}.
\end{equation}
We leave the mean mass undefined if the sum of the kernel weights is zero i.e., there are
no nearby stars.

We chose the kernel, $K$, to be the Epanechnikov kernel \citep{Epanechnikov1969} which
has the form
\begin{equation}
	K(u)=
	\begin{cases}
	\frac{3}{4}(1-u^2), & |u|\le 1,\\
	0, & |u| >1.
	\end{cases}
\end{equation}
for an input $h$.

The contrast map is hence a local map divided by a larger scale map minus 1. The local
map is defined by the scale lengths $h_{z} = \SI{0.06}{\kilo\parsec}$ and $h_{V_{z}} = S\cdot\SI{0.06}{\kilo\parsec}$
where $S$ is the estimated scale factor of the sample equal to
\begin{equation}
	S = \frac{\operatorname{std}(V_z)}{\operatorname{std}(z)}
\end{equation}
where $\operatorname{std}$ denotes the standard deviation.
The larger scale map has scale lengths $h_{z} = \SI{0.4}{\kilo\parsec}$ and $h_{V_{z}} = S\cdot\SI{0.4}{\kilo\parsec}$.

If either of the two maps has undefined values, the resulting contrast will also have an
undefined value there.

\bsp
\label{lastpage}
\end{document}